\documentclass[aps,rmp,twocolumn,amsmath,amssymb,nofootinbib,superscriptaddress]{revtex4-2}
\newcommand{\bra}[1]{\langle#1|}
\newcommand{\ket}[1]{|#1\rangle}

\usepackage{array}[=2016-10-06]
\usepackage[pdftex]{graphicx}
\usepackage{mathrsfs}
\usepackage[colorlinks]{hyperref}
\usepackage[dvipsnames]{xcolor}
\hypersetup{linktoc=none,linkcolor=Blue,citecolor=Blue,urlcolor=Blue}
\usepackage{graphicx}
\usepackage[caption=false]{subfig}
\usepackage{epstopdf}
\usepackage{siunitx} %for SI unit input
\usepackage{enumitem}
\usepackage{natbib}
\usepackage{booktabs}
\usepackage{multirow}
\usepackage[toc,titletoc,title]{appendix}

\newcolumntype{P}[1]{>{\centering\arraybackslash}p{#1}} %% horizontal centering
\newcolumntype{M}[1]{>{\centering\arraybackslash}m{#1}} %% vertical centering

\begin{document}

\title{Boson sampling: From theory to postclassical computation}

\author{Zu-En Su}
\affiliation{Hefei National Research Center for Physical Sciences at the Microscale and School of Physical Sciences, \mbox{University of Science and Technology of China, Hefei 230026, China}}
\affiliation{\mbox{Hefei National Laboratory, University of Science and Technology of China, Hefei 230088, China}}
\affiliation{CAS Centre for Excellence and Synergetic Innovation Centre in Quantum Information and Quantum Physics, \mbox{University of Science and Technology of China, Shanghai 201315, China}}
\affiliation{\mbox{Quantum Science Center of Guangdong-Hong Kong-Macao Greater Bay Area, Shenzhen 518045, China}}
\affiliation{\mbox{Physics Department and the Solid State Institute, Technion-Israel Institute of Technology, Haifa 3200003, Israel}}

\author{Yu-Hao Deng}
\affiliation{Hefei National Research Center for Physical Sciences at the Microscale and School of Physical Sciences, \mbox{University of Science and Technology of China, Hefei 230026, China}}
\affiliation{\mbox{Hefei National Laboratory, University of Science and Technology of China, Hefei 230088, China}}
\affiliation{CAS Centre for Excellence and Synergetic Innovation Centre in Quantum Information and Quantum Physics, \mbox{University of Science and Technology of China, Shanghai 201315, China}}

\author{Chao Chen}
\affiliation{Hefei National Research Center for Physical Sciences at the Microscale and School of Physical Sciences, \mbox{University of Science and Technology of China, Hefei 230026, China}}
\affiliation{\mbox{Hefei National Laboratory, University of Science and Technology of China, Hefei 230088, China}}
\affiliation{CAS Centre for Excellence and Synergetic Innovation Centre in Quantum Information and Quantum Physics, \mbox{University of Science and Technology of China, Shanghai 201315, China}}
\affiliation{\mbox{School of Physical Science and Technology, Ningbo University, Ningbo 315211, China}}

\author{Hua-Liang Liu}
\author{Jian Qin}
\affiliation{Hefei National Research Center for Physical Sciences at the Microscale and School of Physical Sciences, \mbox{University of Science and Technology of China, Hefei 230026, China}}
\affiliation{\mbox{Hefei National Laboratory, University of Science and Technology of China, Hefei 230088, China}}
\affiliation{CAS Centre for Excellence and Synergetic Innovation Centre in Quantum Information and Quantum Physics, \mbox{University of Science and Technology of China, Shanghai 201315, China}}

\author{Peter P. Rohde}
\affiliation{\mbox{Center for Engineered Quantum Systems, School of Mathematical and Physical Sciences}, \mbox{Macquarie University, New South Wales 2109, Australia}}
\affiliation{Centre for Quantum Software and Information, \mbox{University of Technology Sydney, Ultimo, New South Wales 2007, Australia}}
\affiliation{\mbox{Hearne Institute for Theoretical Physics, Department of Physics and Astronomy}, \mbox{Louisiana State University, Baton Rouge, Louisiana, USA}}

\author{Sven H{\"o}fling}
\affiliation{\mbox{Technische Physik, Physikalisches Institut and Wilhelm Conrad R{\"o}ntgen Center for Complex Material Systems}, \mbox{Universit{\"a}t W{\"u}rzburg, Am Hubland, D-97074 W{\"u}rzburg, Germany}}

\author{Hui Wang}
\author{Ming-Cheng Chen}
\affiliation{Hefei National Research Center for Physical Sciences at the Microscale and School of Physical Sciences, \mbox{University of Science and Technology of China, Hefei 230026, China}}
\affiliation{\mbox{Hefei National Laboratory, University of Science and Technology of China, Hefei 230088, China}}
\affiliation{CAS Centre for Excellence and Synergetic Innovation Centre in Quantum Information and Quantum Physics, \mbox{University of Science and Technology of China, Shanghai 201315, China}}

\author{Han-Sen Zhong}
\affiliation{Hefei National Research Center for Physical Sciences at the Microscale and School of Physical Sciences, \mbox{University of Science and Technology of China, Hefei 230026, China}}
\affiliation{\mbox{Hefei National Laboratory, University of Science and Technology of China, Hefei 230088, China}}
\affiliation{CAS Centre for Excellence and Synergetic Innovation Centre in Quantum Information and Quantum Physics, \mbox{University of Science and Technology of China, Shanghai 201315, China}}
\affiliation{\mbox{Shanghai Artificial Intelligence Laboratory, Shanghai 200232, China}}

\author{Chao-Yang Lu}
\email{cylu@ustc.edu.cn}
\author{Jian-Wei Pan}
\email{pan@ustc.edu.cn}
\affiliation{Hefei National Research Center for Physical Sciences at the Microscale and School of Physical Sciences, \mbox{University of Science and Technology of China, Hefei 230026, China}}
\affiliation{\mbox{Hefei National Laboratory, University of Science and Technology of China, Hefei 230088, China}}
\affiliation{CAS Centre for Excellence and Synergetic Innovation Centre in Quantum Information and Quantum Physics, \mbox{University of Science and Technology of China, Shanghai 201315, China}}

\date{\today}

\frenchspacing

\begin{abstract}

Quantum sampling algorithms provide a rigorous framework for demonstrating computational capabilities beyond the reach of classical systems. Boson sampling, a prominent nonuniversal model for noisy intermediate-scale quantum hardware, has transitioned from theoretical proposals to physical implementation. Since the realization of multiphoton interference in the Jiuzhang experiments at scales that are intractable for exact classical simulation, Gaussian boson sampling has emerged as a primary photonic architecture for achieving quantum computational advantage. This hardware progress drives parallel advances in classical approximation algorithms, raising the threshold for genuine quantum advantage. This review presents a comprehensive examination of boson sampling, tracing its development from early complexity-theoretic foundations to recent experimental demonstrations. Efforts toward practical applications are assessed, and the physical pathways for scaling these specialized devices into universal, fault-tolerant photonic quantum computers are outlined.

\end{abstract}
\maketitle

\tableofcontents

\section{Introduction} \label{sec:introduction}

\subsection{Trilemma of quantum computing}

\begin{quote}
	In science one of the main causes of poverty is imagined wealth. The aim is not to open the door to infinite wisdom but to limit infinite error.---Bertolt Brecht \cite{brecht2013life}.
\end{quote}

The formalization of physical limits defines major epochs of scientific progress. In the 19th century, the development of thermodynamics established the second law as a fundamental constraint on energy conversion that is epitomized by the idealized Carnot engine. The 20th century saw the emergence of computation as a physical science, with the Turing machine providing a universal framework for understanding computation. Within this framework computational complexity acts as the modern analogue to thermodynamic efficiency. It determines the intrinsic resource requirements and fundamental bounds of information processing in the physical world.

The nexus between physical processes and computational complexity finds an expression in the extended Church-Turing (ECT) thesis, which posits that a classical probabilistic Turing machine can simulate any reasonable physical computational model with at most polynomial overhead \cite{bernstein1993quantum}. In the early 1980s, Yuri Manin and Richard Feynman argued that simulating many-body quantum dynamics demands an exponential resource overhead relative to the system size \cite{manin1980computable, feynman1981simulating}. In the same period, Paul Benioff showed that a quantum Hamiltonian can implement Turing-machine dynamics \cite{benioff1980computer}. These observations jointly established the theoretical foundation for quantum computing. A key shift occurred when \citet{shor1994algorithms} showed that quantum computing could efficiently solve integer factorization, a problem whose decision variant resides in $\text{NP} \cap \text{co-NP}$ and is believed to lie beyond the reach of classical computing. This development formalizes a fundamental trilemma \cite{broome2013photonic}: the ECT thesis is false, nature prohibits the physical realization of large-scale quantum computing, or our understanding of classical complexity is still incomplete owing to an undiscovered polynomial-time factoring algorithm.
 
\begin{figure}[t]
	\includegraphics[width=\columnwidth]{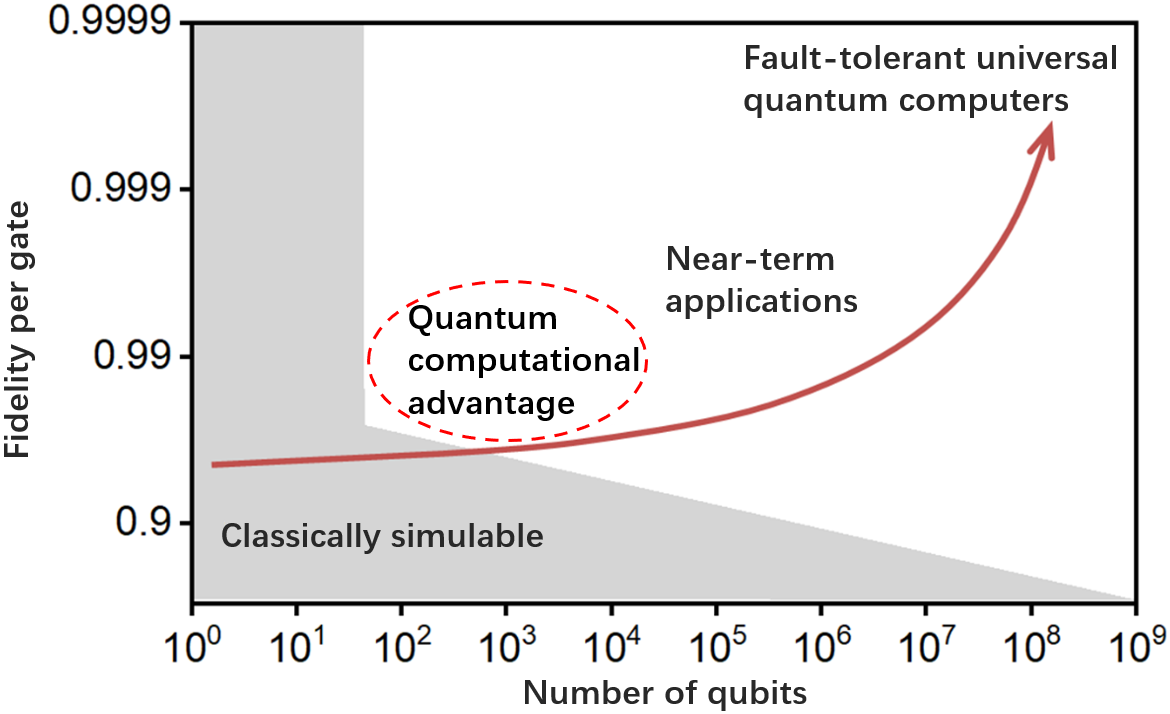}
	\caption{Quantum computational advantage acting as a waypoint on the road to fault-tolerant quantum computing.} \label{fig:map}
\end{figure}

Quantum computational advantage (QCA) denotes the experimental realization of a quantum system capable of solving a specific task at a speed exceeding that of any existing classical supercomputer. This definition \cite{palacios2019instead, preskill2012quantum} abstracts away the practical utility of the task to focus on the fundamental limits of computational throughput. The operational threshold of an ``impractically long time,'' quantified in centuries or millennia, is not static; rather, it is contingent upon both the performance of quantum hardware and the evolution of classical algorithms. In the noisy intermediate-scale quantum (NISQ) era,\footnote{\citet{preskill2018quantum} coined the acronym NISQ to describe this transitional period. Here quantum processors may be able to perform tasks beyond the reach of classical computers yet suffer from noise and a lack of fault tolerance.} QCA serves as a critical benchmark for classical intractability within finite, non-error-corrected physical systems; see Fig.~\ref{fig:map}. While the ECT thesis provides an asymptotic framework, QCA experiments demonstrate a concrete separation between quantum and classical computational capabilities.

Demonstrating QCA via Shor’s algorithm faces barriers in both algorithm-specific complexity and hardware scaling. Unlike NP-complete problems such as satisfiability, integer factorization has a distinct mathematical structure. This structure led to subexponential classical algorithms such as the general number field sieve \cite{buhler1993factoring}, as well as the theoretical possibility of a polynomial-time classical solution \cite{aaronson2013quantum}. To accommodate quantum-error-correction (QEC) overhead, standard surface-code architectures require approximately $2 \times 10^7$ physical qubits to factor an RSA-2048 key \cite{gidney2021factor}. While recent algorithmic optimizations \cite{gidney2025factor,cain2026shor} and improved QEC techniques have reduced these resource costs, the physical hardware scale remains inaccessible to current NISQ devices. Similarly, while Grover’s algorithm provides a fundamental speedup for unstructured searches \cite{grover1996fast}, its quadratic nature does not render NP-complete problems tractable. As a result, neither Shor’s nor Grover’s algorithm offers a near-term path to demonstrating QCA, necessitating the exploration of alternative, hardware-efficient sampling protocols.

Sampling problems have attracted attention owing to the lack of obvious algebraic structures that classical algorithms might exploit \cite{terhal2004adaptive, shepherd2009temporally, bremner2011classical}. A fundamental connection exists between sampling and search problems \cite{aaronson2014equivalence}: a classical computer can approximately simulate the output distribution of any quantum circuit in polynomial time if and only if it can efficiently solve every search problem that is solvable by quantum computers. Compared with problem-specific encodings, random sampling requires fewer hardware resources and executes with lower circuit depth. Moreover, approximate sampling preserves computational complexity under plausible conjectures and applies to experimental data without QEC \cite{aaronson2013the}. These characteristics make quantum approximate random sampling a compelling framework for testing the ECT thesis. Nonetheless, validating that the experimental output distribution matches the ideal one continues to pose a challenge, in contrast to problems such as factorization, which admit efficient classical verification.

Boson sampling, proposed by \citet{aaronson2013the}, established a theoretical foundation for achieving QCA with linear optics. To distinguish it from later variants, this protocol is referred to as standard, Fock-state, or Aaronson-Arkhipov boson sampling. The setup involves injecting indistinguishable single photons into a linear-optical interferometer and sampling the output distribution with single-photon detectors. The probability of obtaining a specific output configuration is proportional to the absolute square of the permanent of a submatrix. Evaluating this matrix function is \#P hard \cite{valiant1979the}. Building on this mathematical hardness, \citet{aaronson2013the} proved that efficient exact classical simulation of this sampling task implies a collapse of the polynomial hierarchy (PH) to its third level. Furthermore, extending this to approximate sampling implies a similar collapse, provided that specific complexity-theoretic conjectures regarding Gaussian permanents hold. Because the computational cost scales exponentially with the photon number, intermediate-scale devices approach the threshold of exact classical intractability. Rather than performing universal quantum computation, these networks are predicted to sample distributions that are classically intractable, which would challenge the ECT thesis if demanding experimental conditions are met \cite{rohde2014will, shchesnovich2014conditions}.

Random circuit sampling (RCS) provides an alternative framework for demonstrating QCA, where the objective is to sample from the output distribution of a quantum circuit comprising random gates \cite{boixo2018characterizing, neill2018blueprint}. The first large-scale implementation of this paradigm employed the Sycamore processor, a two-dimensional array of 53 superconducting transmon qubits \cite{arute2019quantum}. Operating at a circuit depth of 20, the processor generated $10^6$ samples in 200 s with an estimated fidelity of 0.2\%. Initial projections suggested that a state-of-the-art supercomputer would require \num{10000} years to replicate this task. However, \citet{pednault2019leveraging} argued that the simulation could be completed in several days by exploiting secondary storage. Subsequent tensor-network algorithms employed extensive parallelization and optimized contraction strategies to efficiently simulate these circuits, challenging the initial QCA claims \cite{huang2020classical,liu2021closing,kalachev2021multi,pan2022simulation,pan2022solving,liu2024verifying}. In particular, \citet{zhao2025leapfrogging} deployed advanced tensor-network algorithms on graphics processing units (GPUs) to simulate the Sycamore RCS task 7 times faster than the quantum hardware. A subsequent result from the same group, \citet{fu2024achieving}, produced $3 \times 10^6$ samples at the target fidelity in 17 s and 0.29 kWh, below Sycamore's 600 s and 4.3 kWh.

\begin{figure}[t]
	\includegraphics[width=\columnwidth]{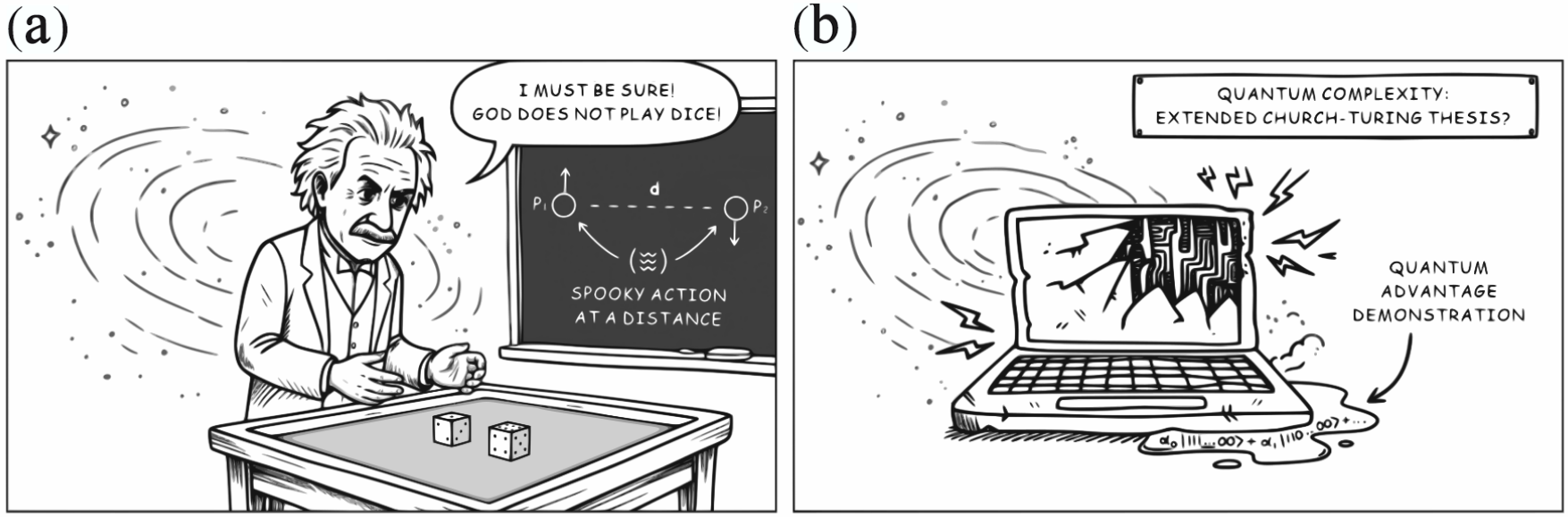}
	\caption{Analogy between verifying quantum nonlocality and demonstrating QCA. Just as Bell tests systematically closed loopholes to refute local realism, the competition between quantum hardware and classical simulation provides increasingly solid evidence challenging the extended Church-Turing thesis. (a) Sketch about the debate on quantum completeness, which evolved into experimental Bell tests that confirmed nonlocality. (b) Sketch showing that QCA experiments aim to demonstrate a separation in computational power before the advent of fault-tolerant quantum computers, serving as a Bell test for the physical limits of computing.} \label{fig:bell_qca}
\end{figure}

This dynamic highlights the fact that the threshold for QCA shifts continuously, redefined by the interplay between quantum and classical systems. RCS experiments have scaled to on the order of 100 qubits at depths up to 40 cycles \cite{wu2021strong, zhu2022quantum, morvan2024phase, gao2025establishing, google2025constructive}, entering regimes that challenge current tensor-network methods. However, a fundamental theoretical caveat remains: in the absence of active QEC, finite-size RCS experiments subject to constant error rates make it difficult to rigorously exclude the possibility of efficient approximate classical simulations \cite{gao2018efficient, zhou2020limits, ayral2023density, aharonov2023polynomial}. This cycle, where advances in quantum hardware necessitate continual improvements in classical algorithms, epitomizes the NISQ era \cite{preskill2018quantum, bharti2022noisy}.

The competition between noisy quantum systems and classical simulation algorithms draws a direct analogy to historical efforts to demonstrate a loophole-free Bell test \cite{harrow2017quantum}. Just as Bell tests evaluate quantum mechanics against local realism, QCA experiments test the ECT thesis. In both contexts the goal extends beyond mere experimental demonstrations to the rigorous closure of theoretical loopholes. Such vulnerabilities include the simulation loophole in QCA, where classical algorithms exploit hardware noise to efficiently replicate quantum outputs, paralleling the detection and locality loopholes in Bell tests. As illustrated in Fig.~\ref{fig:bell_qca}, the pursuit of QCA functions as a modern continuation of the quest to establish an absolute separation between quantum and classical physical descriptions.

This analogy naturally extends to the distinct technical challenges imposed by different physical platforms. Past Bell tests faced two primary hurdles: the detection loophole requiring high measurement efficiency and the locality loophole demanding sufficient spatial separation. While optical systems had long closed the locality loophole owing to their long-distance transmission capabilities, they realized loophole-free Bell tests only after addressing the detection efficiency challenge \cite{shalm2015strong, giustina2015significant}. In contrast, solid-state systems with high-fidelity readout satisfied these stringent conditions by overcoming the locality loophole via complex remote interconnections \cite{hensen2015loophole, storz2023loophole}. A similar dichotomy persists in the context of QCA. For superconducting circuits the dominant bottleneck is the gate fidelity and coherence time required to maintain extensive entanglement depth \cite{zlokapa2023boundaries,morvan2024phase}. For optical systems the primary challenge mirrors their history in Bell tests: overcoming photon loss to ensure high detection efficiency. In this review we focus on photonic boson sampling.

\subsection{From boson to boson sampling} 

In 3D space all quantum entities, ranging from fundamental particles like photons and electrons to collective excitations such as phonons, are either fermions or bosons based on their spin statistics. Although individual particles follow simple rules, their assembly into many-body systems generates intractable macroscopic behavior. Standard paradigms attribute this complexity to interparticle interactions. For instance, obtaining exact numerical solutions for the Hubbard model \cite{hubbard1963electron, gutzwiller1963effect, kanamori1963electron} or the Bose-Hubbard model \cite{gersch1963quantum}, which describe strongly correlated fermions or bosons on a lattice, remains a substantial challenge for classical computers. Such computations restrict exact solutions to systems with a few dozen particles \cite{yamada200516}. It is therefore natural to assume that removing these interactions renders the system tractable.\footnote{QCA may also be achieved through interacting fermions \cite{cai2020resource,cade2020strategies} or by engineering special noninteracting fermionic states \cite{shchesnovich2015boson, ivanov2017computational, ivanov2020complexity, oszmaniec2022fermion}.} Indeed, for noninteracting fermions, antisymmetry under exchange makes the many-body wave function a Slater determinant, a structure computable in polynomial time using standard linear algebra techniques. A distinct computational challenge arises with noninteracting bosons. Owing to the permutation symmetry of identical bosons, their sampling probability is governed by the permanent of a matrix \cite{troyansky1996permanent, scheel2004permanents}, which resembles the determinant but lacks the alternating sign structure. This subtle algebraic difference elevates the computational complexity of noninteracting bosonic amplitudes from polynomial-time solvable to \#P hard, forming the theoretical bedrock of boson sampling.

\begin{figure}[t]
	\includegraphics[width=\columnwidth]{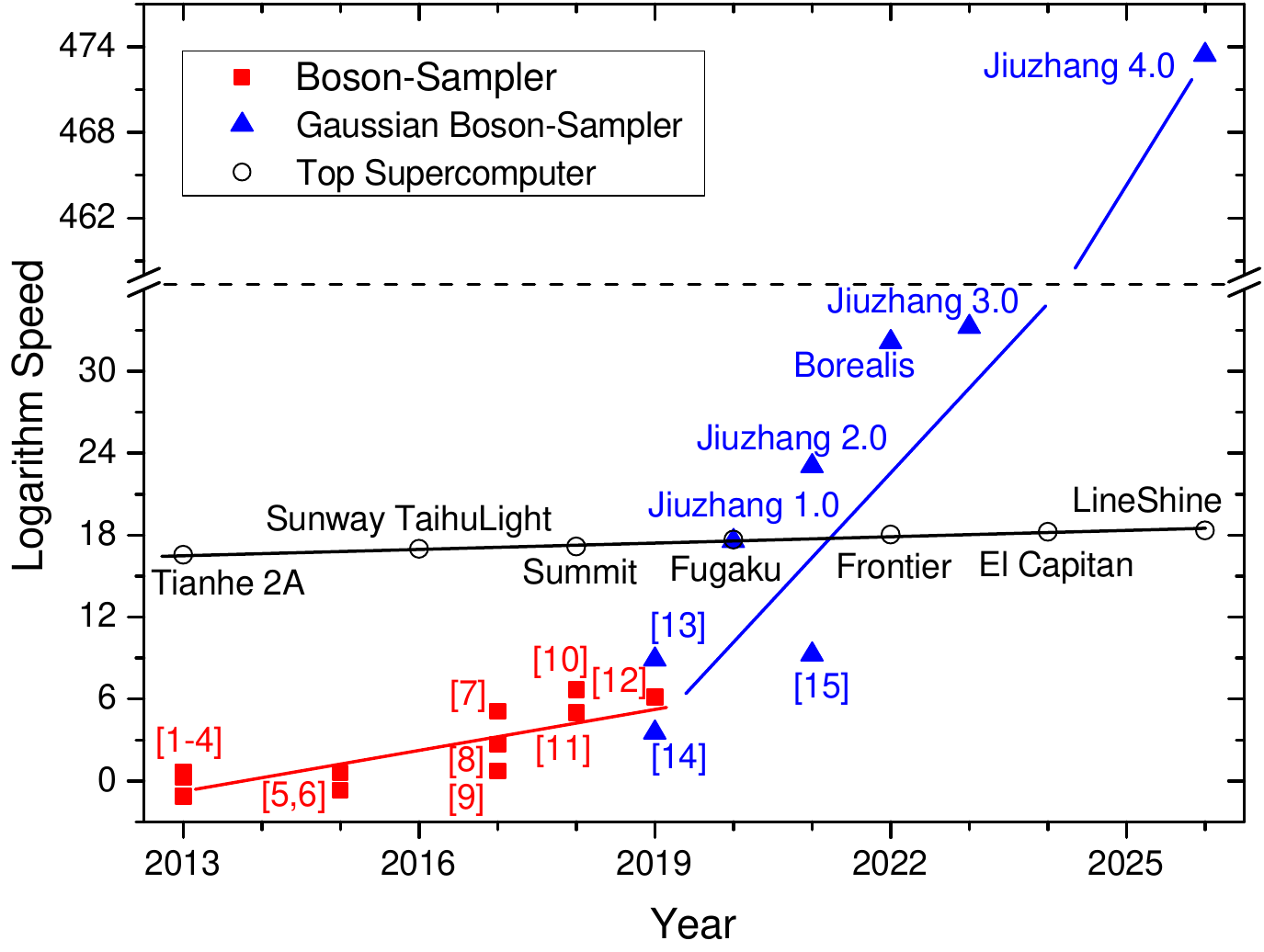}
	\caption{Performance evolution of experimental Fock boson sampling (FBS) and GBS. Benchmarks compare these platforms against the fastest known exact-simulation algorithms, which follow time complexities of $O(n 2^{n})$ for FBS \cite{clifford2018classical} and $O(m n^3 2^{n/2})$ for GBS \cite{quesada2022quadratic,bulmer2022boundary}. In these time complexities, $n$ represents the photon number and $m$ denotes the mode number. The empty circles indicate the maximal LINPACK performance (Rmax), which measures the number of floating-point operations that a computer can execute per second. The level of device integration in classical computers faces the limits of Moore's law, resulting in a comparatively shallow trend in logarithmic computing speed growth. In contrast, GBS avoids this limitation and has exceeded the exact-simulation speed of the world's fastest supercomputer. [1]--[4] Data from \citealt{broome2013photonic}, \citealt{tillmann2013experimental}, \citealt{spring2013boson}, and \citealt{crespi2013integrated}. [5], [6] Data from \citealt{tillmann2015generalized}, and \citealt{bentivegna2015experimental}. [7] Data from \citealt{wang2017high}. [8] Data from \citealt{he2017time}. [9] Data from \citealt{loredo2017boson}. [10] Data from \citealt{wang2018toward}. [11] Data from \citealt{zhong201812}. [12] Data from \citealt{wang2019boson}. [13] Data from \citealt{zhong2019experimental}. [14] Data from \citealt{paesani2019generation}. [15] Data from \citealt{arrazola2021quantum}. Jiuzhang 1.0, \citealt{zhong2020quantum}. Jiuzhang 2.0, \citealt{zhong2021phase}. Borealis, \citealt{madsen2022quantum}. Jiuzhang 3.0, \citealt{deng2023gaussian}. Jiuzhang 4.0, \citealt{liu2026gaussian}.} \label{fig:boson_sampling_history}
\end{figure}

Experimental demonstrations of boson sampling began with its simplest instance ($n=2$): the Hong-Ou-Mandel (HOM) effect \cite{hong1987measurement}. When two identical photons enter a balanced beam splitter, they coalesce and exit the same port. This bunching behavior is a distinct quantum phenomenon devoid of a classical analogue. While this effect is efficient to simulate on classical computers, it constitutes the fundamental building block of multiphoton interference \cite{kok2007linear, pan2012multiphoton}. After the work of \citet{aaronson2013the}, four independent groups reported the first proof-of-principle boson-sampling implementations, all with three photons \cite{crespi2013integrated,spring2013boson,tillmann2013experimental,broome2013photonic}. Their demonstrations confirmed that amplitudes of three-photon processes are governed by the permanents of $3 \times 3$ complex matrices. Extending these protocols to achieve QCA, however, risked the exponential decay of coincidence rates due to photon loss.

To circumvent the efficiency bottlenecks of single-photon sources, theorists proposed alternative sampling paradigms. These variants include lossy boson sampling (LBS), scattershot boson sampling (SBS), and Gaussian boson sampling (GBS). Among these variants GBS provides a highly scalable alternative. Instead of relying on inefficient single-photon inputs, it utilizes squeezed-vacuum states. In mathematical terms the sampling probability in GBS is governed by the hafnian (a generalization of the permanent) or the Torontonian (for threshold detection); both are \#P hard. From a physical perspective, this approach is advantageous because generating squeezed light is more efficient than heralding single photons, offering a scalable path to achieving QCA.

GBS has been realized in a series of increasingly complex experimental demonstrations, as summarized in Fig.~\ref{fig:boson_sampling_history}. \citet{zhong2020quantum} reported the first photonic QCA demonstration using the Jiuzhang processor, which injected 50 squeezed states into a 100-mode interferometer and registered up to 76 photon clicks at the output. Initial benchmarking indicated that exact classical simulation of this task would require billions of years on state-of-the-art supercomputers. Subsequent hardware iterations, Jiuzhang 2.0 and 3.0, scaled this capacity, registering up to 113 \cite{zhong2021phase} and 255 photon clicks \cite{deng2023gaussian}, respectively. In an alternative approach, \citet{madsen2022quantum} developed Borealis, a programmable temporal-encoding architecture that registered up to 219 photons. These scaling efforts have established GBS in a regime where exact classical simulation is infeasible.

The boundary of QCA in GBS continues to evolve. Following the release of earlier Jiuzhang experiments, classical algorithms advanced to achieve quadratic speedups in exact GBS simulation \cite{quesada2022quadratic, bulmer2022boundary}. However, these initial QCA thresholds were subsequently challenged by approximate simulation methods that exploit experimental imperfections such as photon loss \cite{popova2021cracking, martinez2023classical}. Tensor-network approaches, in particular, have demonstrated the ability to reproduce samples from the GBS experiments (Jiuzhang 1.0--3.0 and Borealis) with comparable error rates within hours on supercomputers \cite{liu2023simulating, oh2024classical}. In response, the latest Jiuzhang 4.0 experiment \cite{liu2026gaussian} increased both the number of modes and the detected photon clicks, thereby pushing the operational regime into a domain that challenges current state-of-the-art classical approximations. This persistent competition highlights the notion that sustaining QCA demands continuous growth in system scale together with stringent suppression of imperfections to stay ahead of rapidly improving classical approximations.

\subsection{Practical photonic quantum computing}

The criteria of \citet{divincenzo2000physical} outlined the fundamental conditions for universal quantum computation. In optical systems deterministic entangling operations between single photons require strong optical nonlinearities, which are absent at the single-photon level in natural materials. \citet{knill2001scheme} showed that linear optics, augmented with auxiliary photons and feedforward conditioned on measurement outcomes, can induce effective nonlinearities, albeit at the cost of probabilistic gate operations. To mitigate this resource overhead, theoretical proposals shifted toward measurement-based architectures that utilize large-scale cluster states encoded in discrete variables \cite{raussendorf2001one} or continuous variables \cite{menicucci2006universal}. Subsequent experimental advances, such as the generation of 18-qubit entanglement \cite{wang201818}, high-fidelity 20-mode unitary transformations \cite{taballione202320}, and large-scale two-dimensional (2D) continuous-variable (CV) cluster states \cite{larsen2019deterministic,asavanant2019generation}, have demonstrated key components of these architectures. However, achieving fault-tolerant universal quantum computation imposes stringent efficiency requirements on these hardware components \cite{rudolph2017optimistic,pelucchi2022potential,flamini2019photonic}. Such hardware constraints influenced the pursuit of QCA via sampling models, which require fewer physical resources and provide an experimentally accessible regime to probe the limits of classical simulation \cite{hangleiter2022computational,larose2026brief}.

Unlike standard decision problems, boson sampling generates outputs governed by probability distributions over exponentially large state spaces, for which efficient classical simulation is conjectured to be intractable. Motivated by this computational complexity, subsequent research mapped domain-specific problems onto such probability distributions. Proposed applications include identification of dense subgraphs \cite{arrazola2018using}, simulation of molecular vibronic spectra \cite{huh2015boson}, and construction of feature maps for quantum machine learning \cite{schuld2019quantum,schuld2020measuring}. For vibronic spectra \cite{oh2024quantumnp} and certain graph problems \cite{oh2024quantumprxq}, efficient classical algorithms exploiting the intrinsic mathematical structures of the target problems have been developed, restricting the domain of potential quantum advantage in these specific applications.

The physical hardware developed for boson sampling, including quantum light sources, multimode interferometers, and photon-number-resolving detectors, shares its core primitives with proposed architectures for optical fault-tolerant quantum computing (FTQC). Experimental techniques refined for GBS can be adapted to generate and manipulate non-Gaussian states for bosonic encodings such as Gottesman-Kitaev-Preskill (GKP) states \cite{larsen2025integrated}. These explorations mark a transition from sampling-based QCA demonstrations toward the state-preparation protocols required for FTQC, although the photon-loss levels and the finite squeezing of these generated states have not yet reached fault-tolerance thresholds. In superconducting microwave cavities, bosonic codes have reached \cite{ofek2016extending} and surpassed \cite{sivak2023real, ni2023beating} the quantum-memory break-even point. These demonstrations rely on strong dispersive nonlinearities that lack direct analogues in the optical regime. This contrast promotes the development of platform-specific bosonic error-correction strategies for optical hardware.

\subsection{Outline}

Boson sampling has evolved from a theoretical concept into large-scale experimental demonstrations, driving the development of diverse optical quantum computing technologies. This review presents a comprehensive exploration of this progression and explores pathways toward practical applications and FTQC. For broader context see the examinations of early introductions \cite{gard2015introduction,brod2019photonic} and recent progress \cite{oh2025recent}, as well as broader discussions of QCA \cite{lund2017quantum,harrow2017quantum,hangleiter2022computational,larose2026brief}.

The remainder of this review is organized as follows. Sec.~\ref{sec:sampling_time} establishes the theoretical foundation of boson sampling alongside the computational boundaries defined by exact classical algorithms. To bridge the gap between theory and experiment, Sec.~\ref{sec:architectures} compares distinct photonic circuit encodings, while Sec.~\ref{sec:strategies} introduces sampling protocols tailored to mitigate physical inefficiencies. Sec.~\ref{sec:tech} details the most relevant quantum hardware. Because establishing a computational advantage requires classical alternatives to be ruled out, Sec.~\ref{sec:verification} discusses methods for verifying quantum outputs, and Sec.~\ref{sec:simulation} analyzes the resilience of current platforms against approximate classical algorithms. Moving beyond complexity benchmarks, Sec.~\ref{sec:near-term} explores practical near-term applications based on boson sampling, and Sec.~\ref{sec:toward} examines how the maturation of this hardware provides the essential foundation for photonic FTQC. Finally, Sec.~\ref{sec:outlook} concludes by highlighting future challenges and opportunities.

\section{Boson sampling} \label{sec:sampling_time}

The standard boson-sampling model provides a foundational framework for demonstrating QCA with linear optics. This section examines the underlying architecture and computational complexity of the model. The intractability of the sampling task arises from the correspondence between multiphoton interference and the \#P-hard permanent, a mathematical principle that extends to subsequent boson-sampling variants. Translating this computational hardness into a physical demonstration requires precise control over hardware parameters, including photon number, circuit size, and optical efficiency. Establishing the threshold for QCA involves contrasting these physical requirements against the exponential time scaling of exact classical solvers. Detailed discussions of alternative boson-sampling models and classical approximation benchmarks are deferred to Secs.~\ref{sec:strategies} and \ref{sec:simulation}, respectively.

\begin{figure}[t]
	\includegraphics[width=0.95\columnwidth]{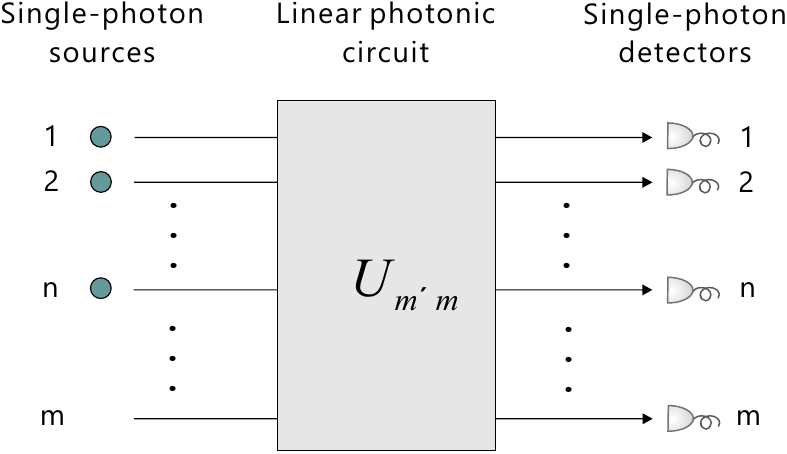}
	\caption{Standard boson-sampling model. $n$ identical single photons are injected into an $m$-mode passive linear photonic circuit. The output multimode multiphoton entangled states are sampled via $n$-fold coincidence photodetection.} \label{fig:bs_model}
\end{figure}

\subsection{Theoretical model}

In standard boson sampling, $n$ indistinguishable photons enter an $m$-mode linear-optical interferometer and are detected at the output ports, as depicted in Fig.~\ref{fig:bs_model}. The interferometer comprises phase shifters and beam splitters implementing a Haar-random unitary matrix $U$. The photon creation operator $\hat{a}^\dag_i$ for the $i$th mode evolves according to the linear transformation
\begin{align}
	\hat{a}^\dag_i \to \sum_{j=1}^m U_{i,j} \hat{a}^\dag_j.
\end{align}

Consider an input state expressed in the occupation-number representation \mbox{$\ket{S}=\ket{s_1,\dots,s_m}$}, where $s_i$ denotes the photon number in the $i$th mode. Photon-number conservation implies that $\sum_{j=1}^m s_j = n$. After the lossless linear-optical transformation, the output state $\ket{\varphi_\mathrm{out}}$ becomes a superposition of all possible photon-number configurations,
\begin{align} \label{eq:output_dist}
	\ket{\varphi_\mathrm{out}} = \sum_{i=1}^{|\Phi|}\alpha_i \ket{T_i}.
\end{align}
In Eq.~\ref{eq:output_dist} \mbox{$\ket{T_i} = \ket{t_1,\dots,t_m}$} represents a basis state satisfying $\sum_{j=1}^m t_j = n$ and $\Phi$ denotes the set of all such configuration vectors. The Hilbert-space dimension scales as
\begin{align} \label{eq:bs_dim}
	|\Phi|=\binom{m+n-1}{n}.
\end{align}
The transition amplitude $\alpha_i$ for a specific output state is given as \cite{troyansky1996permanent}
\begin{align} \label{eq:pr_event}
	\alpha_i = \frac{\text{Per}(U_{S,T_i})}{\sqrt {\prod_{j = 1}^m s_j! t_j!} },
\end{align}
where $\text{Per}$ denotes the permanent. The matrix $U_{S,T_i}$ is an $n\times n$ submatrix formed by repeating the $k$th row $s_k$ times and the $l$th column $t_l$ times from $U$ for all $1 \le k, l \le m$.

In dilute regimes, photon bunching probabilities diminish and collision-free outcomes with at most one photon per mode dominate. Threshold detectors therefore suffice for standard implementations, although photon-number-resolving (PNR) detectors can enhance sampling rates and fidelity, as detailed in Sec.~\ref{sec:strategies}. Assuming the standard single-photon input configuration where $s_j \in \{0,1\}$, the transition amplitude for these output events simplifies to $\text{Per}(U_{S,T_i})$. Despite this mathematical connection, boson sampling does not serve as an efficient quantum algorithm for computing specific permanents. Because the output state space $|\Phi|$ grows exponentially, the probability of observing any single target configuration decays accordingly. Extracting the modulus of the permanent from a single transition probability with sufficient precision requires an exponential number of experimental runs. This sampling bottleneck prevents boson sampling from serving as a practical algorithm for an exact permanent computation.

\begin{table*}[!htb]
	\centering
	\caption{Matrix functions and their respective classical complexities.}
	\label{tab:functions}
	\begin{ruledtabular}
		\begin{tabular}{c c c c c}
			Graphs & Functions & Definitions & Complexities & References \\
			\midrule
			\multirow{5}{*}{Bipartite} & Determinant\footnotemark[1]\footnotemark[2]\footnotemark[3] & ${\text{Det}}(N) = \sum\limits_{\sigma \in {\text{PMP}}} {\operatorname{sgn} (\sigma )} \prod\limits_{i = 1}^n {{N_{i\sigma (i)}}} $ & $O({n^3})$ & \citealt{strang2006linear} \\
			& Permanent\footnotemark[1]\footnotemark[2] & ${\text{Per}}(N) = \sum\limits_{\sigma \in {\text{PMP}}} {\prod\limits_{i = 1}^n {{N_{i\sigma (i)}}} } $ & $O(n{2^n})$ & \citealt{ryser1963combinatorial} \\
			& Immanant\footnotemark[1]\footnotemark[2]\footnotemark[4] & ${\text{Im}}{{\text{m}}^{\{ \lambda \} }}(N) = \sum\limits_{\sigma \in {\text{PMP}}} {{\chi ^{\{ \lambda \} }}(\sigma )} \prod\limits_{i = 1}^n {{N_{i\sigma (i)}}} $ & Variable & \citealt{curticapean2021full} \\
			\midrule
			\multirow{5}{*}{Complete} & Pfaffian\footnotemark[1]\footnotemark[2]\footnotemark[3] & ${\text{Pf}}(N) = \sum\limits_{\sigma \in {\text{PMP}}} {\operatorname{sgn} (\sigma )\prod\limits_{(i,j) \in \sigma } {{N_{i, j}}} } $ & $O({n^3})$ & \citealt{wimmer2012algorithm} \\ 
			& Hafnian\footnotemark[1]\footnotemark[2] & ${\text{Haf}}(N) = \sum\limits_{\sigma \in {\text{PMP}}} {\prod\limits_{(i,j) \in \sigma } {{N_{i, j}}} } $ & $O({n^3}{2^{n/2}})$ & \citealt{bjorklund2019faster} \\
			& Loop hafnian\footnotemark[1]\footnotemark[5] & ${\text{LHaf}}(N) = \sum\limits_{\sigma \in {\text{SPM}}} {\prod\limits_{(i,j) \in \sigma } {{N_{i, j}}} } $ & $O({n^3}{2^{n/2}})$ & \citealt{bjorklund2019faster} \\		
			\midrule
			\multirow{5}{*}{Hybrid} & Bristolian\footnotemark[6]\footnotemark[7] & ${\text{Brs}}(A,E) = \sum\limits_{Z \in {\text{P}}} {{{( - 1)}^{m - \left| Z \right|}}{\text{Per}}({{[{A_{(Z)}}]}^\dag }{A_{(Z)}} + E)} $ & $O(n{2^{n + m}})$ & \citealt{bulmer2022threshold} \\	
			& Torontonian\footnotemark[6]\footnotemark[8] & ${\text{Tor}}(M) = \sum\limits_{Z \in {\text{P}}} {\frac{{{{( - 1)}^{m - \left| Z \right|}}}}{{\sqrt {{\text{Det}}(I - {M_{(Z)}})} }}} $ & $O({m^{1.0691}}{2^m})$ & \citealt{kaposi2021polynomial} \\
			& Loop Torontonian\footnotemark[6]\footnotemark[8]\footnotemark[9] & ${\text{LTor}}(M,\gamma ) = \sum\limits_{Z \in {\text{P}}} {{{( - 1)}^{m - \left| Z \right|}}\frac{{\exp (\gamma_{(Z)}^t{{[I - {M_{(Z)}}]}^{ - 1}}\gamma_{(Z)}^{*}/2)}}{{\sqrt {{\text{Det}}(I - {M_{(Z)}})} }}} $ & $O({m^3}{2^m})$ & \citealt{bulmer2022threshold} \\
		\end{tabular}
	\end{ruledtabular}
	\footnotetext[1]{$N \in {\mathbb{C}^{n \times n}}$ is the biadjacency matrix of a bipartite graph or the adjacency matrix of a complete graph (skew-symmetric for Pf).}
	\footnotetext[2]{PMP is the set of perfect matchings of a bipartite or complete graph without loops.}
	\footnotetext[3]{$\operatorname{sgn} (\sigma )$ is the sign or parity function of the elements $\sigma $.}
	\footnotetext[4]{${\chi ^{\{ \lambda \} }}(\sigma )$ is the irreducible character $\lambda $ of the elements $\sigma $.}
	\footnotetext[5]{SPM is the set of perfect matchings of a complete graph with loops.}
	\footnotetext[6]{P is the power set of a finite integer set $[m] = \{1,2,...,m\}$, while $\left| Z \right|$ is the element number of set ${Z \in {\text{P}}}$.}
	\footnotetext[7]{$A \in {\mathbb{C}^{m \times n}}$ and $E \in {\mathbb{C}^{n \times n}}$ are two matrices, and ${A_{(Z)}}$ is a selection of the rows of $A$ according to the elements of $Z$.}
	\footnotetext[8]{$M \in {\mathbb{C}^{2m \times 2m}}$ is a matrix, while ${M_{(Z)}}$ is a selection of both the rows and columns according to the elements of $Z$ and $m+Z$.}
	\footnotetext[9]{$\gamma \in {\mathbb{C}^{2m \times 1}}$ is a vector, while ${\gamma _{(Z)}}$ is a selection of the rows of $\gamma$ according to the elements of $Z$ and $m+Z$.}
\end{table*}

\subsection{Hardness argument} \label{sec:hardness}

The output probabilities in boson sampling depend on \#P-hard functions such as the permanent or hafnian. Their computational hardness underpins the conjectured classical intractability of the sampling task. This subsection outlines the classical hardness proofs for standard boson sampling under exact and approximate conditions, details the transition from the dilute to the saturated regime, and concludes with generalizations to GBS. Detailed backgrounds and extensive discussions were given by \citet{aaronson2013the} and in related reviews \cite{hangleiter2022computational,lund2017quantum}.

Assuming a classical polynomial-time algorithm can sample exactly from the ideal boson-sampling distribution, Stockmeyer's counting algorithm could approximate the sampling probability $p=|\langle T_i | \varphi(U) |S \rangle|^2$ within the complexity class $\mathrm{BPP}^{\mathrm{NP}}$. This technique yields a multiplicative approximation with an error margin $\varepsilon$ in polynomial time using an $\mathrm{NP}$ oracle. The estimated probability $\hat{p}$ satisfies $(1 - \varepsilon)p \leq \hat{p} \leq (1 + \varepsilon)p$. Because computing or approximating this probability to such precision is \#P hard, the exact sampling assumption implies that $\mathrm{P}^{\mathrm{\#P}} \subseteq \mathrm{BPP}^{\mathrm{NP}}$. Combined with Toda's theorem, which states that $\mathrm{PH} \subseteq \mathrm{P}^{\mathrm{\#P}}$, this relation forces $\mathrm{PH} \subseteq \mathrm{BPP}^{\mathrm{NP}}$. This consequence would collapse the PH to its third level, an outcome widely considered to be implausible.

Although the exact sampling proof avoids unproven conjectures, physical noise and photon loss render exact sampling unattainable. Approximate sampling instead considers a distribution $D_U^{\prime}$ whose total variation distance from the ideal distribution $D_U$ is bounded by $\varepsilon$, such that $||D_U^{\prime} - D_U|| \leq \varepsilon$. If a classical algorithm can sample from $D_U^{\prime}$ in polynomial time, Stockmeyer's algorithm yields an additive-error estimate of the ideal probabilities. Deriving computational hardness for approximate sampling therefore relies on two theoretical conjectures. The permanent anticoncentration conjecture (PACC) posits that the permanent of a complex Gaussian matrix $X \sim \mathcal{N}(0,1)_\mathbb{C}^{n \times n}$ avoids clustering near zero and satisfies
\begin{equation} \label{eq:pacc}
	\Pr\left(|\text{Per}(X)| < \frac{\sqrt{n!}}{\text{poly}(n, 1/\delta)}\right) < \delta.
\end{equation}
This property bounds the probability of vanishing permanents, ensuring that additive errors translate into multiplicative errors in most instances. The permanent-of-Gaussians conjecture (PGC) asserts that approximating $|\text{Per}(X)|^2$ within a multiplicative error remains \#P hard for a $1-\delta$ fraction of Gaussian instances $X$. Assuming that an efficient approximate sampler exists, these conjectures allow for an argument analogous to the exact case, leading to a PH collapse.

In the dilute regime, where the mode number scales as $m = \omega(n^5)$ or, under plausible assumptions, $m = \omega(n^2)$, submatrices of a Haar-random unitary matrix approximate complex Gaussian matrices. This Gaussian approximation acts as a hiding mechanism: an efficient approximate sampler cannot know which of the exponentially many output probabilities encodes the instance of interest. The PGC remains open in this regime, although the gap continues to narrow from both the hardness side \cite{bouland2022noise, bouland2025exponential} and the algorithmic side \cite{koehler2026approximating}. The PACC was until recently supported by numerical evidence extending to $n=35$ \cite{lundow2022efficient}. To investigate anticoncentration \citet{aaronson2013the} computed the first two moments of the output probabilities $p_U(T)$. The normalized second-moment ratio $P_2 = \mathbb{E}[p_U(T)^2] / (\mathbb{E}[p_U(T)])^2$ scales as $n + 1$ in the dilute limit. Via the Paley-Zygmund inequality, this scaling yields a weak anticoncentration bound of $\Omega(1/n)$. Extending this moment method yielded further partial progress \cite{nezami2021permanent}, but a full resolution required an entirely different route. \citet{koehler2026anticoncentration} recently reported a proof of the PACC by comparing the squared permanent to the squared determinant of the same Gaussian matrix in Laplace-transform stochastic order. This comparison transfers the determinant's classically known ($\Gamma$-product) anticoncentration to the permanent. The dilute-regime hardness argument now rests on the PGC alone.

In the saturated regime $m = \Theta(n)$, the operating space of current experiments, the Gaussian approximation fails. Typical outputs in this configuration feature $\Theta(n)$ occupied modes. Their probabilities $p_T$ encode squared permanents of $n \times n$ submatrices containing column repetitions that reflect photon collisions. To establish average-case hardness for such repetition-bearing submatrices, \citet{bouland2026complexity} introduced the subunitary permanent estimation with repetitions (SUPER) conjecture. The SUPER conjecture serves as an analogue to the PGC. Translating additive estimates into multiplicative approximations still requires strong anticoncentration. Using the representation theory of the unitary group, \citet{mhiri2026boson} proved that the normalized second-moment ratio $P_2$ converges to an $O(1)$ constant in the saturated regime. Via the Paley-Zygmund inequality, this constant scaling yields a strong anticoncentration bound that is independent of the photon number $n$. Combined with the SUPER conjecture, this rigorous anticoncentration property \cite{kolarovszki2026general} completes the hardness argument, producing the same PH collapse for approximate sampling in experimental setups.

Similar theoretical frameworks establish the computational hardness for GBS, where squeezed-vacuum states replace the Fock-state inputs of standard boson sampling. Consequently, sampling probabilities depend on the \#P-hard hafnian function, defined in Table~\ref{tab:functions}, rather than the permanent. Initial hardness evidence for GBS in the dilute regime was established by \citet{hamilton2017gaussian}. \citet{grier2022complexity} established approximate hardness at $m=\Theta(n^2)$ using a bipartite GBS construction. In this setup, two independent circuits injected with two-mode squeezed states realize arbitrary complex Gaussian transfer matrices. This approach avoids the symmetric-submatrix obstruction and simplifies the hiding mechanism. In a standard scenario where each mode receives a single-mode squeezed state, \citet{shou2026proof} proved the hiding conjecture for GBS. They showed that its $o(\sqrt{m})$-order submatrices approach symmetric complex Gaussian matrices within a total variation distance of $O(n/\sqrt{m})$. This was subsequently extended to an arbitrary number of squeezed input modes \cite{shou2026proof2}. Anticoncentration in GBS has likewise been sharpened by second-moment analyses of hafnians, which place the boundary for inverse-polynomial weak anticoncentration at $\Omega(n^2/\log n)$ squeezed input modes \cite{ehrenberg2025transition, ehrenberg2025second, zhao2026exact, shou2026anticoncentration}. For the saturated regime where $m=\Theta(n)$, \citet{bouland2026complexity} gave analogous hardness evidence for GBS, adopting the bipartite construction to sidestep hafnians. Addressing imperfect hardware, \citet{go2025sufficient} showed that ideal-GBS hardness persists when only $O(\log n)$ photons are lost on average, using polynomial interpolation and extrapolation techniques. Note that standard boson sampling reaches the same threshold far more directly, just by postselecting on no-loss events, a shortcut unavailable for GBS.

\subsection{Experimental performance}

The sampling rate of a standard boson-sampling device depends on two principal parameters. The first parameter is the overall single-photon efficiency $\eta$. In a linear-optical network, optical losses commute to the input or output ports provided that they are uniform across all modes. Under this assumption, the efficiencies associated with single-photon generation, transmission, coupling, and detection are captured by the single overall parameter $\eta$. The second parameter is the experimental repetition rate $R$, which is constrained by the pulse rate of quantum light sources, the architecture of the optical network, and the dead time of the single-photon detectors. The average time required to obtain an $n$-photon coincidence event is given as
\begin{align} \label{eq:tau_q}
	\tau_\mathrm{q} = \frac{1}{\eta^n R}.
\end{align}
This exponential scaling in sampling time illustrates the resource overhead imposed by subunity efficiency. Increasing the repetition rate $R$ provides a linear enhancement to the sampling rate and relaxes hardware constraints at small scales, yet it cannot overcome the exponential penalty caused by photon loss. From a computational perspective, this physical attenuation counters the $O(n 2^n)$ time complexity of Ryser's algorithm executing on classical hardware.

\begin{figure*}[!htb]
	\includegraphics[width=2\columnwidth]{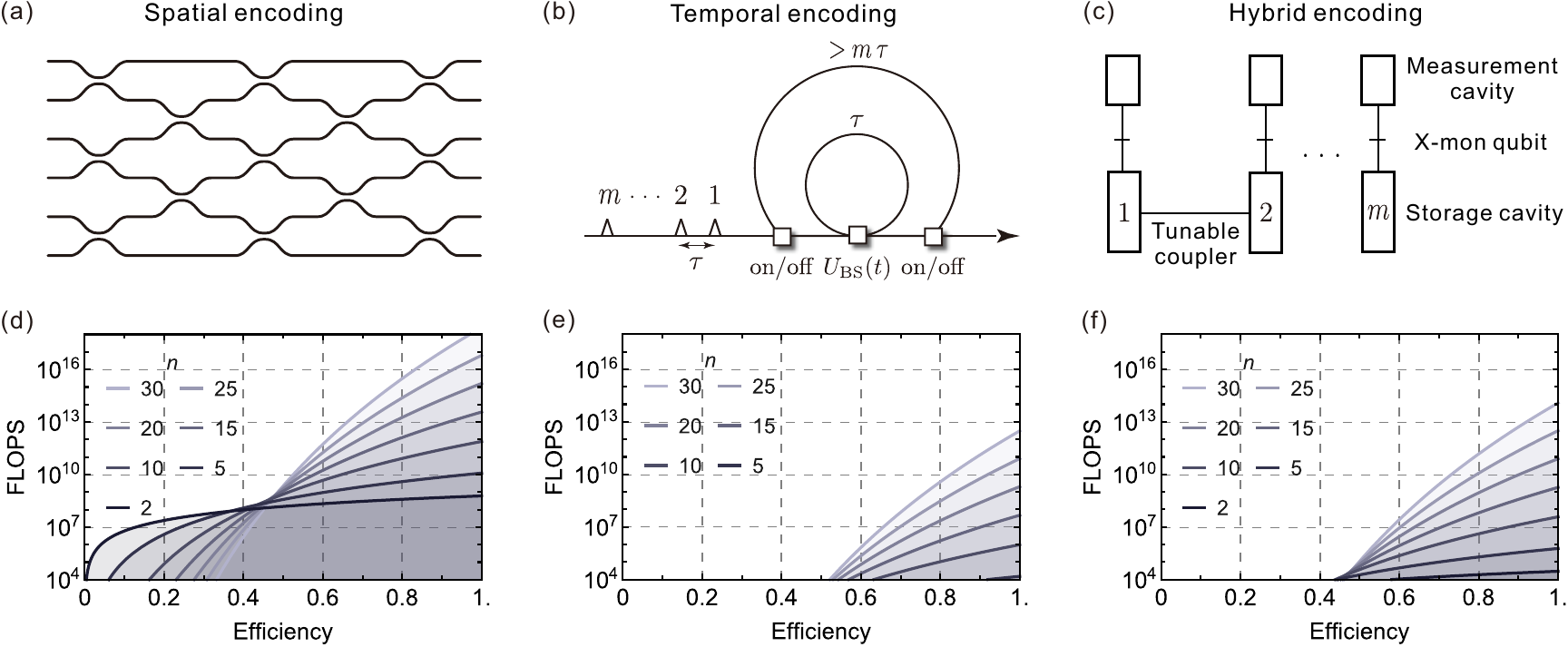}
	\caption{Conceptual boson-sampling circuits using (a) spatial encoding, (b) temporal encoding, and (c) hybrid encoding. (b) Adapted from \citealt{motes2014scalable}. (d)--(f) Corresponding quantum-vs-classical computational regimes. The horizontal axis represents the overall system single-photon efficiency $\eta$, and the vertical axis denotes classical computing power in floating-point operations per second (FLOPS). Shaded regions indicate parameter spaces where the boson sampler outperforms its classical counterpart, while the solid blue lines denote crossover boundaries ($\tau_\mathrm{q}=\tau_\mathrm{c}$) at which quantum and classical run times are equal. Assuming the standard birthday-paradox scaling $m=n^2$, the effective repetition rates are (d) $R=\SI{76}{\MHz}$ for spatial encoding, (e) $R'=\SI{76}{\MHz}/n^4$ for temporal encoding, and (f) $R'=1/(\tau_\mathrm{h} n^2)$ for hybrid encoding, with a single-gate duration $\tau_\mathrm{h}\simeq \SI{0.3}{\micro\second}$ \cite{peropadre2016proposal}.} \label{fig:circuits}
\end{figure*}

Evaluating the time required for both a quantum device and a classical computer running Ryser's algorithm to generate a valid sample formalizes this competition, as detailed in Sec.~\ref{sec:simulation}. Figure~\ref{fig:circuits}(d) plots the parameter thresholds where the quantum system breaks even with classical performance. A critical boundary emerges at $\eta = 50\%$ \cite{neville2017classical}. When the efficiency exceeds this threshold, the quantum sampling time $(1/\eta)^n$ grows slower than the classical simulation time $2^n$, allowing the quantum system to achieve an asymptotic advantage as $n$ increases. For $\eta < 50\%$, adding photons causes an exponential degradation in relative quantum performance. This simple cutoff threshold derived from standard boson sampling may not directly translate to generalized models like GBS, because classical simulations of these variants rely on different mathematical functions and advanced approximation algorithms, as detailed in Sec.~\ref{sec:GBS}. Nevertheless, the Jiuzhang 4.0 processor achieves an overall system efficiency of 51\%, enabling the detection of thousands of photon clicks and exceeding the capabilities of current approximate tensor-network simulations.

Boson sampling represents a class of finite-size demonstrations in regimes where FTQC is still infeasible. Scaling the photon number to macroscopic limits presents a physical challenge, and classical verification of the resulting large-scale entangled states becomes intractable. Finite-size demonstrations alone cannot refute asymptotic complexity conjectures \cite{rohde2014will, shchesnovich2014conditions}. As \citet{aaronson20172n} remarked, ``$2^n$ is exponential, but $2^{50}$ is finite." These sampling tasks might exhibit polynomial scaling masked by an astronomical constant factor, rather than genuine exponential complexity. Nevertheless, scaling optical systems to encompass more photons and larger interferometric networks provides robust evidence against the ECT thesis. In theory, polynomial improvements in hardware metrics, such as single-photon efficiency and gate fidelity, drive an exponential expansion of the operational gap between quantum and classical capabilities as system size grows. In terms of energy consumption, a resource analysis of standard boson sampling projects an energetic advantage before a runtime computational advantage \cite{soret2026quantum}. From a practical standpoint, developing these near-term quantum devices facilitates the exploration of specialized boson-sampling applications (detailed in Sec.~\ref{sec:near-term}) while laying the essential technological foundation for FTQC, as discussed in Sec.~\ref{sec:toward}.

\section{Photonic architectures} \label{sec:architectures}

The quantum state of a photon can be encoded across diverse degrees of freedom such as polarization, the spatial path, and the temporal mode. Boson sampling can exploit these properties in isolation or combination. This section analyzes the required system efficiency and photon number for each encoding scheme to achieve QCA when benchmarked against exact classical simulation algorithms. Different encodings offer distinct architectural trade-offs. Spatial encoding maps quantum modes to distinct physical paths, achieving robust connectivity and high component efficiencies, as implemented in the early Jiuzhang processors. In contrast, temporal encoding employs time-domain multiplexing to minimize hardware overhead, as demonstrated by the Borealis system. The recent Jiuzhang 4.0 processor integrates these dimensions, adopting a spatiotemporal architecture to combine high connectivity with reduced component scaling.

\subsection{Spatial encoding}

In spatial encoding, optical elements are distributed across physical space. Each single photon or squeezed state enters the network through a distinct spatial port and propagates unidirectionally. Implementing an arbitrary $m$-mode unitary operator in this paradigm requires an array of $O(m^2)$ beam splitters and phase shifters \cite{reck1994experimental}. \citet{clements2016optica} optimized this optical arrangement [see Fig.~\ref{fig:circuits}(a)] to minimize the circuit depth and balance propagation losses across all modes. When input photons occupy only $n$ initial modes, the required hardware for a truncated interferometer theoretically scales down to $O(mn)$ \cite{aaronson2013the}. Because all spatial modes copropagate across a compact physical footprint, internal optical transit times are negligible. The time complexity of spatial-mode boson sampling is therefore determined by the photon generation and detection rates, making Eq.~\ref{eq:tau_q} an accurate approximation for the total computational time.

The physical implementation of these theoretical circuit designs reveals a clear trade-off among competing platforms. Free-space optics provides the lowest photon loss but suffers from air turbulence, thermal drift, and mechanical instability. Integrated photonic circuits overcome these environmental vulnerabilities by confining the entire interferometer within a monolithic solid-state substrate. While this approach drove early boson-sampling experiments \cite{crespi2013integrated, spring2013boson, tillmann2013experimental}, the high propagation and coupling losses inherent in current integrated waveguides restrict multiphoton coincidence rates and limit further scalability. To bridge this gap, assembled micro-optics emerged as an alternative, combining the ultralow loss of bulk components with the mechanical stability of monolithic circuits. This hybrid engineering approach yielded a stable and low-loss interferometer in the Jiuzhang 1.0 experiment \cite{zhong2020quantum}.

\subsection{Temporal encoding} \label{temporal_encoding}

Temporal encoding achieves universal linear interferometry by trading time for space. The required spatial resources remain constant, as the architecture can be realized on a loop-based recirculating design in a single spatial mode. This recirculating design greatly simplifies optical alignment, reduces physical overhead, and has inspired extensive research in optical quantum computing \cite{donohue2013coherent, humphreys2013linear, rohde2015simple, yonezu2023time}. Time-domain boson sampling was proposed by \citet{motes2014scalable} and experimentally demonstrated by \citet{he2017time}. As shown in Fig.~\ref{fig:circuits}(b), the interferometer employs two fiber delay loops and three dynamic beam splitters. A photon pulse train is injected into a short fiber loop with a delay of \mbox{$\tau=1/R$}, enabling interference between adjacent pulses. This short loop is nested within a longer loop with a delay exceeding $m\tau$, allowing the entire sequence to recirculate. After adequate recirculation any pair of pulses within the input sequence can interfere. Upon completing the required transformations, the pulses are extracted for time-resolved measurements. Nonuniversal schemes employing sequential fiber loops are discussed in Sec.~\ref{sec:fiber_loops}.

This compact spatial footprint introduces a quadratic time penalty. Because a universal $m$-mode interferometer requires $O(m^2)$ beam splitter operations \cite{reck1994experimental}, the effective repetition rate of a time-encoded architecture scales as
\begin{align}
	R'=\frac{1}{m^2\tau}=\frac{R}{m^2}.
\end{align} 
Substituting $R'$ into Eq.~\ref{eq:tau_q} yields the total time required per sample,
\begin{align}
	\tau_\mathrm{t} = \frac{m^2}{\eta^n R}.
\end{align}
Figure~\ref{fig:circuits}(e) illustrates the photon number and the single-photon efficiency required to achieve QCA under this architecture. Compared to the spatial encoding shown in Fig.~\ref{fig:circuits}(d), achieving QCA in this architecture requires higher system efficiencies and larger photon numbers, shifting the crossover boundary accordingly. Matching the sampling speed of spatial architectures therefore places stringent demands on source repetition rates, dynamic beam splitter switching speeds, and detector dead times.

\subsection{Hybrid encoding} \label{sc:hybrid_encoding}

Hybrid encoding offers greater scalability than single-degree-of-freedom architectures. Incorporating polarization, for example, doubles the mode capacity of spatial or temporal schemes. Furthermore, spatiotemporal encoding reduces the number of physical beam splitters via resource recycling while retaining the parallel processing capabilities absent from pure temporal designs. Theoretical proposals extend these hybrid concepts to realizations of arbitrary unitary transformations \cite{dhand2015realization, su2019hybrid}. However, relying on dynamic optical switches for temporal interference introduces a trade-off between a low insertion loss and a fast switching speed. To circumvent this limitation, the Jiuzhang 4.0 processor replaces active optical switches with passive delay lines \cite{liu2026gaussian}. This design achieves a favorable balance among efficiency, scalability, connectivity, and programmability, as detailed in Sec.~\ref{sec:assembled_optics}.

Beyond the optical domain, superconducting microwave photonics provides another hybrid architecture suitable for large-scale boson sampling \cite{peropadre2016proposal}. This platform can be integrated via standard microfabrication techniques \cite{gu2017microwave} and has demonstrated deterministic, high-fidelity state preparation \cite{hofheinz2008generation,hofheinz2009synthesizing}, unitary transformations \cite{gao2018programmable}, and PNR measurements \cite{schuster2007resolving}. As illustrated in Fig.~\ref{fig:circuits}(c), an $m$-mode boson-sampling task utilizes $m$ high-$Q$ resonators to generate and confine microwave photons. Superconducting rings connecting adjacent cavities function as tunable beam splitters, and Xmon qubits coupled to each mode apply localized phase shifts \cite{barends2013coherent}. Dedicated low-$Q$ resonators then execute the final photon-state readout. By retaining parallel spatial modes but executing active gate operations in sequence, these microwave circuits constitute a distinct spatiotemporal hybrid. An $m$-mode unitary transformation requires a total time of $m \tau_\mathrm{h}$ given a single-gate duration $\tau_\mathrm{h}$. The classical-quantum complexity boundary must therefore be adjusted to account for this temporal scaling. As shown in Fig.~\ref{fig:circuits}(f), the practical sampling rate of this hybrid approach falls between those of pure spatial and temporal optical methods.

\section{Efficiency enhancements} \label{sec:strategies}

In linear optics multiphoton coincidence rates decrease exponentially with photon number. Despite this decay, optical quantum computation is viable provided system efficiency surpasses a threshold of 67\% \cite{varnava2006loss, varnava2008good}, which can be lowered to ${\sim}50\%$ to demonstrate the advantage of the standard boson-sampling model \cite{neville2017classical}. Meeting even this relaxed threshold presents a substantial technological challenge. To mitigate severe photon loss, \citet{rohde2012error} proposed injecting additional single photons into the optical network. This resource-scaling strategy, together with complexity analyses of loss effects, established three principal variants of boson sampling. LBS formalizes the impact of photon loss while preserving computational intractability for a bounded number of lost photons \cite{aaronson2016bosonsampling}. SBS \cite{lund2014boson} and GBS \cite{hamilton2017gaussian, quesada2018gaussian} address source inefficiencies by replacing single-photon inputs with high-brightness squeezed-light sources and share a unified theoretical framework \cite{bianchi2025unified, stefszky2026benchmarking}. In physical implementations SBS utilizes heralded detection at the input to define random single-photon configurations. GBS instead injects squeezed states directly into the interferometer and measures the multimode output. By eliminating the need for complex heralding networks, GBS offers a more scalable hardware architecture.

Beyond these primary paradigms, alternative architectures seek to further optimize sampling efficiency. Hybrid schemes integrate LBS with SBS \cite{latmiral2016towards} or SBS with GBS \cite{abrahao2024boson}. Driven boson sampling injects photons into the internal modes of the interferometer \cite{barkhofen2017driven}, whereas time-stamped and loop-based architectures feed a portion of the output photons back into the network \cite{biriukov2026experimental, biriukov2026simulation}. Other proposals have replaced standard inputs with non-Gaussian resources, including cat states \cite{rohde2015evidence}, photon-added or photon-subtracted squeezed states \cite{olson2015sampling}, displaced Fock states, and photon-added coherent states \cite{seshadreesan2015boson}. Further studies explored sampling models within nonlinear-optical platforms \cite{spagnolo2023non, zhao2026boosting}. Nevertheless, many of these variants impose additional hardware demands or complicate classical benchmarking and therefore have yet to be realized in experiment.

\subsection{Lossy boson sampling} \label{sec:LBS}

\begin{figure*}[htbp]
	\captionsetup[subfloat]{position=top,captionskip=1pt} 
	\centering
	\subfloat[FBS vs. LBS \label{fig:1a}] {\includegraphics[width=0.32\textwidth]{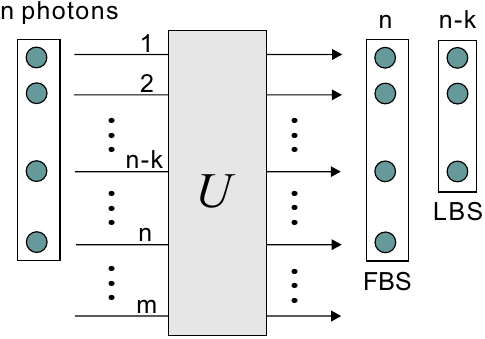}}
	\hfill
	\subfloat[FBS \label{fig:1c}] {\includegraphics[width=0.33\textwidth]{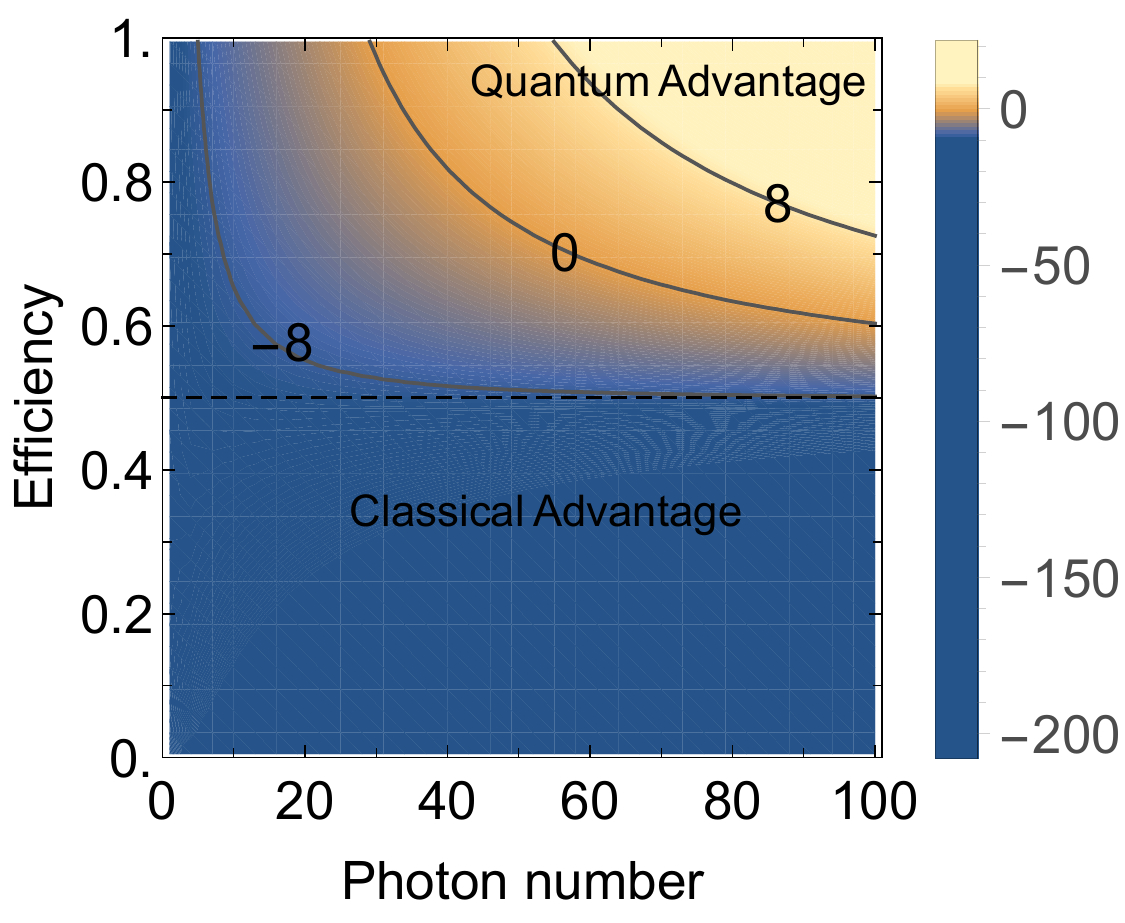}}
	\hfill
	\subfloat[LBS \label{fig:1d}] {\includegraphics[width=0.32\textwidth]{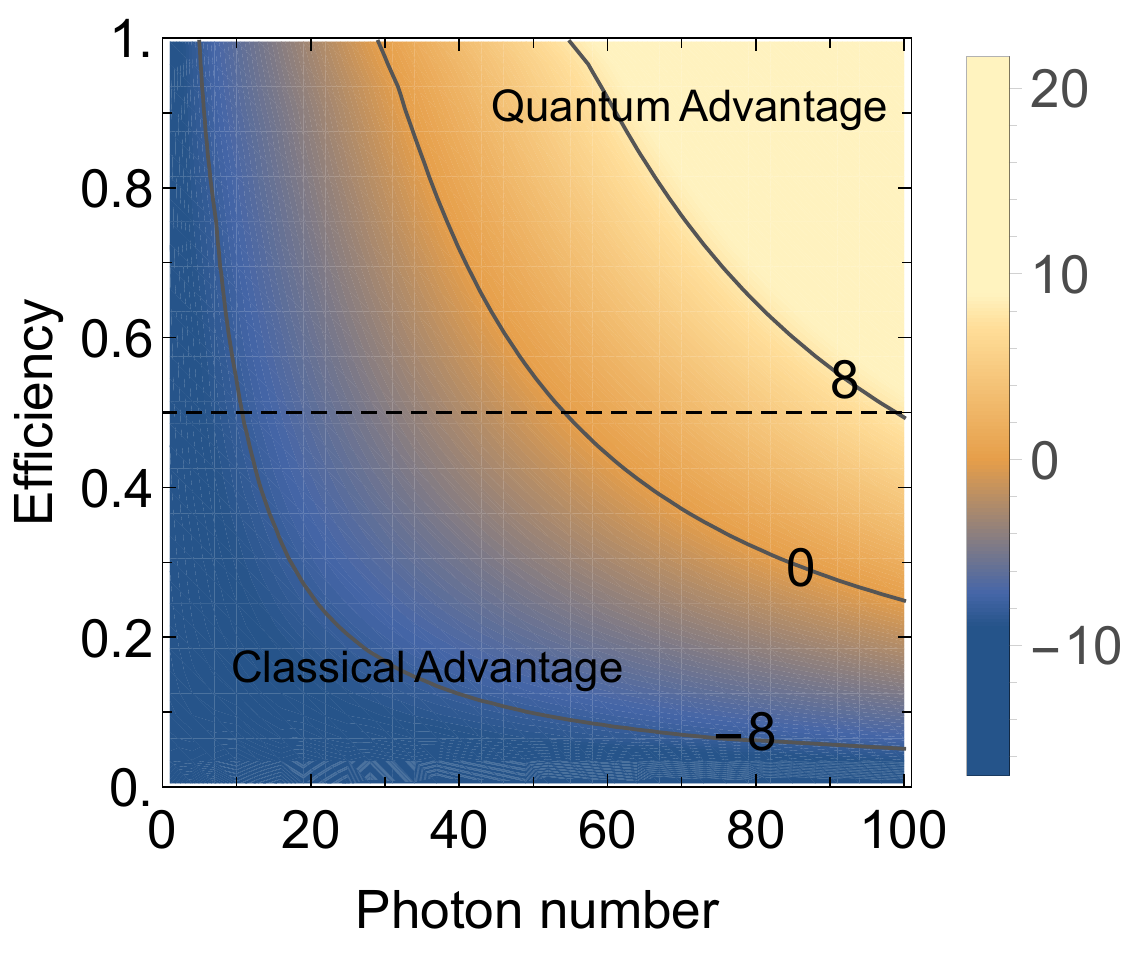}}
	\hfill
	\subfloat[SBS vs. GBS \label{fig:1b}] {\includegraphics[width=0.32\textwidth]{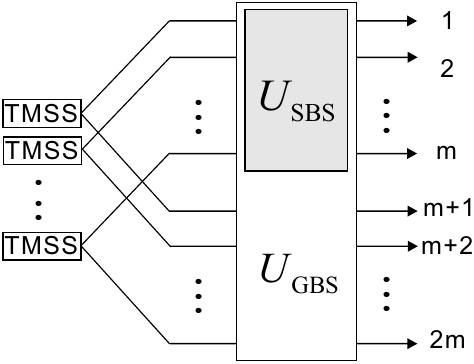}}
	\hfill
	\subfloat[SBS \label{fig:1e}]{\includegraphics[width=0.32\textwidth]{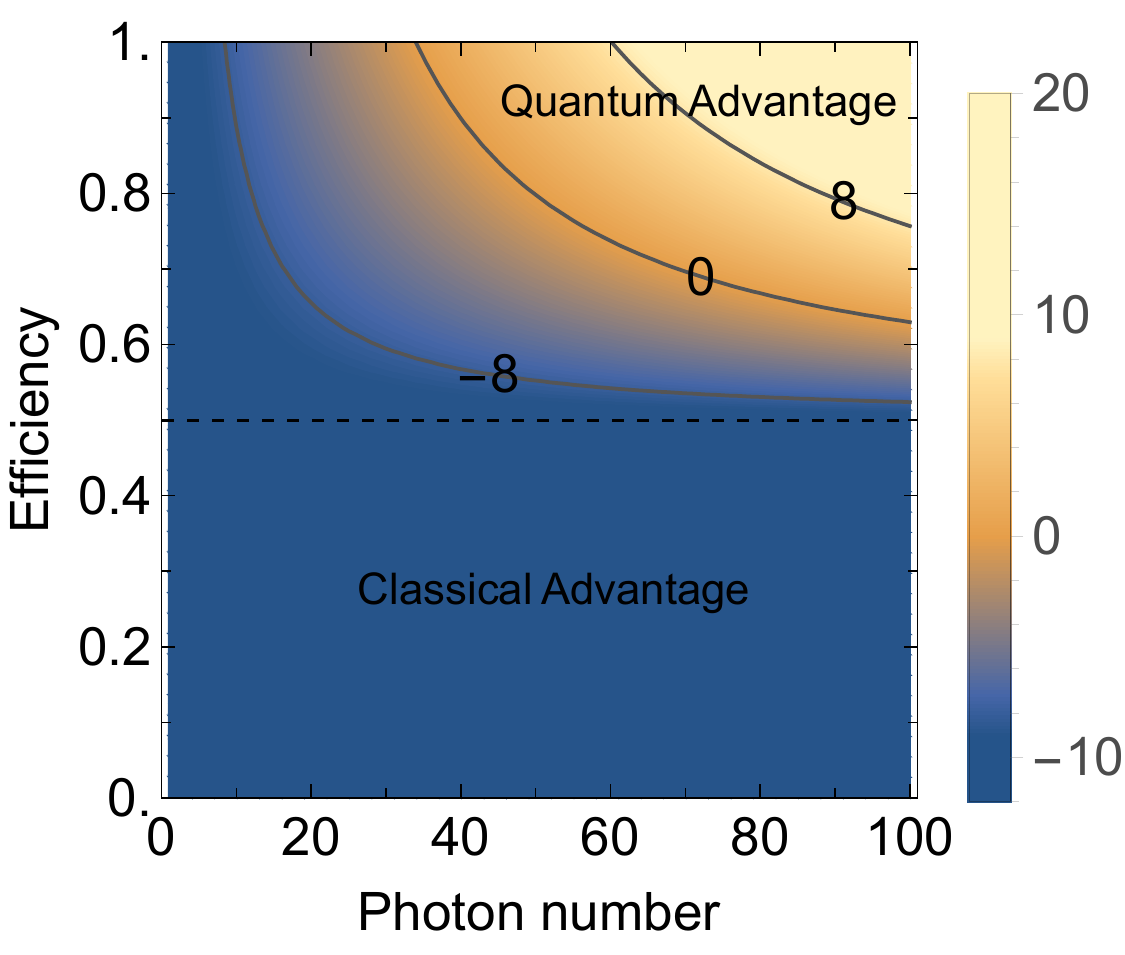}}
	\hfill
	\subfloat[GBS \label{fig:1f}]{\includegraphics[width=0.32\textwidth]{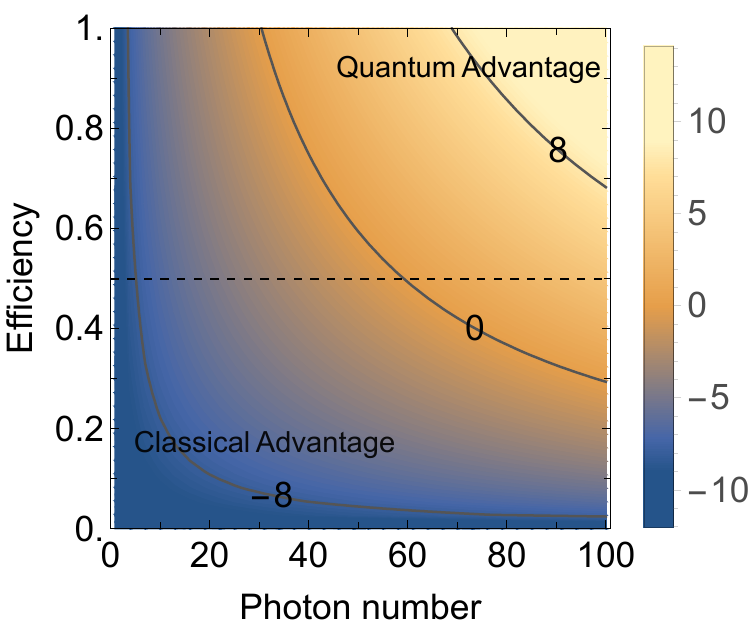}}
	\caption{Boson-sampling models and their QCA. Conceptual schematics compare (a) Fock boson sampling (FBS) and lossy boson sampling (LBS) and (d) scattershot boson sampling (SBS) and Gaussian boson sampling (GBS), respectively. FBS and LBS use single photon sources, whereas SBS and GBS use two-mode squeezed states (TMSSs). Contour plots show the QCA for (b) FBS, (c) LBS, (e) SBS, and (f) GBS. QCA is defined as $\log_{10} (\tau_\mathrm{c} / \tau_\mathrm{q})$, where $\tau_\mathrm{c}$ and $\tau_\mathrm{q}$ represent the average sample generation times for exact classical simulations and physical boson samplers, respectively. These QCA projections assume a source repetition rate of $R = \SI{76}{\MHz}$, a mode-number scaling of $m = n^{2}$, and a classical computing speed of $A = \SI{1.1e18}{\Hz}$. The vertical axes denote the total system efficiency, which for SBS and GBS is defined independently of the squeezing parameter. The dashed lines mark the efficiency threshold at which FBS achieves QCA \cite{neville2017classical}. The horizontal axes denote the detected photon number for (b), (c), and (e). However, in (f) the average photon number per input state is set to 1, and the axis corresponds to the number of input squeezed states.} \label{fig:advantages}
\end{figure*}

Boson sampling with a constant number of lost photons constitutes the lossy model \cite{aaronson2016bosonsampling}. This variant accommodates experimental imperfections by accepting outcomes with fewer detected photons than injected ones, increasing the effective coincidence rate. Figure~\ref{fig:advantages}(a) illustrates this model. Because uniform linear loss commutes with the optical network unitary, internal photon loss is mathematically equivalent to loss occurring at the interferometer input. If $k$ out of $n$ photons are lost at the input, the number of possible input configurations $\ket{S_i}$ is given by the binomial coefficient $\binom{n}{k}$. The probability of a collision-free output $T$ is the average of the probabilities across all such possible inputs,
\begin{align}
	\mathrm{Pr}(T) = \frac{1}{\binom{n}{k}} \sum_i |\mathrm{Per}(U_{S_i,T})|^2,
\end{align}
where $U_{S_i,T}$ represents an $(n-k)\times(n-k)$ submatrix defined as in Eq.~\ref{eq:pr_event}. The average physical time required to acquire a valid sample using an LBS device is
\begin{align}
	\tau_\mathrm{q(LBS)} = \frac{1}{\binom{n}{k}\eta^{n-k}(1-\eta)^{k}R},
\end{align}
which replaces the exact $n$-photon coincidence rate $\eta^n$ from Eq.~\ref{eq:tau_q} with the binomial probability of detecting exactly $n-k$ photons.

From a computational complexity perspective, \citet{aaronson2016bosonsampling} demonstrated that LBS is as hard as the original model provided that the number of lost photons $k$ is constant. This theoretical assumption diverges from realistic physical scaling, where the total number of lost photons increases linearly with the injected photon number $n$. If loss becomes too severe, the computational hardness collapses. For instance, \citet{oszmaniec2018classical} developed an efficient classical simulation algorithm for regimes where the number of surviving photons $n-k$ grows more slowly than $\sqrt{n}$. Assessing quantum advantage requires modification of the classical simulation time $\tau_\mathrm{c}$ [see Eq. \ref{eq:tau_c}] to account for the surviving photon number $n-k$. Maximizing the classical-to-quantum run-time ratio $\tau_\mathrm{c} / \tau_\mathrm{q(LBS)}$ over $k$ yields the optimal sampling regime, as shown in Fig.~\ref{fig:advantages}(c). This basic estimation relies on exact-simulation algorithms and postselection measurements. Advanced approximate simulation strategies for noisy LBS are further discussed in Sec.~\ref{sec:simulation}.

Early experimental implementations of LBS employed seven \cite{wang2018toward} and 20 input photons \cite{wang2019boson}. Their effective sampling rates remained within the reach of classical simulation on personal computers, since the overall single-photon efficiency $\eta$ in these demonstrations was relatively low (${\sim}15\%$), as shown in Fig.~\ref{fig:advantages}(c). Recent progress in single-photon sources offers a route to overcoming this bottleneck, as discussed in Sec.~\ref{sec:adv_sources}. In particular, state-of-the-art semiconductor quantum-dot sources have achieved a fiber-coupled efficiency of 71\% \cite{ding2025high}. This advance makes it realistic for $\eta$ to surpass the 50\% threshold \cite{neville2017classical}, thereby enabling future LBS experiments to enter regimes where even advanced classical supercomputers face simulation challenges \cite{sund2024hardware}.

\subsection{Scattershot boson sampling} \label{sec:SBS}

Early boson-sampling implementations relied on single photons generated via spontaneous parametric down-conversion (SPDC) \cite{crespi2013integrated,spring2013boson,tillmann2013experimental,broome2013photonic}. These sources build on mature technology, but the requirement to suppress multiphoton noise restricts their generation rates to a few percent. Multiplexing techniques provide a route to enhancing source brightness, as detailed in Sec.~\ref{sec:adv_sources_pdc}. This approach, however, requires high-efficiency single-photon detectors and fast optical switches \cite{rohde2015multiplexed}. Adapting multiplexing sources to large-scale boson sampling requires PNR capabilities and ultrahigh system efficiencies \cite{motes2013spontaneous}. For example, generating 20 photons with minimal multiphoton noise requires a switching efficiency above 91\% and a detection efficiency above 99\% \cite{bonneau2015effect}.

SBS is designed to bypass these multiplexing bottlenecks by utilizing a randomized input configuration rather than a fixed subset of modes, as illustrated in Fig.~\ref{fig:advantages}(d). The protocol operates $m$ SPDC sources in parallel, coupling one to each input mode of the sampling circuit, and postselects events that produce $n \ll m$ heralding clicks. Although this mechanism introduces a double-sampling process over both the input and output configurations, \citet{aaronson2013scattershot} and \citet{lund2014boson} established that this variant retains the computational complexity of standard boson sampling. Modeling the randomized input as a random permutation operator $\hat{P}$ applied to a fixed configuration clarifies this equivalence. Absorbing this permutation into the random network unitary $\hat{U}$ produces a new Haar-random unitary $\hat{U}'=\hat{U}\hat{P}$, preserving the fundamental boson-sampling framework.

The scalability of SBS hinges on the physics of the two-mode squeezed state (TMSS), which is expressed as
\begin{align} \label{eq:spdc}
	\ket\psi_\mathrm{SPDC} = \sqrt{1-\chi^2}\sum_{n'=0}^\infty \chi^{n'} \ket{n',n'},
\end{align}
where $n'$ denotes the photon number, which is identical in the signal and idler modes, and $\chi$ represents the squeezing parameter determined by the crystal nonlinearity, length, and pump intensity. The probability of generating a single-photon pair is $p=\chi^2(1-\chi^2)$. The SBS architecture features $\binom{m}{n}$ possible input combinations. In the weak squeezing regime ($\chi \ll 1$), the probability of generating $n$ single photons approaches
\begin{align}
	P(n) = \binom{m}{n} \chi^{2n}(1-\chi^2)^{m}.
\end{align}
Assuming a mode number $m=n^2$, the squeezing parameter $\chi=1/\sqrt{n+1}$ \cite{lund2014boson} maximizes this generation probability, which for large $n$ asymptotically approaches
\begin{align} \label{eq:scattp}
	P_\mathrm{max}(n) \approx \frac{1}{e\sqrt{2\pi n}}.
\end{align}
This scaling imposes an $O(\sqrt{n})$ overhead in initial state preparation relative to ideal deterministic single-photon sources. The average time required to collect an $n$-photon SBS sample becomes
\begin{align}
	\tau_{\mathrm{q(SBS})} = \frac{1}{\eta_\mathrm{h}^n\eta_\mathrm{d}^n R \cdot P_\mathrm{max}(n)},
\end{align}
where $R$ is the laser repetition rate and $\eta_\mathrm{h}$ and $\eta_\mathrm{d}$ represent the overall efficiencies of the heralding and heralded channels. Deploying surplus SPDC sources in larger-scale circuits \cite{barkhofen2017driven} or incorporating variable input photon numbers \cite{tamma2021boson} can further reduce this quantum sampling time. For classical benchmarking simulating an SBS event simply requires one to select a random input configuration followed by a standard boson-sampling simulation \cite{neville2017classical}. Consequently, the computational complexity $\tau_\mathrm{c}$ defined in Eq.~\ref{eq:tau_c} applies directly to SBS, circumventing the extra combinatorial overhead \cite{latmiral2016towards}. Comparing $\tau_\mathrm{q(SBS)}$ against $\tau_\mathrm{c}$ provides a rigorous performance metric, as depicted in Fig.~\ref{fig:advantages}(e).

SBS provides a viable pathway toward QCA. \citet{bentivegna2015experimental} deployed six SPDC sources to accelerate three-photon sampling. However, severe photon loss restricted the yield to a few dozen samples per hour. \citet{zhong201812} improved SPDC source efficiencies and utilized low-loss assembled micro-optical interferometers, enabling five-photon sampling with a single-photon efficiency of 65\%. Integrating mature technologies such as low-loss interferometers \cite{wang2019boson} and advanced single-photon detectors \cite{chang2021detecting} can push single-photon efficiencies above 80\%. However, scaling to high photon numbers entails hardware and noise-mitigation challenges. The SBS architecture requires $O(n^2)$ independent heralded sources and detectors to sustain optimal sample collection. Moreover, signal-to-noise dynamics impose bounds on heralding efficiencies and complicate the experimental architecture. Errors originating from thermal noise or detector defects can be suppressed via optical shutters in the injection path \cite{bentivegna2015experimental}. Conversely, mitigating inherent multiphoton noise necessitates the deployment of PNR detectors \cite{latmiral2016towards}.

\subsection{Gaussian boson sampling} \label{sec:GBS}

Although SBS can significantly boost the sampling rate, scaling this architecture is hindered by the substantial overhead associated with two-mode squeezed sources, optical shutters, and complex heralding electronics. GBS circumvents these limitations by injecting single-mode squeezed-vacuum states into the linear interferometer.\footnote{Inversely, injecting non-Gaussian states but performing Gaussian measurements also yields a difficult sampling task \cite{chakhmakhchyan2017boson, lund2017exact, chabaud2017continuous}.} Rather than relying on probabilistic heralding to approximate single-photon inputs, GBS exploits the complete multiphoton distribution of the squeezed states. This approach simplifies the hardware architecture while preserving computational intractability.

This variant derives its name from the Gaussian nature of its CV input states, whose Wigner and $Q$-functions exhibit Gaussian profiles \cite{weedbrook2012gaussian}. Because passive linear networks preserve this character, the propagating quantum states remain Gaussian and permit efficient classical simulation prior to detection \cite{bartlett2002efficient}. Achieving computational intractability therefore requires a non-Gaussian element \cite{lloyd1999quantum}. In GBS the measurement apparatus introduces this essential non-Gaussianity at the final stage. To reduce bosonic bunching collisions, the mode number is taken to scale as the square of the total mean photon number. Furthermore, theoretical extensions such as bipartite GBS \cite{grier2022complexity, borghi2025bipartite} inject two-mode squeezed states into separate optical networks, linking the complexity of GBS to the mathematical conjectures governing standard boson sampling, as detailed in Sec.~\ref{sec:hardness}.

The phase-space formalism provides the mathematical framework for deriving the output distribution. An $m$-mode Gaussian state is defined by a $2m$-element displacement vector $\alpha$ and a $2m \times 2m$ covariance matrix $\sigma$. For a Gaussian state with zero-mean displacement, the $Q$-function is given as \cite{kruse2019detailed}
\begin{align}
	Q(\alpha) = \frac{\bra{\alpha}\rho\ket{\alpha}}{\mathrm{\pi}^m} = \frac{\exp (-(1/2) \alpha^\dagger \sigma_\mathrm{Q}^{-1} \alpha )}{\pi^m \sqrt{ \mathrm{Det}(\sigma_\mathrm{Q})}},
\end{align}
where $\alpha = \left( \alpha_1,\alpha_2,...,\alpha_m,\alpha_1^*,\alpha_2^*,...,\alpha_m^*\right) ^\mathrm{T}$, $\sigma_\mathrm{Q} = \sigma + I/2$, and Det($\cdot$) denotes the determinant of a matrix. According to the optical equivalence theorem \cite{gerry2005introductory}, the probability of observing a specific photon pattern corresponds to the overlap integral between this $Q$-function and the $P$-function of the chosen positive operator-valued measure (POVM). Two specific POVMs are explored in Secs.~\ref{sec:GBS1} and \ref{sec:GBS2}: PNR detection \cite{hamilton2017gaussian} and threshold detection \cite{quesada2018gaussian}.

\subsubsection{Photon-number-resolving detection} \label{sec:GBS1}

For a zero-mean Gaussian state yielding an output configuration $\ket{T_i} = \ket{t_1,\dots,t_m}$ with a total photon number $n$, the probability of observing this configuration was given by \citet{hamilton2017gaussian} as
\begin{equation} \label{eq:pr_pnrd}
	\Pr ({T_i}) = \frac{{{\text{Haf}}(M_\mathrm{(S)})}}{{\prod\nolimits_{j = 1}^m {{t_j}! \cdot \sqrt {{\text{Det}}({\sigma _Q})} } }},
\end{equation}
where $M=XO$, with $O= I - \sigma _Q^{ - 1}$ and
\begin{equation}
X= \left( {\begin{array}{*{20}{c}}
			0&I \\ 
			I&0 
			\end{array}} \right).
\end{equation}		
The subscript ${\mathrm{(S)}}$ denotes a submatrix construction in which the $j$th and $(j+m)$th rows and columns are repeated $t_j$ times, corresponding to the number of detected photons in each mode. The hafnian function $\text{Haf}$, detailed in Table~\ref{tab:functions}, computes the sum over all $(2n - 1)!!$ perfect matchings of the index set $\{1,2,...,2n\}$. The fastest known general algorithm for computing the hafnian of a $2n \times 2n$ complex matrix requires $O(n^3 2^n)$ operations \cite{bjorklund2019faster}, which is akin to Ryser's formula for computing permanents. Hafnians reduce to permanents under specific block-matrix conditions, following the relationship
\begin{align}
	\mathrm{Haf}\left( \begin{array}{cc}
		0 & G \\ 
		G^\mathrm{T} & 0
	\end{array} \right) = \mathrm{Per}(G),
\end{align}
where $G$ is the biadjacency matrix of a bipartite graph. Because SBS relies on bipartite two-mode squeezed-vacuum states, this fundamental identity reflects the physical reality that SBS operates as a special case of GBS \cite{kruse2019detailed}.

When an ideal $m$-mode interferometer receives pure separable squeezed-vacuum states, the output covariance matrix takes the form
\begin{align}
	\sigma=\frac{1}{2} \left( \begin{array}{cc}
		U & 0 \\ 
		0 & U^*
	\end{array} \right) S S^\dagger \left( \begin{array}{cc}
		U^\dagger & 0 \\ 
		0 & U^\mathrm{T}
	\end{array} \right),
\end{align} 
where $U$ is the unitary transformation matrix of the interferometer and $S$ represents the symplectic squeezing matrix of the light source,
\begin{equation}
	S = \left( {\begin{array}{*{20}{c}}
			{ \oplus _{j = 1}^m\cosh {r_j}}&{ \oplus _{j = 1}^m\sinh {r_j}} \\ 
			{ \oplus _{j = 1}^m\sinh r_j}&{ \oplus _{j = 1}^m\cosh {r_j}} 
	\end{array}} \right).
\end{equation}
The real parameters ${{r_j}}$ denote the squeezing levels. For pure states the measurement probabilities therefore simplify to \cite{hamilton2017gaussian}
\begin{equation}
	\Pr ({T_i}) = \frac{{{{\left| {{\text{Haf}}({B_{\text{(S)}}})} \right|}^2}}}{{\prod\nolimits_{j = 1}^m {{t_j}! \cdot \sqrt {{\text{Det}}({\sigma _Q})} } }},
\end{equation}
where $B = U( \oplus _{j = 1}^m\tanh {r_j}){U^\mathrm{T}}$. The term ${B_{\text{(S)}}}$ is an $n \times n$ submatrix of $B$ (here only the $j$th rows and columns are repeated $t_j$ times).

The time complexity of classical GBS simulation scales with the computational cost of evaluating a single sample probability, as detailed in Sec.~\ref{sec:simulation}. Calculating sample probabilities in GBS for mixed-state and pure-state inputs requires the hafnians of $2n \times 2n$ and $n \times n$ matrices to be evaluated. Given the time complexity of computing hafnians \cite{bjorklund2019faster}, exact classical simulations scale as $O(mn^3 2^n)$ \cite{quesada2020exact} and $O(mn^3 2^{n/2})$ \cite{quesada2022quadratic}, respectively. This discrepancy highlights a counterintuitive computational scaling. Although impurities degrade its quantum interference, the na{\"i}ve simulation cost for mixed-state GBS is higher than that for pure-state GBS with perfect interference. \citet{quesada2022quadratic} resolved this scaling bottleneck by employing virtual heterodyne and conditional photon-number measurements to map the mixed-state simulation problem onto a pure-state framework.

Building on these theoretical foundations, experimental GBS platforms utilizing PNR detection have scaled to regimes that are classically intractable for exact simulation. Early implementations on eight-mode programmable optical chips generated samples containing up to 19 photons \cite{arrazola2021quantum}. The Borealis system \cite{madsen2022quantum} employed a time-multiplexed interferometric circuit \cite{deshpande2022quantum} across 216 squeezed modes, detecting up to 219 photons and reporting a computational speedup of about 16 orders of magnitude over exact classical simulations. The Jiuzhang 3.0 system extended this hardware boundary, recording up to 255 photon-click events \cite{deng2023gaussian}. To approximate true photon-number resolution, this architecture employs spatiotemporal multiplexing, distributing incident light across arrays of superconducting threshold detectors to effectively function as a click-counting system \cite{bressanini2024gaussian}. However, QCA claims benchmarked solely against exact classical simulations face ongoing challenges from approximate classical algorithms capable of reproducing noisy experimental samples with competitive resource overhead. Beyond upgrading physical hardware, rigorous characterization of the sampling devices could also increase the cost of approximate simulation \cite{dellios2025validationqst}. Section~\ref{sec:app} details these modern classical simulation benchmarks.

\subsubsection{Threshold detection} \label{sec:GBS2}

For zero-displacement Gaussian states measured with threshold detectors, the probability of an output sample $T$ is given as \cite{quesada2018gaussian}
\begin{equation}
	\Pr ({T}) = \frac{{{\text{Tor}}({O_{\text{(S)}}})}}{{\sqrt {{\text{Det}}({\sigma _Q})} }}.
\end{equation}
The Torontonian function $\text{Tor}$, which is detailed in Table~\ref{tab:functions}, evaluates a sum over the power set of the clicked modes. This evaluation equates to computing $2^n$ determinants, yielding a time complexity of $O({n^3}{2^n})$, where $n$ represents the number of registered clicks. Early estimates placed the total computational complexity of the GBS simulation at $O(m^2 2^n)$ \cite{quesada2018gaussian}, suggesting that state-of-the-art supercomputers could simulate instances of up to 50 clicks \cite{gupt2020classical, wu2020speedup, li2022benchmarking}. A recursive algorithm later reduced the polynomial prefactor of computing the Torontonian to $O({n^{1.0691}}{2^{n}})$ \cite{kaposi2021polynomial}. Independently, mapping the mixed-state sampling task to an equivalent pure-state problem provided a quadratic time reduction \cite{bulmer2022boundary}. That improvement extends the reach of exact classical GBS simulations to around 100 clicks.

GBS with threshold detection has emerged as a dominant protocol for demonstrating QCA owing to three architectural advantages. First, because threshold detectors register only the presence or absence of photons, they are more mature and scalable than full PNR arrays. Second, threshold detection aggregates multiple underlying photon-number permutations, enhancing the effective sampling rate in a manner similar to LBS. Third, GBS provides greater flexibility in tuning the squeezing parameter $r$. The average photon number per input mode can approach unity \cite{harder2016single, vernon2019scalable}, whereas in SBS this value remains low in order to suppress multiphoton emission noise. For a GBS system with efficiency $\eta$, mode number $m$, and squeezed-source number $n'$, the average photon number per output mode is $\bar{n}=(n'/m)\eta \sinh^2 r$. Under an independent thermal-state approximation, the click probability of each threshold detector approximates $\bar{n}/(1+\bar{n})$, and the total number of clicks follows a binomial distribution. Comparing this expected distribution against exact classical simulation costs establishes the basic hardware requirements for demonstrating QCA. As illustrated in Fig.~\ref{fig:advantages}(f), GBS achieves QCA even at efficiencies around $\eta = 0.5$, a threshold that is infeasible for SBS. Although higher squeezing parameters increase the exact-simulation time, the vulnerability of these setups to approximate classical algorithms depends on the underlying photon-loss rate, as detailed in Sec.~\ref{sec:simulation}.

On the experimental front, GBS platforms scaled to surpass these classical limits. The first GBS demonstrations using threshold detectors featured an assembled micro-optical circuit that registered up to five clicks \cite{zhong2019experimental} and a chip-based device that reached four clicks \cite{paesani2019generation}. Subsequent efforts yielded the Jiuzhang 1.0 and 2.0 processors \cite{zhong2020quantum, zhong2021phase}. These platforms injected 50 indistinguishable single-mode squeezed states into low-loss interferometers of 100 and 144 modes. With system efficiencies of 0.30 and 0.48, they recorded up to 76 and 113 clicks, respectively. Based on initial benchmarks against exact simulations, these experiments reported computational speedups of 14 and 24 orders of magnitude over classical supercomputers \cite{li2022benchmarking}, marking the first demonstrations of optical QCA. Although advances in exact \cite{bulmer2022boundary} and approximate classical algorithms \cite{oh2024classical} subsequently challenged these initial QCA thresholds, hardware scaling continues. The recent Jiuzhang 4.0 processor injected \num{1024} squeezed states into an \num{8176}-mode spatiotemporal interferometer, registering up to \num{3050} clicks \cite{liu2026gaussian}. Projections based on advanced tensor-network approximations \cite{chen2025fastmps} indicate that simulating this scale on state-of-the-art supercomputers would require $10^{42}$ yr, yielding an effective quantum speedup factor of $10^{54}$.

\section{Technological advancements} \label{sec:tech}

The physical realization of scalable boson sampling relies on a triad of core hardware components: quantum light sources, linear-optical circuits, and single-photon detectors. This section reviews the state of the art across these three domains.

\begin{table*}[!htb]
	\centering
	\caption{Summary of photonic boson-sampling experiments.}
	\label{tab:experiments}
	\begin{ruledtabular}
		\begin{tabular}{P{0.16\linewidth} P{0.32\linewidth} P{0.16\linewidth} P{0.16\linewidth} P{0.16\linewidth}}
			& \multicolumn{3}{c}{SPDC or SFWM} & \multicolumn{1}{c}{QD} \\ 
			\cmidrule(r){2-4} \cmidrule(r){5-5}
			Circuits & Standard & Scattershot & Gaussian & Standard or Lossy \\ 
			\midrule
			Integrated optics	 & \citealt{crespi2013integrated,spring2013boson,tillmann2013experimental,tillmann2015generalized,spagnolo2014experimental,carolan2014experimental,carolan2015universal,paesani2019generation,hoch2022reconfigurable} & \citealt{bentivegna2015experimental, paesani2019generation} & \citealt{paesani2019generation,arrazola2021quantum,thekkadath2022experimental} & \citealt{anton2019interfacing,pont2022quantifying,maring2024versatile} \\
			Assembled micro-optics & $\cdots$ & \citealt{zhong201812} & \citealt{zhong2019experimental,zhong2020quantum,zhong2021phase,deng2023gaussian} & \citealt{wang2017high,wang2018toward,wang2019boson} \\
			Fiber loops	 & $\cdots$ & $\cdots$ & \citealt{madsen2022quantum,sempere2022experimentally} & \citealt{he2017time,carosini2024programmable} \\
			Fiber beam splitter & \citealt{broome2013photonic} & $\cdots$ & $\cdots$ & \citealt{loredo2017boson} \\ 
		\end{tabular}
	\end{ruledtabular}
\end{table*}

\subsection{Quantum light sources} \label{sec:adv_sources}

High-quality quantum light sources form the foundation of optical quantum information processing. For boson sampling, an ideal source requires high generation efficiency to ensure scalable count rates and near-perfect indistinguishability to guarantee high-visibility quantum interference. While the need for high efficiency is clear, time- and frequency-resolved detection techniques can restore interference signatures even for distinguishable photons \cite{legero2004quantum, halder2007entangling, zhao2014entangling}. In particular, multiphoton correlation sampling exploits this mechanism to preserve \#P-hard computational complexity for nonidentical photons \cite{laibacher2015physics, laibacher2018symmetries, tamma2023scattershot}. Proof-of-principle experiments validate this relaxed requirement \cite{bell2018multiphoton, wang2018experimental, orre2019interference, yard2024chip}. Nevertheless, strict photon indistinguishability remains a fundamental prerequisite for most architectures. It improves interference contrast, relaxes detection requirements, and simplifies benchmarking against classical simulations, as discussed in Sec.~\ref{sec:simulation}.

Quantum light sources operate within either probabilistic or deterministic paradigms, as summarized in Table~\ref{tab:experiments}. Probabilistic sources rely on parametric nonlinear effects such as SPDC and spontaneous four-wave mixing (SFWM) to generate photon pairs. While inherent nondeterminism and multiphoton noise limit single-photon generation rates, these systems function as heralded single-photon sources when the detection of one photon signals the presence of its partner. Given their technological maturity, probabilistic sources powered early boson-sampling experiments \cite{crespi2013integrated, spring2013boson, tillmann2013experimental, broome2013photonic}. Moreover, these nonlinear processes emit squeezed-vacuum states, forming the cornerstone of high-sampling-rate architectures such as SBS and GBS, as discussed in Secs.~\ref{sec:SBS} and \ref{sec:GBS}. In contrast, deterministic emitters represent the leading technology for generating on-demand single photons. This review focuses on semiconductor quantum dots (QDs), which drive the standard boson-sampling demonstrations detailed in Sec.~\ref{sec:LBS}. These QD sources provide high purity, indistinguishability, and extraction efficiency \cite{ding2016on, somaschi2016near, tomm2021bright, ding2025high}. Specialized reviews \cite{eisaman2011invited} have detailed other deterministic emitters, including atoms, molecules \cite{huang2025chip}, and solid-state color centers \cite{wan2020large}.

\subsubsection{Spontaneous parametric down-conversion} \label{sec:adv_sources_pdc}

SPDC is a second-order nonlinear-optical process in which a pump laser generates correlated photon pairs, conventionally referred to as the \textit{signal} and the \textit{idler}. In the weak-squeezing regime ($\chi \ll 1$), where multipair emissions are negligible, the output state [Eq.~\ref{eq:spdc}] is well approximated using its single-pair component, making SPDC the standard paradigm for generating entangled and heralded single-photon states. This parametric process is governed by the strict conservation of energy and momentum, expressed by the phase-matching conditions:
\begin{align}
	\omega_\mathrm{p} &= \omega_\mathrm{s} + \omega_\mathrm{i}, \\
	\mathbf{k}_\mathrm{p} &= \mathbf{k}_\mathrm{s} + \mathbf{k}_\mathrm{i},
\end{align}
where $\omega$ and $\mathbf{k}$ denote the angular frequency and the wave vector, respectively, and the subscripts $\mathrm{p}$, $\mathrm{s}$, and $\mathrm{i}$ label the pump, signal, and idler fields. In dispersive nonlinear media, the frequency-dependent refractive index introduces a phase mismatch. Efficient SPDC therefore necessitates engineered phase matching. For example, this can be achieved via birefringent phase matching (BPM), which exploits the natural birefringence of anisotropic crystals to balance ordinary (\textit{o}) and extraordinary (\textit{e}) waves. The common configurations are classified as (i) type 0, all three waves are identically polarized; (ii) type I, signal and idler are copolarized and orthogonal to the pump; and (iii) type II, signal and idler are orthogonally polarized. Early bulk-crystal implementations typically emitted photons in conical patterns owing to axial symmetry. To improve collection efficiency, beamlike type-II configurations were developed to produce spatially separated, Gaussian-like signal and idler modes \cite{takeuchi2001beamlike, kurtsiefer2001generation}, facilitating efficient coupling into single-mode fibers \cite{kwon2008single}. While these sources underpinned foundational two-photon \cite{kim2003quantum,niu2008beamlike} and multiphoton entanglement demonstrations \cite{zhang2015experimental, wang2016experimental}, the inherent spatial walk-off between \textit{o} and \textit{e} waves in BPM restricts the effective interaction length. This limitation is effectively overcome by quasi-phase-matching (QPM). By periodically inverting the crystal's nonlinear coefficient, QPM permits collinear interactions among the pump, signal, and idler fields, thereby mitigating both phase mismatch and walk-off. Consequently, QPM-based sources allow for efficient collection even from relatively thick crystals, achieving heralding efficiencies approaching 90\% and playing a crucial role in detection-loophole-free and, later, loophole-free Bell tests \cite{giustina2013bell, christensen2013detection, shalm2015strong, giustina2015significant}.

\begin{figure}[tb]
	\includegraphics[width=\columnwidth]{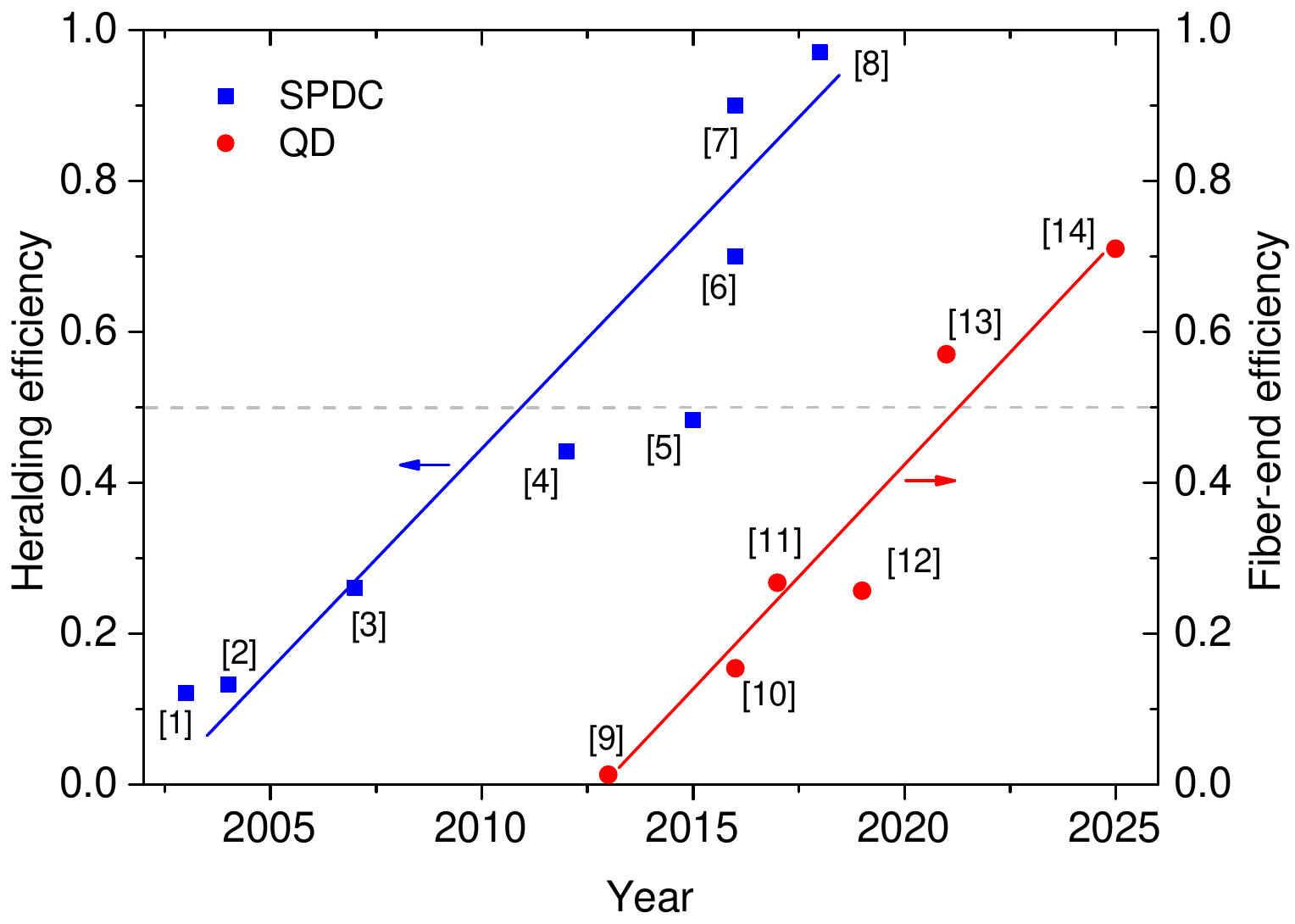}
	\caption{Development of high-quality single-photon sources on efficiency. The solid lines are guides for the eyes. SPDC, spontaneous parametric down-conversion; QD, quantum dot. [1] Data from \citealt{pan2003experimental}. [2] Data from \citealt{zhao2004experimental}. [3] Data from \citealt{lu2007experimental}. [4] Data from \citealt{yao2012observation}. [5] Data from \citealt{zhang2015experimental}. [6] Data from \citealt{wang2016experimental}. [7] Data from \citealt{kaneda2016heralded}. [8] Data from \citealt{zhong201812}. [9] Data from \citealt{he2013on}. [10] Data from \citealt{ding2016on}, and \citealt{somaschi2016near}. [11] Data from \citealt{wang2017high}. [12] Data from \citealt{wang2019boson,wang2019towards}. [13] Data from \citealt{tomm2021bright}. [14] Data from \citealt{ding2025high}.} \label{fig:photons_eff}
\end{figure}

Beyond spatial collection, achieving high spectral purity is paramount for multisource interference. SPDC photon pairs exhibit intrinsic spectral correlations determined by energy conservation and phase-matching constraints. Consequently, the detection of a heralding photon typically projects its partner into a mixed spectral state, thereby degrading photon indistinguishability. Early experiments mitigated this by employing aggressive narrow-band filtering \cite{bouwmeester1999observation,pan2001experimental,zhao2004experimental,lu2007experimental}, at the expense of significantly reduced collection efficiency. While asymmetric filtering schemes offered a partial compromise \cite{kim2003experimental, yao2012observation,chen2017observation}, a more fundamental solution lies in group-velocity matching (GVM). By engineering the dispersive properties directly within the SPDC process, GVM yields spectrally separable (uncorrelated) photon pairs without requiring lossy filters \cite{grice2001eliminating}. Early demonstrations using potassium dihydrogen phosphate (KDP) achieved high purity (95\%) and heralding efficiency (44\%) \cite{mosley2008heralded}. This paradigm was subsequently extended to periodically poled potassium titanyl phosphate (KTP) \cite{jin2013nonclassical,bruno2014pulsed,chen2017efficient} and $\beta$-barium borate (BBO) at near-infrared wavelengths. In particular, careful spatiotemporal mode engineering in BBO yielded heralding efficiencies up to 97\% (see Fig.~\ref{fig:photons_eff}) and indistinguishabilities of 96\%, underpinning the experimental demonstration of SBS with up to five photons \cite{zhong201812}. Advanced designs, such as aperiodically poled KTP, have since been proposed to simultaneously satisfy QPM and GVM, targeting the stringent requirements of 50-photon SBS \cite{van2020optimizing}. Further discussions of source engineering have been given in specialized articles \cite{u2006generation,mosley2008conditional,vicent2010design}.

Despite these optimizations, the emission of heralded single photons from SPDC remains intrinsically probabilistic. To decouple the success probability from the exponential scaling overhead inherent in multiphoton generation, various active multiplexing strategies have been developed \cite{meyer2020single}. By operating multiple SPDC sources in parallel, heralded events can be dynamically routed to a common output mode using fast optical switches. Multiplexing has been implemented across spatial \cite{ma2011experimental}, temporal \cite{kaneda2015time, xiong2016active}, frequency \cite{joshi2018frequency}, and hybrid domains \cite{mendoza2016active}. In particular, a temporal multiplexing architecture using up to 40 time bins demonstrated a 66.7\% probability per clock cycle of delivering a highly indistinguishable single photon, though it is ultimately constrained by the proportional increase in multiphoton noise \cite{kaneda2019high}.

In contrast to single-photon heralding, SPDC sources in GBS are utilized directly as squeezed-vacuum states. Here the experimental challenge shifts toward scaling the squeezing parameter while maintaining state purity. Simply increasing pump power or tightening the focal waist often exacerbates parasitic nonlinear effects, such as self-focusing and self-phase modulation, which degrade both collection efficiency and spectral purity. For instance, in Jiuzhang 1.0, mitigating these effects required bandpass filtering that preserved a photon indistinguishability of 0.938 (reported therein as pairwise purity) but restricted the collection efficiency to 0.628 \cite{zhong2020quantum}. Overcoming this trade-off requires careful optimization of the pump geometry, as well as the integration of stimulated \cite{lamas2001stimulated, eisenberg2004quantum} or cavity-enhanced \cite{ou1999cavity, mehmet2011squeezed} SPDC architectures. For example, with the implementation of stimulated-emission in Jiuzhang 2.0 \cite{zhong2021phase}, the system was shown to achieve an average squeezing parameter of 1.26, alongside an improved collection efficiency of 0.918 and a photon indistinguishability of 0.961.

\subsubsection{Four-wave mixing}

Spontaneous four-wave mixing (SFWM) is a third-order nonlinear-optical process in which two pump photons annihilate to create a correlated signal-idler photon pair. Although the effective nonlinearity of SFWM is typically weaker than that of SPDC, this disparity can be mitigated via two distinct approaches. The first involves tight modal confinement and/or extended physical interaction lengths, as often realized in long optical fibers \cite{goldschmidt2008spectrally, smith2009photon}, silica waveguides \cite{spring2017chip}, and silicon spiral waveguides \cite{silverstone2014chip}. The second exploits resonant enhancement within high-$Q$ structures, such as silicon-nitride microrings \cite{vaidya2020broadband}. Crucially, the ubiquity of third-order nonlinearity allows these sources to be fabricated on CMOS-compatible platforms, providing a natural pathway toward monolithic integration.

A fundamental technical challenge in SFWM-based sources, especially in amorphous dielectrics like silica, is the cogeneration of uncorrelated background photons via spontaneous Raman scattering. This dominant noise mechanism can be suppressed through cryogenic cooling or circumvented by engineering wide frequency detunings between the pump and the generated photon pairs. Overcoming these noise limitations has driven substantial progress in on-chip source multiplexing and high-fidelity photon generation \cite{spring2013chip}. For instance, \citet{spring2017chip} fabricated an array of 18 heralded SPSs on a single silica chip. With a spectral purity of 97\% and an off-chip heralding efficiency of 52.7\%, this array yielded high-visibility two- and three-photon HOM interference. Similarly, \citet{ren1282021} integrated 128 identical SFWM sources on a single silica chip with HOM visibilities above 90\%.  Advancing the functional complexity of such architectures, \citet{wang2018multidimensional} integrated 16 SPSs on a silicon photonic platform to generate multidimensional entangled states. Focusing on intrinsic source quality, \citet{paesani2020near} engineered silicon-based SPSs yielding a spectral purity of 99\%, a mutual indistinguishability of 98\%, and an on-chip intrinsic heralding efficiency of 91\%. These advancements highlight the viability of SFWM for scalable, monolithically integrated quantum state generation, laying a foundation for large-scale optical quantum processors \cite{pelucchi2022potential, moody20222022}.

\subsubsection{Quantum dots} \label{sec:quantum_dot}

Self-assembled semiconductor quantum dots (QDs) serve as the leading solid-state platform for deterministic single-photon generation \cite{shields2007semiconductor, aharonovich2016solid, senellart2017high}. Confinement of charge carriers in all three spatial dimensions to scales of \SIrange{5}{50}{\nano\metre} produces discrete energy levels. A high-performance QD single-photon source (SPS) requires optimization of three stringent metrics: (i) purity, the deterministic emission of exactly one photon per excitation cycle with negligible multiphoton probability and laser background; (ii) indistinguishability, the polarization, spatio-temporal, and spectral equivalence of emitted photons; and (iii) efficiency, near-unity photon extraction into a collection optic or single-mode fiber. While high purity is straightforward to achieve, various optical excitation techniques have evolved to reach near-perfect indistinguishability. These include nonresonant excitation \cite{michler2000quantum}, p-shell quasiresonant excitation \cite{santori2002indistinguishable, gazzano2013bright}, s-shell resonant excitation \cite{muller2007resonance, xu2007coherent, ates2009post, matthiesen2013phase}, and advanced protocols like cascade emissions \cite{moreau2001quantum} and Raman transitions \cite{fernandez2009optically, he2013indistinguishable}. In particular, s-shell pulsed resonant excitation has generated deterministic single photons with near-perfect purity and indistinguishability \cite{he2013on, wei2014deterministic}.

To improve efficiency, specialized optical nanostructures have been introduced, among them nanowires \cite{claudon2010highly}, nanotrumpets \cite{munsch2013dielectric}, microlenses \cite{gschrey2015highly}, and microcavities. Microcavities with geometries such as micropillars \cite{moreau2001single, pelton2002efficient}, oxide-tapered cavities \cite{strauf2007high}, bullseye cavities \cite{sapienza2015nanoscale}, photonic-crystal (PhC) cavities \cite{madsen2014efficient, liu2018high}, and open cavities \cite{muller2009coupling} increase photon extraction and shorten the radiative lifetime via the Purcell effect. A shorter lifetime accelerates single-photon emission and raises the practical repetition rate for boson-sampling operations. Integrating QDs into micropillar cavities elevated photon extraction efficiencies to 74\% \cite{ding2016on, somaschi2016near, unsleber2016highly}. Parallel efforts produced long sequences containing thousands of single photons with an initial indistinguishability of 95.9\% which decreased to 92.1\% due to slow dephasing \cite{wang2016near, loredo2016scalable}. The SPS output from a single QD can be multiplexed into multiple identical channels with fast optical switches \cite{wang2017high, hummel2019efficient} to drive boson-sampling experiments \cite{loredo2017boson, wang2017high, he2017time, wang2018toward, anton2019interfacing,biriukov2026experimental}. In particular, this technique prepared 20 photons in separable spatial modes for injection into a 60-mode interferometer \cite{wang2019boson}. The overall fiber-coupled efficiency, however, stayed well below 50\%. This bottleneck originated in the polarization-filtering needed to suppress the pump-laser background and isolate single-polarization photons.

Polarized microcavities were introduced to circumvent this polarization-filtering bottleneck. By engineering polarization-selective Purcell modes, this approach permits the direct extraction of single-polarization photons without extra filtering \cite{wang2019towards}. While monolithic micropillars can implement this concept with high robustness against environmental noise, open microcavities serve as a highly versatile alternative. Featuring a bottom planar reflector and an adjustable top concave mirror, open cavities permit the crucial in-situ adjustment of resonance frequencies, spatial alignment, and strain-induced mode splitting \cite{greuter2014small}. By combining this tunable architecture with polarization-selective extraction, recent open-cavity designs have reached photon indistinguishabilities of up to 98\%, together with overall efficiencies of 57\% \cite{tomm2021bright} and 71\% \cite{ding2025high}, as shown in Fig.~\ref{fig:photons_eff}. These advances bring single-photon sources to the 2/3 efficiency threshold for loss-tolerant linear-optical quantum computing \cite{varnava2008good}.

Alternatively, non-s-shell resonant excitation separates the pump and emission frequencies, allowing standard spectral filters to replace efficiency-constrained polarization filters \cite{gustin2020efficient, quilter2015phonon}. One effective scheme employs phase-locked dichromatic laser pulses spectrally detuned from the QD transition to achieve background-free coherent driving \cite{he2019coherently}. A different route uses two-photon excitation at a shorter wavelength in a biexciton-exciton cascade to trigger single-polarization photons at a longer wavelength \cite{santori2001triggered}. This cascade approach, however, is limited by low efficiency because it requires extra heralding detection of the biexciton radiative decay. Furthermore, intrinsic time correlations between the biexciton and exciton decays reduce photon indistinguishability \cite{huber2013measurement, scholl2020crux}. Recent work introduced a stimulated-emission scheme that overcomes both limitations \cite{wei2022tailoring, sbresny2022stimulated, yan2022double}. A stimulation laser pulse applied to the biexciton transition eliminates the need for heralding detection and shortens the biexciton lifetime, thus lifting the indistinguishability of the subsequent exciton photons above 92\%. Projections indicate that an overall efficiency of 51\% becomes attainable with gated QDs and realistic optical elements \cite{wei2022tailoring}.

A third strategy relies on lateral excitation that exploits the geometric orthogonality of excitation and collection paths to eliminate both polarization and spectral filters \cite{muller2007resonance, ates2009post, huber2020filter}. The pump-laser is injected perpendicular to the collection direction, either through off-chip optics or on-chip waveguides \cite{lodahl2015interfacing, dietrich2016gaas, hepp2019semiconductor, elshaari2020hybrid, kim2020hybrid}. Near-unity coupling efficiency between a quantum-dot and a PhC waveguide has been demonstrated \cite{arcari2014near, madsen2014efficient}, and strings of more than 100 single photons have been generated with mutual indistinguishabilities exceeding 96\% and an on-chip source-efficiency of 84\% \cite{uppu2020scalable}. By combining chip-based active demultiplexing \cite{lenzini2017active, papon2019nanomechanical} with further loss reductions in waveguide propagation and out-coupling to external optics, these integrated platforms provide a scalable pathway toward future demonstrations of QCA \cite{uppu2021quantum}.

\subsection{Linear-optical circuits} \label{sec:adv_networks}

\begin{figure*}[!htb]
	\includegraphics[width=1.96\columnwidth]{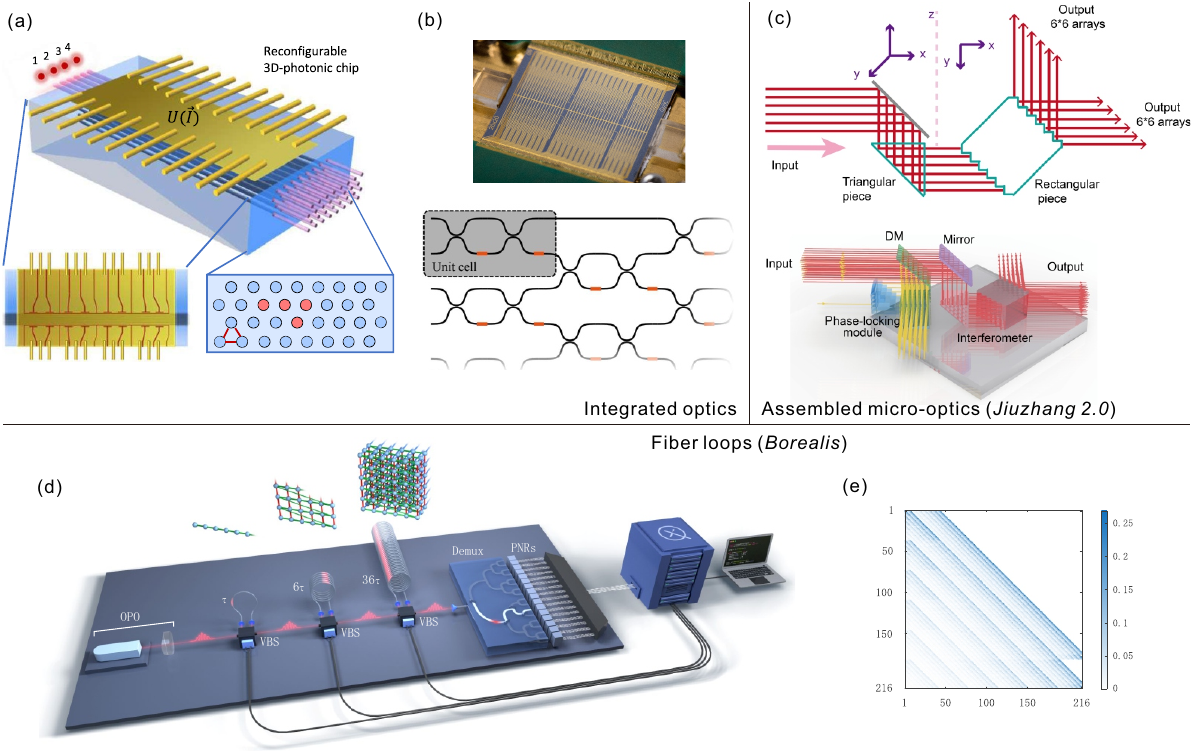}
	\caption{State-of-the-art interferometers. Integrated optics. (a) Reconfigurable, continuously coupled 32-mode circuit with an average efficiency of 44\%. (b) Universal and fully programmable 20-mode processor with an average efficiency of 51\%. Assembled micro-optics. (c) Full connectivity and phase-programmable controllability, with a maximal mode number of 144 and an average efficiency of 78\%. Fiber delay loops. (d) 216-mode configuration  with an average efficiency of 33\% and partial connectivity and partially programmable controllability, as represented in (e) by the absolute values of the unitary matrix entries. (a) Adapted from \citealt{hoch2022reconfigurable}. (b) Adapted from \citealt{taballione202320}. (c) Adapted from \citealt{zhong2021phase}. (d) Adapted from \citealt{madsen2022quantum}.} \label{fig:state_of_the_art_circuits}
\end{figure*}

Linear-optical circuits, also referred to as networks or interferometers, form the physical backbone of boson-sampling experiments. \citet{reck1994experimental} introduced the first scheme to realize an arbitrary discrete unitary transformation using spatial modes, employing a triangular arrangement of beam splitters and phase shifters. \citet{clements2016optica} and \citet{bell2021further} refined this design by proposing a rectangular, symmetric layout that halves the required circuit depth and improves robustness against optical loss. Beyond spatial encoding, theoretical proposals have extended arbitrary linear-optical transformations to other degrees of freedom, including temporal \cite{motes2014scalable, pant2016high}, spectral \cite{folge2024framework}, and orbital angular momentum modes \cite{garcia2011universal}, as well as hybrid encodings \cite{dhand2015realization, goyal2015implementation}.

An ideal boson-sampling interferometer achieves high overall transmission, random matrices with dense mode connectivity, high-fidelity wave-packet overlap, and rigorous phase stability \cite{qi2022efficient,oh2022classical,yang2024speeding}. Over the past decade, three experimental platforms have emerged as leading candidates to meet these stringent criteria: integrated photonics, assembled micro-optics, and fiber delay-loop architectures; see Fig.~\ref{fig:state_of_the_art_circuits}.\footnote{The data in Fig.~\ref{fig:state_of_the_art_circuits}(e) were taken from https://github.com/XanaduAI/xanadu-qca-data.} Integrated photonics facilitated early boson-sampling demonstrations \cite{crespi2013integrated, spring2013boson, tillmann2013experimental}. Low-loss assembled micro-optical interferometers form the foundation for the Jiuzhang series \cite{zhong2020quantum}. Fiber delay-loop systems have also demonstrated large-scale GBS by leveraging their intrinsic mode-number scalability, albeit at the expense of reduced transmission efficiency \cite{madsen2022quantum}.

\subsubsection{Integrated optics} \label{sec:integrated_optics}

Integrated photonic circuits have been instrumental since the earliest boson-sampling experiments \cite{crespi2013integrated, spring2013boson, tillmann2013experimental}. Compared to discrete bulk optical elements, integrated waveguides offer a superior phase stability, compactness, and architecture necessary for universally programmable linear transformations. However, the central engineering bottleneck lies in scaling the system (mode capacity and circuit depth) while strictly minimizing insertion and propagation losses. This subsection reviews the rapid development of silica, silicon, and silicon nitride waveguide platforms, while exhaustive treatments of integrated quantum photonics have been given in specialized reviews \cite{silverstone2016silicon, harris2018linear, wang2020integrated, bogaerts2020programmable}.

Silica-on-silicon planar light-wave circuits (PLCs) offer ultralow losses approaching those of standard optical fibers. Photon losses can be lower than \SI{0.01}{\dB/cm} for propagation and \SI{0.1}{\dB/facet} for coupling \cite{hibino2003silica}. In particular, the integrated two-photon quantum entangling gate \cite{politi2008silica} and the six-mode universal linear interferometer \cite{carolan2015universal} achieved coupling losses of \SI{0.4}{\dB/facet} and an insertion loss of less than \SI{0.1}{\dB} per directional coupler (DC). To minimize propagation and scattering losses, silica-on-silicon PLCs typically employ a low refractive index contrast ($\lesssim 1\%$). This weak optical confinement necessitates large bending radii (on the order of millimeters) and long DC coupling lengths (hundreds of micrometers) \cite{hibino2003silica}. Consequently, achieving high integration densities, such as scaling to circuits with thousands of DC layers, remains geometrically prohibitive.

Femtosecond laser direct writing (FLDW) allows 3D optical waveguides in transparent dielectrics to be fabricated, such as fused silica, by exploiting nonlinear absorption and localized refractive index modification at the laser focus. In contrast to standard planar lithography, FLDW offers inherent flexibility for the rapid prototyping of complex 3D waveguide arrays without requiring masks or a clean-room environment, making it a preferred technique for early boson-sampling experiments \cite{crespi2013integrated, spring2013boson, tillmann2013experimental}. Because FLDW is a dynamic, inscription-based process, waveguide quality is highly sensitive to the precision of the translation stages, which often results in higher propagation losses compared to optimized lithographic PLCs \cite{sakuma2003ultra}. Multiscan inscription can improve FLDW performance, driving propagation losses in fused silica down to \SI{0.07}{\dB/cm} \cite{tan2022effectively, skryabin2024femtosecond}. In 2D configurations, this has yielded fully programmable universal interferometers supporting up to eight modes \cite{hoch2025modular, rodari2025semi}. FLDW unlocks the third spatial dimension, simplifying the topological routing of highly connected interferometric meshes. Building upon this 3D architecture, a reconfigurable device with 32 continuously coupled modes, spanning a 36 mm interaction length with a total insertion loss of only \SI{3.5}{\dB} \cite{hoch2022reconfigurable}, has been realized. The reconfigurable architecture was recently extended to 128 modes \cite{di2026boson}. These results highlight FLDW's unique capacity for fabricating high-mode-number, reconfigurable networks for scalable quantum information processing \cite{zhong2025laser}.

In contrast to silica platforms, silicon-on-insulator (SOI) waveguides offer a high refractive index contrast between the silicon core and the surrounding cladding. This strong optical confinement allows for bending radii smaller than \SI{10}{\micro\meter} and reduces DC lengths by a factor of 40 relative to silica \cite{bonneau2012quantum}. For example, five-photon boson sampling was realized on a silicon chip, where a Haar-random interferometer comprising 15 DC layers was densely packed into a footprint of less than \SI{1}{\mm\squared} \cite{bell2019testing}. Despite this ultrahigh integration density, typical operational systems employing narrow-core, single-mode SOI waveguides \cite{silverstone2014chip, bogaerts2010silicon, harris2017quantum} still face propagation losses exceeding \SI{2}{\dB/cm}, coupling losses above \SI{1.5}{\dB/facet}, and excess DC losses of approximately \SI{0.1}{\dB} \cite{bogaerts2010silicon, sheng2013compact, xu2013near}. These metrics accumulate to overall system losses well above \SI{3}{\dB}, creating a critical bottleneck for scalable multiphoton interference. However, optimized SOI platforms utilizing wider waveguide cores and advanced spot-size converters have demonstrated propagation losses below \SI{0.1}{\dB/cm} \cite{li2012ultralow, zhang2022ultralow} and coupling losses below \SI{0.5}{\dB/facet} \cite{almeida2003nanotaper, mcnab2003ultra}. Consequently, the primary ongoing challenge lies in simultaneously realizing these ultralow-loss metrics within the densely packed, fully programmable architectures required for large-scale quantum circuits.

Silicon nitride (SiN) planar waveguides provide an optimal intermediate platform between the silica and silicon architectures. Owing to a moderate refractive index contrast, SiN achieves integration densities up to an order of magnitude higher than silica, while exhibiting lower sidewall scattering losses than those that limit highly confined silicon waveguides. In particular, the versatility of SiN fabrication allows platforms to be optimized either for ultralow propagation losses below \SI{1}{\dB/\metre} using high-aspect-ratio cores \cite{bauters2011ultrasingle} or for high integration densities with tight bending radii below \SI{1}{\mm} using thicker core geometries \cite{bauters2011ultrahigh}. Exploiting this highly tunable parameter space, universal programmable quantum photonic circuits supporting 8 \cite{taballione20198}, 12 \cite{taballione2021universal, de2022high}, and 20 spatial modes \cite{taballione202320} have been demonstrated, achieving transformation fidelities above 97\% with total on-chip losses bounded below \SI{3}{\dB/mode}. These circuits, together with foundry-scale SiN waveguides integrated into manufacturable quantum photonic stacks \cite{alexander2025manufacturable}, establish SiN as a low-loss platform that is compatible with the efficiency requirements of boson sampling and photonic FTQC \cite{roeloffzen2018low}.

\subsubsection{Assembled micro-optics} \label{sec:assembled_optics}

Discrete bulk optics exhibit low photon loss, yet tabletop assemblies rely on mechanical mounts that are susceptible to thermal drift and vibrations. Integrated optical waveguides resolve these stability issues but introduce high photon loss. To address this trade-off, the assembled micro-optics architecture involves bonding coated glass elements via optical contacting to form monolithic, centimeter-scale interferometers. In this design, optical beams travel through continuous glass blocks instead of confined waveguides and interfere at internal dielectric interfaces. This bulk-propagation geometry maintains phase stability and minimizes scattering loss. \citet{wang2017high} demonstrated boson sampling based on a 2D assembled micro-optic interferometer, achieving a transmission efficiency above 99\%, full connectivity, and strong spatial-mode overlap. Subsequent designs extended this planar geometry into a 3D network supporting 60 modes with an average transmission efficiency of 98.7\% \cite{wang2019boson}. To ensure computational hardness, the transformation matrix of the interferometer requires Haar randomness. \citet{zhong2020quantum} established that tunable input polarizations and intrinsic phase variances within the 3D structures yield statistical distributions that approximate the theoretical Haar measure.

Hybrid-encoding schemes scale mode capacity and enhance operational flexibility. Spatial-polarization hybrid encoding increased the mode capacity to 100 in the Jiuzhang 1.0 processor \cite{zhong2020quantum} and to 144 in the Jiuzhang 2.0 and 3.0 systems \cite{zhong2021phase, deng2023gaussian}. Although the internal beam splitters remained fixed, tuning the individual phases of the input Gaussian states provided partial programmability \cite{zhong2021phase}. This restricted reconfigurability allows for specific applications in graph optimization and machine learning \cite{deng2023solving, gong2026enhancing}. The Jiuzhang 4.0 system advanced this scaling through spatiotemporal hybrid encoding \cite{liu2026gaussian}. The circuit consists of three compact 16-mode interferometers linked by two low-loss passive fiber delay arrays. These arrays apply time delays with a specific sequence of intervals to achieve a cubic scaling of connectivity ($16^3=\num{4096}$) across the spatiotemporal modes. The architecture also incorporates active control via arbitrary input sequence preparation, thermal tuning for spatial reconfiguration, and piezoelectric actuation to adjust fiber delay phases. Integrating hybrid encoding with active modulation yields a large-scale, programmable multiphoton interferometer.

\subsubsection{Fiber loops} \label{sec:fiber_loops}

Fiber-loop-based optical interferometers offer highly compact architectures for resource-efficient computation. A universal interferometer requires just two fiber loops and three dynamic switches, as shown in Fig.~\ref{fig:circuits}(b). In a four-photon experiment, \citet{he2017time} demonstrated a quasiuniversal, electronically programmable circuit based on a single fiber loop. Instead of relying on high-speed but lossy integrated switches \cite{winzer2010spectrally, schindler2013monolithic}, the circuit employed a bulk free-space electro-optic modulator to achieve a transmission efficiency of 97\% and a modulation bandwidth of \SI{80}{\MHz}. Single photons were subsequently routed through a long optical fiber delay line with a coupling efficiency of 92\%. A single loop cycle, which represents an effective beam-splitter operation, achieved an overall efficiency of 83\%. However, the demonstrated circuit was limited to seven cycles owing to the rapid accumulation of optical loss, which severely degraded the multiphoton coincidence rates.

For large-scale GBS, \citet{deshpande2022quantum} proposed a nonuniversal interferometer architecture comprising three fiber loops. The average transmission efficiency of this 216-mode time-domain interferometer, named Borealis, was estimated to be around 33\% \cite{madsen2022quantum}. This architecture would pose significant challenges for standard boson sampling owing to cumulative loss and its resulting quasitriangular interferometer matrix, where approximately one-third of the elements are strictly zero, as shown in Fig.~\ref{fig:state_of_the_art_circuits}(e). This topological limitation is partially mitigated in GBS because the relevant output distribution is governed by the adjacency matrix involving the product of the interferometer matrix and its transpose. Nevertheless, recent numerical analysis suggests that the connectivity of Borealis is insufficient for generating an approximate Haar-random circuit, which reduces the cost of tensor-network simulations \cite{oh2024classical}.

\subsubsection{Fiber beam splitters}

Fused-fiber beam splitters are widely employed in classical optical communications owing to their low loss, high mechanical stability, and inherently alignment-free operation. In early small-scale boson-sampling experiments, a three-fiber beam splitter combined with orthogonal polarization encoding was used to implement a six-mode effective transformation, achieving input coupling efficiencies of approximately 64\% \cite{broome2013photonic, loredo2017boson}. However, to preserve mode uniformity and minimize insertion loss during the fabrication process, standard fused-fiber beam splitters are typically restricted to a small number of coupled spatial modes (usually $\leq 4$). To overcome this geometrical limitation, advanced fabrication techniques such as programmable scanning-torch tapering have been developed. This approach has yielded a 15-fiber fused beam splitter that features complex multiport connectivity with an average insertion loss of only \SI{1}{\dB}, demonstrating the potential to scale toward hundreds of modes via larger fused bundles or cascaded network architectures \cite{lin2015towards}.

Beyond discrete fused single-mode fiber arrays, a distinct and highly scalable approach utilizes the intrinsic mode volume of multimode fibers (MMFs). The primary challenge in this regime lies in programming the inherently random transmission matrix of the MMF. One solution relies on precise wave-front shaping via spatial light modulators to externally determine the coupling and routing of light through the fiber's complex mode structure \cite{defienne2016two}. By actively tailoring the input wave front, this technique has been applied to map specific, high-dimensional quantum transformations onto the MMF, including the recent realization of Fourier and Sylvester interferometers \cite{leedumrongwatthanakun2020programmable, goel2024inverse}. While this wave-front-shaping approach offers significant flexibility and high mode density within a single fiber, substantial improvements in overall system efficiency and transformation fidelity are required before MMF-based programmable circuits can become fully viable for large-scale boson-sampling experiments.

\subsection{Single-photon detectors} \label{sec:adv_detectors}

Single-photon detectors featuring high quantum efficiency and fast temporal response are essential for resolving the complex multiphoton coincidence events in boson-sampling experiments. While a diverse array of detector technologies exists, with comprehensive overviews available in the broader literature \cite{eisaman2011invited, hadfield2009single}, here we confine our scope to the three specific classes of single-photon detectors actively employed in boson-sampling implementations to date.

\subsubsection{Single-photon avalanche diode}

Single-photon avalanche diodes (SPADs), which operate in Geiger mode above the breakdown voltage to achieve macroscopic gain, offer a practically accessible approach to single-photon detection. The system detection efficiency (SDE) of commercial silicon-based SPADs peaks at 70\% near \SI{700}{nm}, with dead times of approximately \SI{50}{ns} and dark-count rates on the order of \SI{100}{Hz}. However, this SDE drops to 35\% at \SI{900}{nm}, a primary emission wavelength for high-performance quantum-dot single-photon sources \cite{thomas2021bright, ding2025high}. This decline occurs because the \SI{1.12}{eV} bandgap of silicon corresponds to a cutoff wavelength near \SI{1100}{nm}, resulting in a sharply decreasing absorption coefficient in the near-infrared regime. To overcome this limitation, SPADs incorporating narrower-bandgap semiconductors, such as InGaAs, extend detection capabilities to longer wavelengths \cite{yu2024recent}. For instance, \citet{fang2020ingaas} demonstrated InGaAs/InP-based SPADs at \SI{1550}{nm} that achieve a 60\% SDE with a \SI{340}{kHz} dark-count rate; optimizing the operating parameters reduces the dark-count rate to \SI{3}{kHz} at the expense of reducing the SDE to 40\%.

\subsubsection{Superconducting nanowire single-photon detectors} \label{sec:snspd}

Superconducting nanowire single-photon detectors (SNSPDs) operate by maintaining a bias current just below the superconducting critical current. Upon the absorption of one or more photons, localized heating disrupts Cooper pairs, triggering a rapid transition to a resistive normal state and generating a measurable voltage pulse. These detectors consist of meandering nanowires fabricated from materials such as tungsten silicide \cite{marsili2013detecting}, molybdenum silicide \cite{reddy2020superconducting}, niobium nitride \cite{hu2020detecting}, and niobium titanium nitride \cite{chang2021detecting}. Because these materials typically exhibit critical temperatures above \SI{3}{\kelvin}, they are compatible with closed-cycle cryostats operating near liquid-helium temperatures.

Despite stringent cryogenic operating requirements, SNSPDs outperform SPADs across several critical metrics. First, their SDE approaches unity \cite{reddy2020superconducting, hu2020detecting, chang2021detecting}, advancing from earlier benchmarks of 93\% \cite{marsili2013detecting}. Commercial systems now provide SDEs exceeding 90\% across the \SIrange{800}{1550}{\nm} wavelength range. In integrated optical platforms, cascading two nanowires on one waveguide has increased this SDE to 99\% \cite{li2025surpassing}. Second, SNSPDs exhibit fast recovery dynamics. For example, \citet{zhang2024superconducting} achieved a 3 dB maximum count rate of 1.7 GHz using a 64-pixel array. Third, although a single SNSPD functions as a threshold detector, pseudo-PNR capabilities can be engineered through the spatial multiplexing of multiple nanowires \cite{divochiy2008superconducting} or time-multiplexing architectures \cite{natarajan2013quantum}. For instance, \citet{deng2023gaussian} constructed a time-multiplexed PNR detector capable of resolving up to eight photons by cascading three fiber delay loops. Comprehensive reviews have detailed these technological advancements \cite{wang2025advances, saalbach2026recent}.

\subsubsection{Superconducting transition-edge sensor}

Transition-edge sensors (TESs) operate at the critical temperature between the superconducting and normal states, where minute thermal excitations trigger a sharp increase in electrical resistance. These sensors achieve SDEs of 98\% at \SI{850}{\nano\metre} \cite{fukuda2011titanium} and 95\% at \SI{1556}{\nano\metre} \cite{lita2008counting}. Note that TESs exhibit a macroscopic electrical response proportional to the absorbed optical energy, enabling intrinsic photon-number resolution. However, these devices rely on materials such as titanium \cite{fukuda2011titanium} and tungsten \cite{lita2008counting}, with critical temperatures between 100 and \SI{400}{\milli\kelvin}. This thermal regime is approximately an order of magnitude lower than that of SNSPDs. As a result, the associated thermal dynamics extend the TES recovery time to approximately \SI{1}{\mu\second}, rendering them roughly 2 orders of magnitude slower than SNSPDs. To circumvent these temporal constraints, high-speed boson-sampling architectures distribute the output photon flux across multiple detectors. For example, the Borealis experiment generated states at a 6 MHz clock rate and further utilized optical switches to demultiplex the temporal sequence into 16 parallel TES channels \cite{madsen2022quantum}. This routing strategy reduced the photon hit rate per detector, accommodating the slow thermal relaxation of the sensors.

\subsection{Alternative bosonic platforms}

Boson sampling is not restricted to standard linear-optical networks but instead extends to any physical platform obeying bosonic statistics. Superconducting microwave cavities offer a promising solid-state implementation leveraging circuit quantum electrodynamics. Early experiments in this domain demonstrated the deterministic synthesis of arbitrary microwave Fock states \cite{hofheinz2009synthesizing} and high-fidelity PNR detection \cite{hofheinz2008generation, johnson2010quantum}. In this architecture scalability depends on the speed of state preparation, unitary operations, and measurement, all of which must be completed within the finite coherence time of the microwave cavities. Under realistic physical constraints, \citet{peropadre2016proposal} projected that existing microwave technologies could reach approximately 500 operations with up to 20 photons. 

When we shift from electromagnetic excitations to mechanical degrees of freedom, trapped ions offer a viable strategy to realize universal bosonic simulators through collective vibrations \cite{lau2012proposal, chen2021quantum}. In this framework the motional phonon states of the trapped ions encode the bosonic modes. The required phase-shifting and beam-splitting operations for these phonons are realized by modulating the trapping potentials. \citet{shen2014scalable} proposed a scalable architecture for boson sampling using the local transverse phonon modes of trapped ions. Building on these theoretical foundations, \citet{chen2023scalable} demonstrated a programmable four-mode phonon network capable of generating and measuring arbitrary phonon states with a fidelity of 96.7\%. Scaling this hardware to over 100 collective modes would yield a computational complexity comparable to advanced optical platforms.

Massive particles, such as noninteracting neutral atoms with integer spin, provide a robust matter-wave alternative for large-scale boson sampling \cite{cronin2009optics, bouchard2021two}. Recent experiments have advanced from two-atom interference \cite{kaufman2014two, lopes2015atomic} to generalized multiparticle interference \cite{islam2015measuring, robens2024boson}, culminating in boson sampling with 180 atoms across about \num{1000} lattice sites \cite{young2024atomic}. This rapid scaling relies on optical tweezers to prepare and rearrange neutral atoms with high fidelity \cite{endres2016atom, barredo2016atom, young2022tweezer}. Following state preparation, atomic tunneling in a noninteracting optical lattice drives the unitary evolution, and quantum gas microscopy resolves the final atomic positions \cite{bakr2009quantum, sherson2010single}. By matching the particle number and state-space dimensionality of advanced photonic networks, neutral-atom platforms have established themselves as a robust physical architecture for demonstrating QCA.

\section{Experimental verifications} \label{sec:verification}

\begin{table*}[!htb]
		\centering
		\caption{Summary of boson-sampling classical verification methods. Scalable implies it does not require exponential classical computing time or exponential numbers of samples. All listed methods can rule out various classical hypotheses, except the RNE, which addresses only the uniform distribution.} \label{tab:verification}
		\begin{ruledtabular}
			\begin{tabular}{P{0.19\linewidth}P{0.09\linewidth}P{0.72\linewidth}}
				Methods & Scalable? & References \\
				\midrule
				RNE & Y & \citealt{aaronson2014bosonsampling,spagnolo2014experimental,carolan2014experimental} \\
				 & & \citealt{bentivegna2015experimental,he2017time,wang2018toward} \\
				LR test & N & \citealt{spagnolo2014experimental,bentivegna2015experimental,he2017time,hoch2022reconfigurable} \\
				 & & \citealt{wang2017high,wang2018toward,zhong201812,zhong2019experimental} \\							
				Bayesian test & N & \citealt{carolan2014experimental,bentivegna2014bayesian,he2017time,wang2017high} \\
			 	 & & \citealt{viggianiello2018optimal,paesani2019generation,madsen2022quantum} \\
				 & & \citealt{zhong2021phase,deng2023gaussian} \\
				HOG ratio test & N & \citealt{zhong2020quantum} \\
				XE benchmark & N & \citealt{madsen2022quantum,martinez2024linear} \\
				Cluster grouping & Y & \citealt{wang2016certification,shchesnovich2016universality,shchesnovich2021distinguishing, shchesnovich2022boson,agresti2019pattern} \\
				 & & \citealt{opanchuk2018simulating,seron2024efficient,anguita2025experimental,bradler2021graph} \\
				 & & \citealt{flamini2019visual,dellios2025validationpla,dellios2025validationqst,bressanini2025binned,bulmer2024simulating} \\
				 & & \citealt{giordani2023certification, iakovlev2023benchmarking, mazanik2025boson} \\
				Low-order correlations & Y & \citealt{walschaers2016statistical,giordani2018experimental} \\
				 & & \citealt{walschaers2020signatures,zhong2020quantum,zhong2021phase,deng2023gaussian} \\							
				High-order correlations & N & \citealt{zhong2021phase} \\
				Suppression law & Y & \citealt{tichy2014stringent,carolan2015universal,crespi2015suppression,su2017multiphoton} \\
				 & & \citealt{crespi2016suppression,dittel2018totally,dittel2017many,viggianiello2018experimental,viggianiello2018optimal}						
			\end{tabular}
		\end{ruledtabular}
\end{table*}

Generating a computationally intractable sample constitutes only the first step in demonstrating QCA. Proving that the sample originates from the intended target distribution presents a distinct challenge. Full statistical hypothesis testing provides a mathematical framework to exclude alternative classical models. As the system size scales, computing the exact ideal probabilities for these tests requires exponential computational resources. To circumvent this exact-simulation bottleneck, novel protocols exploit physical phenomena, such as bosonic bunching and low-order correlations, to eliminate multiple classical hypotheses in polynomial time. While these approaches build empirical confidence in the experimental outputs, specific classical spoofing models can still bypass such heuristic metrics. How to establish a conclusive, polynomial-time verification protocol for scalable boson sampling therefore remains an open question.

\citet{gogolin2013boson} formulated the initial verification problem, demonstrating that distinguishing a boson-sampling distribution from a uniform distribution requires explicit knowledge of the optical network. In response, \citet{aaronson2014bosonsampling} proposed the row-norm estimator (RNE), defined as the squared product of row norms for the associated submatrices. This estimator shows a weak but robust correlation with the permanent function and features a polynomial-time complexity of $O(n^{2})$. Early small-scale experiments implemented the RNE to validate hardware outputs against uniform distributions \cite{spagnolo2014experimental, carolan2014experimental}. However, the RNE fails to exclude spoofing strategies that incorporate partial circuit information, such as substituting indistinguishable bosons with classical particles. Subsequent protocols exploiting statistical theories and physical principles have since emerged to rule out these tractable alternatives, as summarized in Table~\ref{tab:verification} and detailed in Secs.~\ref{sec:stat}--\ref{sec:bey}.

Practical boson-sampling experiments face inherent noise sources. \citet{kalai2014gaussian} demonstrated that, under a Gaussian noise model with a constant error rate, low-degree polynomials can approximate the output probabilities in polynomial time. Extensive research has explored realistic imperfections, including photon losses \cite{rohde2012error}, network errors \cite{arkhipov2015bosonsampling, leverrier2015analysis}, and photon distinguishability \cite{rohde2012optical, shchesnovich2014sufficient, shchesnovich2015partial, shchesnovich2015tight, tichy2015sampling, rohde2015boson, tillmann2015generalized}. For noise amplitudes decaying at $O(1/n)$, however, \citet{shchesnovich2019noise} established that collision-free noisy boson sampling is as computationally hard as the ideal counterpart. The interplay among hardware noise, approximate classical simulation, and robust verification continues to drive the development of the field.

\subsection{Statistical inference} \label{sec:stat}

Statistical inference provides the mathematical foundation for verifying boson-sampling results. Let $p_x$ and $q_x$ denote the probabilities of a specific sample $x$ under the ideal boson-sampling hypothesis and an alternative model. The likelihood ratio (LR) for this sample is defined as $p_x/q_x$. Evaluating these ratios against predefined thresholds across a large dataset allows one to discriminate between competing models. Unlike the RNE test, the LR approach adapts to arbitrary alternative distributions, offering a versatile hypothesis-testing framework. For example, \citet{spagnolo2014experimental} employed this method to rule out distinguishable-photon sampling, and \citet{zhong2019experimental} applied the test to exclude thermal sampling.

The Bayesian paradigm extends this logic to evaluate the posterior probabilities of competing hypotheses. Under the assumption of equal prior probabilities for both models \cite{bentivegna2014bayesian}, the probability that the experimental sample set $S_{\mathrm{exp}}$ originates from the ideal distribution is given as
\begin{align} \label{eq:rb}
	{r_{\text{B}}} = \frac{{{{\Pr }_{{\text{ideal}}}}({{{S}}_{\exp }})}}{{{{\Pr }_{{\text{ideal}}}}({{{S}}_{\exp }}) + {{\Pr }_{{\text{mock-up}}}}({{{S}}_{\exp }})}},
\end{align}
where the respective likelihoods are \mbox{${{{\Pr }_{{\rm{ideal}}}}({{{S}}_{\exp }})}={\prod}_{x}{p_x}$} and \mbox{${{{\Pr }_{{\text{mock-up}}}}({{{S}}_{\exp }})}={\prod}_{x}{q_x}$}. A value of $r_{\mathrm{B}}$ approaching unity indicates ideal sampling, whereas a value near zero favors the alternative. Experiments have applied this Bayesian approach to rule out uniform \cite{carolan2014experimental}, distinguishable-photon \cite{bentivegna2014bayesian}, mean-field \cite{he2017time}, and squashed-state mock-up distributions \cite{madsen2022quantum}. However, the computational overhead of evaluating exact permanents or hafnians renders this method impractical for real-time validation beyond ${\sim}35$ photons \cite{flamini2020validating}.

To provide a physical interpretation for constructive quantum interference, \citet{zhong2020quantum} introduced the heavy output generation (HOG) ratio test,
\begin{align}
	{r_{{\rm{HOG}}}} = \frac{{{{\Pr }_{{\text{ideal}}}}({{{S}}_{\exp }})}}{{{{\Pr }_{{\text{ideal}}}}({{{S}}_{\exp }}) + {{\Pr }_{{\text{ideal}}}}({{{S}}_{{\text{mock-up}}}})}},
\end{align}
where ${{{\Pr }_{{\text{ideal}}}}({{{S}}_{{\text{mock-up}}}})}$ represents the probability of obtaining the mock-up samples under the ideal distribution. The ratio form cancels unknown global scaling constants in the ideal distribution, thereby avoiding the cost of computing absolute probabilities. With advancements in phase-space simulation methods \cite{drummond2022simulating,drummond2026matrix}, this evaluation advantage has diminished significantly. Subsequent analyses revealed that the HOG method is susceptible to spoofing by postselecting classical samples based on low-order marginal distributions \cite{oh2023spoofing}. The Jiuzhang 3.0 experiment mitigated this loophole by employing pseudo-PNR detectors alongside stronger validation tests \cite{deng2023gaussian}.

The cross-entropy (XE) benchmark constitutes another foundational metric \cite{boixo2018characterizing}. For a set of $N_\mathrm{samples}$ experimental samples, the XE is defined as \cite{madsen2022quantum}
\begin{align}
	{\mathrm{XE}_\mathrm{exp}} = \frac{1}{N_\mathrm{samples}}\log [\text{Pr}_\mathrm{ideal}(S_\mathrm{exp})].
\end{align}
The HOG ratio can be reformulated as a logistic function of the XE difference \cite{villalonga2021efficient},
\begin{align}
	{r_\text{HOG}} = \frac{1}{1 + {e^{-{N_\mathrm{samples}}({\mathrm{XE}_\mathrm{exp}}- {\mathrm{XE}_\text{mock-up}})}}}.
\end{align}
A variant known as linear XE omits the logarithmic function \cite{arute2019quantum}. This variant serves as a standard benchmark for RCS \cite{aaronson2019classical} and was adapted for GBS \cite{martinez2024linear}. Recent studies highlight intrinsic limitations of the XE metric \cite{gao2024limitations}, with classical tensor-network algorithms matching the Sycamore processor's cross-entropy benchmarking (XEB) fidelity at far lower time and energy cost \cite{fu2024achieving,zhao2025leapfrogging}. These algorithmic advancements emphasize the necessity for scaled physical hardware and rigorous statistical validation protocols.

\subsection{Dimensionality reduction} \label{sec:dim_re}

The statistical inference methods presented in Sec.~\ref{sec:stat} involve calculation of the theoretical probabilities of boson sampling. As the photon number $n$ and the mode number $m$ increase, both the simulation and the verification of boson sampling become computationally demanding. To mitigate this difficulty, dimensionality reduction of the sample space offers a practical solution.

The multiphoton bunching effect is generally most pronounced for indistinguishable bosons and diminishes with partial distinguishability, as exemplified by two-photon HOM interference and three-photon boson-sampling experiments \cite{carolan2014experimental}. However, certain linear-optical networks violate this trend. In a seven-mode interferometer constructed from a five-mode Fourier transform circuit, partially distinguishable photons show stronger bunching than indistinguishable ones \cite{seron2023boson}. The problem is further complicated because semiclassical mean fields also produce bunching signatures. \citet{tichy2014stringent} suggested to address these ambiguities by employing a stringent multiphoton suppression law applicable only to dedicated geometries, such as Fourier \cite{tichy2010zero} and Sylvester interferometers \cite{crespi2015suppression}. Fully programmable networks can initialize these specific transformations to allow experimental verification, though this reconfiguration risks introducing new hardware errors. To avoid reliance on specific interferometer geometries, \citet{shchesnovich2016universality} argued that in any nontrivial linear network the probability that all $n$ input photons occupy a chosen subset of $k$ output modes is maximized only by fully indistinguishable bosons for $k\ge n$ (or $k=1$). For any fixed interferometer the same probability is the permanent of a positive-semidefinite matrix, which can be estimated more efficiently than a general permanent \cite{chakhmakhchyan2017quantum}. To achieve efficient verification with polynomial sample sizes, \citet{seron2024efficient} incorporated the bunching effect into grouped output modes, whose relevant distribution can be approximated in polynomial time via Gurvits's permanent-approximation algorithm \cite{gurvits2005complexity}. This grouped-mode approach was validated in recent experiments \cite{anguita2025experimental} and extended to GBS \cite{bressanini2025binned,bulmer2024simulating,dellios2025validationpla,dellios2025validationqst}.

Marginal distribution analysis provides an alternative approach to dimensionality reduction. Although marginals capture only partial information about the overall distribution, they require reduced computational overhead and fewer samples. In this framework truncated $k$th-order correlation functions quantify the extent to which the $k$-partite marginal cannot be factored into lower-order correlations up to order $k-1$. These functions are defined recursively as \cite{duneau1973decrease}
\begin{align*}
	{\kappa (X_{1}X_{2} \cdots X_{k})=\mathbb{E}(X_{1}X_{2} \cdots X_{k})-\sum_{p\in P_k}\prod_{b\in p}\kappa[(X_i)_{i\in b}]},
\end{align*}
where $P_k$ runs over all nontrivial partitions of $\{1,2,...,k\}$. Second-order \cite{walschaers2016statistical, phillips2019benchmarking, flamini2020validating} and third-order correlations \cite{walschaers2018statistical} serve as practical experimental verification tools. In contrast, low-order marginals have informed the development of fast classical spoofing algorithms \cite{renema2018efficient,renema2020marginal}. This adversarial approach stems from studies on Gaussian noise thresholds, which approximate noisy boson-sampling distributions using low-degree polynomials \cite{kalai2014gaussian, shchesnovich2019noise}. Exploiting correlations up to the third order, greedy algorithms have matched the XE scores of the Jiuzhang 1.0 and 2.0 processors while achieving lower total variation distances on low-order marginals of up to 14 modes \cite{villalonga2021efficient}. These spoofing methods have been extended to fifth-order cumulants \cite{dodd2026fast}, with the cost of such emulators growing as $O(m^k)$ in the mode number $m$ and truncation order $k$. High-order correlations would in principle lie beyond their reach; verifying them experimentally, however, demands correspondingly lower loss and noise \cite{aaronson2021gaussian}. Experimentally, \citet{zhong2021phase} measured truncated correlation functions up to fourth order and, extrapolating on the $p$ values of a Spearman rank-order test between measured and predicted correlations, inferred significant correlations up to order $19\pm1$ for $p<0.05$. Related tests include void probabilities on chosen output ports in Fock-state boson sampling \cite{shchesnovich2022boson,shchesnovich2021distinguishing}, detector binning \cite{seron2024efficient,anguita2025experimental}, and the simultaneous matching of several indicators such as grouped-count $Z$ scores and XEB \cite{goodman2026gaussian}.

Machine-learning classification provides a third route to validating boson-sampling devices. These techniques identify common experimental pathologies, such as photon distinguishability or thermal contamination, and separate genuine quantum interference from classical spoofing without evaluating \#P-hard matrix functions at large scales. Two primary feature-extraction strategies provide interpretable multiphoton signatures and strong robustness against unknown circuit parameters. The first relies on coarse graining \cite{wang2016certification}, which aggregates output configurations into clusters based on the $L_1$ distance between their photon-number distributions. This concept evolved into automated pattern recognition using $K$-means clustering \cite{agresti2019pattern} or $t$-distributed stochastic neighbor embedding combined with convolutional neural networks \cite{flamini2019visual}. The second strategy exploits photon-number orbits \cite{bradler2021graph}, which group output configurations into equivalence classes based on permutation symmetry. Building on this approach, \citet{giordani2023certification} trained neural-network and kernel classifiers for GBS. A related graph-theoretic strategy constructs Hamming networks from observed collision-free bit strings. Using the mean and variance of the resulting degree distributions as features, logistic regression classifiers separate ideal quantum outputs from distinguishable-photon noise \cite{iakovlev2023benchmarking}. Beyond conventional classification models, analyzing the graph-property evolution of wave-function networks as the sample space fills provides an alternative to isolating true boson sampling from classical simulations \cite{mazanik2025boson}. Although these pattern-recognition and network-based methods require only moderate sample sizes, ensuring their guaranteed resilience against adversarial classical simulators remains an active area of investigation.

\subsection{Beyond classical verification}  \label{sec:bey}

The computational hardness of approximate boson sampling relies on the anticoncentration property of Gaussian random-matrix permanents, which is detailed in Sec.~\ref{sec:hardness}. This property implies that output probabilities do not concentrate near zero for most configurations. The second moments of the output probabilities remain small enough in absolute scale that, on the exponentially large outcome space, a typical instance has high min-entropy. Any noninteractive certification from classical samples and a description of the target therefore requires exponentially many samples \cite{hangleiter2019sample}. To circumvent this limitation, the field has shifted toward the classical validation methods discussed earlier. An alternative approach provides the verifier with quantum resources, a broad paradigm reviewed by \citet{eisert2020quantum}.

Providing the verifier with limited quantum capabilities introduces distinct certification pathways based on trusted state preparation, instance design, or trusted measurement. For state preparation \citet{liu2016certification} proposed to inject test states with exactly one photon per input mode. Under this configuration, mean-field samplers produce flat statistics, whereas genuine multiboson interference yields structured distributions. This contrast allows clear discrimination in small systems, but the required sample size scales poorly with photon number. For instance design the suppression law of Sec.~\ref{sec:dim_re} replaces Haar-random matrices with structured matrices to generate specific forbidden output events. Such events falsify semiclassical models, yet they depart from the standard random-unitary setting required for rigorous hardness proofs. For measurement strategies single-mode Gaussian techniques such as homodyne and heterodyne detection allow for efficient fidelity estimation across broad classes of quantum states under realistic experimental assumptions \cite{aolita2015reliable, chabaud2021efficient, zhao2025complexity, mele2025learning}. Alternatively, classical shadows based on randomized passive linear optics and PNR measurements permit the efficient evaluation of various observables for unknown photonic states \cite{thomas2026learning}. These approaches provide stronger mathematical guarantees than complexity-based statistical benchmarks, at the cost of greater reliance on the trustworthiness of the verifier’s measurement apparatus.

\section{Classical simulations} \label{sec:simulation}

The ultimate goal of boson-sampling experiments is to demonstrate QCA over classical computers. To rigorously establish this boundary, it is essential to map the exact capabilities and limits of classical simulation algorithms. This section reviews the landscape of these classical strategies, which serve as the benchmarks for NISQ photonic processors. We begin by examining exact-simulation algorithms in Sec.~\ref{sec:exact}. These exact methods rely on computing the sampling probabilities (permanent or hafnian) and establish the theoretical \#P-hard baseline by generating perfect samples from ideal, noiseless photonic networks. However, comparing an ideal classical algorithm against a noisy, imperfect quantum experiment provides an incomplete picture of QCA. Consequently, there has been a rapid development of approximate simulation algorithms. As detailed in Secs.~\ref{sec:expl} and \ref{sec:app}, these algorithms exploit inherent hardware vulnerabilities, such as photon loss and partial distinguishability, to generate realistic, noisy samples at significantly reduced computational costs.

\subsection{Exact simulations} \label{sec:exact}

In linear algebra the permanent of a square matrix is a polynomial function that closely resembles the determinant. It shares the identical sum-over-permutations structure but lacks the alternating sign. This minor mathematical distinction leads to a divergence in computational complexity. As summarized in Table~\ref{tab:functions}, unlike the determinant, which is computable in polynomial time using Gaussian elimination, no polynomial-time algorithm is known for evaluating the permanent. \citet{valiant1979the} proved that computing the permanent is \#P complete for $(0,1)$ matrices, rendering the general problem \#P hard. The complexity class \#P comprises the counting versions of NP decision problems and is widely believed to be harder than NP. A na{\"i}ve evaluation of an $n \times n$ matrix permanent by direct summation requires $O(n \cdot n!)$ arithmetic operations. Ryser's inclusion-exclusion formula improves this exponential scaling to $O(n^2 2^n)$ operations \cite{ryser1963combinatorial}. Further optimization, achieved by traversing the $2^n$ subsets in Gray code order \cite{nijenhuis1978combinatorial}, reduces the complexity to $O(n 2^n)$. Thus, the asymptotic time required for a classical computer to evaluate the permanent is given as
\begin{align} \label{eq:tau_c}
	\tau_\mathrm{c} \approx \frac{n 2^{n}}{A},
\end{align}
where $A$ represents the classical operational speed. Even at this optimized scaling rate, computing the permanent of a $50 \times 50$ matrix on high-performance computing clusters requires about an hour \cite{wu2018benchmark}. A $62 \times 62$ matrix computation, representing the state of the art, requires 1.63 days on a cluster of 192 GPUs \cite{elbek2026superman}.

In quantum physics the permanent and the determinant describe the sampling behavior of noninteracting bosons and fermions, respectively. For boson sampling the permanent sums over the complex transition amplitudes of all paths mapping a given input configuration to a specific output one. The most straightforward classical approach to exact simulation reconstructs the full probability distribution by computing the permanents of all possible output configurations. This brute-force method is intractable because it requires one to evaluate a superpolynomial number of permanents, with each taking a time $\tau_\mathrm{c}$. To avoid explicit reconstruction of the distribution, alternative algorithms generate samples directly. Rejection sampling provides a pedagogical example \cite{fishman2013}. In this protocol, an output configuration $\ket{T_i}$ is sampled uniformly from the configuration space alongside a random number $u \in [0,\mu]$, where $\mu$ exceeds the maximum probability $p_\text{max}$ of the boson-sampling distribution. The configuration $\ket{T_i}$ is accepted if $u < |\alpha_i|^2$ [Eq.~\ref{eq:pr_event}], and rejected otherwise. Since $p_\text{max}$ drops superpolynomially as the photon number increases, na{\"i}vely setting an upper bound $\mu = 1$ results in an impractically low acceptance rate. Randomized algorithms provide a tighter estimate for $p_\text{max}$ using $O(m^2 n)$ evaluations of $n \times n$ permanents \cite{neville2017classical}. Nevertheless, the proposal still yields low acceptance rates for large systems.

To improve generation rates, \citet{neville2017classical} applied Metropolized independence sampling, a Markov chain Monte Carlo technique that proposes candidate configurations from the computable distribution of distinguishable particles rather than a uniform background. This approach yields approximate samples from the ideal boson-sampling distribution. Numerical benchmarks indicate an effective cost of 100--200 evaluations of $n \times n$ permanents per valid sample for $n = 30$. Expanding on this framework, \citet{liu2020sample} developed sample-caching techniques to eliminate chain autocorrelation and avoid rejection loss. For large datasets, this strategy produces highly independent approximate samples at a cost approaching a single permanent evaluation per sample. Unlike these approximate methods, \citet{clifford2018classical} established a provable exact classical sampling algorithm. By constructing output configurations photon by photon using a chain-rule decomposition with updated permanents, they generated independent and identically distributed samples using their method at an effective cost of two permanent evaluations per sample. Since each sample requires at least one permanent computation in the collision-free regime, this evaluation constitutes the fundamental time bottleneck ($\tau_\mathrm{c}$) for exact classical simulation algorithms of standard boson sampling.

The exact simulation of GBS depends on the hafnian for PNR detectors. Exact samples are generated sequentially using a chain-rule approach that computes conditional probabilities from updated Gaussian marginals. The time complexity of this method scales exponentially with the number of detected photons $n$, requiring $O(m n^3 2^{n/2})$ operations \cite{quesada2022quadratic}. This sequential method avoids brute-force hafnian evaluation for the entire output pattern but retains the fundamental exponential scaling with photon number. For setups with threshold detectors, probabilities are governed by the Torontonian, which is expressible as an infinite sum over hafnians. Therefore, computations of the Torontonian and the hafnian share exponential dependence on the number of photon clicks \cite{bulmer2022boundary}. While certain approximations or specialized instances permit favorable prefactors, generating a single exact sample generally requires more computational effort than the evaluation of an $n \times n$ hafnian \cite{bjorklund2019faster} or Torontonian \cite{kaposi2021polynomial}. Consequently, exact simulation of GBS is subject to an exponential bottleneck rooted in the evaluation of these intractable matrix functions. This observation aligns with the conjectured thresholds for QCA detailed in Sec.~\ref{sec:GBS}.

\subsection{Exploitable loopholes} \label{sec:expl}

While Sec.~\ref{sec:exact} established the fundamental computational bottlenecks that arise when simulating ideal boson sampling, realistic experimental implementations inevitably suffer from physical imperfections. These hardware vulnerabilities can render the sampling task far more amenable to efficient classical simulation. This subsection examines the impact of three primary vulnerabilities: partial photon distinguishability, photon loss, and the limited size and connectivity of photonic networks.\footnote{Input phase noise in GBS does not necessarily reduce the computational complexity \cite{paryzkova2026input}.} All these effects substantially degrade computational hardness and therefore must be carefully addressed in both theoretical analyses and experimental implementations.

\subsubsection{Photon distinguishability} \label{sec:dis}

Spatiotemporal errors degrade photon indistinguishability and undermine multiphoton interference. Three prominent mechanisms drive this degradation. First, source time jitter arises from classical uncertainty in the preparation time of the photon wave packets, yielding a temporally mixed state. Such jitter originates from factors like the finite time resolution of a heralding detector in an SPDC source. Second, source spectral impurity represents the spectral-domain analogue of time jitter and is detrimental for heralded SPDC sources. When the generated photon pair lacks perfect spectral separability, heralding one mode projects the conjugate mode onto a spectrally mixed state. Third, mode mismatch at the beam splitter occurs whenever the interacting optical modes lack perfect spatial or temporal alignment. In the limit of full distinguishability, boson samplers obey classical statistics that admit efficient classical simulation.

Modeling these imperfections requires a representation that accommodates the spatiotemporal structure of optical fields \cite{rohde2005frequency}. Ideal indistinguishable photons are defined by a single creation operator acting on the vacuum state, $\ket{1}=\hat{a}^\dag\ket{0}$. Physical photons, however, feature a rich spatiotemporal structure and fall short of perfect indistinguishability. To capture this complexity, one replaces standard creation operators with continuous-mode operators \cite{rohde2007spectral}. For a pure temporal degree of freedom, the mode operator is defined as
\begin{align}
	\hat{A}^\dag_\psi = \int_{-\infty}^\infty \psi(t) \hat{a}^\dag(t) \,dt,
\end{align}
where $\hat{a}^\dag(t)$ creates a photon at a specific time $t$ and $\psi(t)$ denotes the normalized temporal distribution function satisfying $\int_{-\infty}^\infty |\psi(t)|^2 \, dt = 1$. The corresponding single-photon state becomes $\ket{1_\psi} = \hat{A}^\dag_\psi \ket{0}$. This formalism generalizes to arbitrary degrees of freedom. When transverse spatial coordinates $x$ and $y$ are incorporated, the mode operator expands to an integral over the full spatiotemporal profile $\psi(t,x,y)$.

The indistinguishability between two photons depends on the overlap of their respective distribution functions, which is given as $\langle 1_\psi | 1_\phi \rangle = \int_{-\infty}^\infty \psi^*(t)\phi(t) \,dt$. To quantify partial distinguishability across a multiphoton system, one constructs an orthonormal basis of distribution functions $\{\xi_k\}$, where $\xi_0$ designates the ideal target mode. Under a uniform error model, the creation operator for the $i$th input photon takes the form \cite{rohde2012optical}
\begin{align}
	\hat{A}^\dag_{\psi_i} = \alpha \hat{A}^\dag_{\xi_0} + \sqrt{1-|\alpha|^2} \hat{A}^\dag_{\xi_i}.
\end{align}
In this model every input photon shares an amplitude overlap $\alpha$ with the ideal mode $\xi_0$, while the residual components $\xi_i$ are mutually orthogonal. Consequently, $|\alpha|^2$ defines the fidelity of each input photon with respect to the ideal target mode. This framework extends to incoherent processes such as time jitter. For a temporally mixed state, the density matrix becomes a classical mixture of orthogonal mode projectors rather than a coherent superposition, yielding an equivalent operational fidelity.

Assuming independent imperfections, the single-photon input fidelity is $F_\mathrm{in} = |\alpha|^2$, and the global indistinguishability of an $n$-photon input state scales as $F_\mathrm{total} = F_\mathrm{in}^n$. Because quantum state fidelity is invariant under unitary evolution, the final output fidelity equals the input fidelity, $F_\mathrm{out} = F_\mathrm{total}$. Operationally, $F_\mathrm{out}$ represents the probability that a given experimental sample will originate from the ideal target boson-sampling distribution rather than an erroneous distinguishable distribution. This exponential scaling imposes stringent demands on the photon sources. For example, achieving a global output fidelity of $F_\mathrm{out} = 0.2\%$ requires a single-photon input fidelity of $F_\mathrm{in} \approx 0.88$ for an $n=50$ photon experiment. While optical platforms routinely demonstrate this level of single-photon interference, maintaining it across dozens of photons necessitates rigorous engineering. Further quantitative analysis of these scaling requirements is provided in Sec.~\ref{sec:truncation}.

\subsubsection{Photon loss}

Boson sampling offers a fundamentally greater tolerance for photon loss than universal optical quantum computing. Early analyses by \citet{rohde2012error} highlighted a distinction between lossy single-photon states and phase-diffused squeezed states, indicating that the introduction of additional input photons can mathematically compensate for the detrimental effects of photon loss on computational complexity. Furthermore, \citet{aaronson2016bosonsampling} established a theoretical foundation by proving that, assuming that loss occurs symmetrically at the input, boson sampling maintains its computational hardness as long as the absolute number of lost photons is constant as the system scales.

Nevertheless, this theoretical resilience does not imply that photon loss can be disregarded when pushing for practical QCA. \citet{rahimi2016sufficient} employed a phase-space approach, incorporating the effects of detector dark counts, to demonstrate that classical algorithms can efficiently simulate boson sampling when photon-loss rates exceed a specific threshold. Subsequent studies revealed that classical simulation becomes tractable if the number of surviving photons is $o(\sqrt{n})$ \cite{oszmaniec2018classical, garcia2019simulating}. The underlying physical intuition is that under heavy attenuation, the highly entangled state generated inside the network rapidly decoheres, allowing it to be well approximated by classical states that are amenable to classical sampling.

For GBS \citet{qi2020regimes} derived a sufficient condition for classical simulability within an error $\varepsilon$ based on the non-negativity of the quasiprobability distributions of classical light. This classical boundary is defined by the inequality
\begin{align} \label{eq:ineqoh}
	{\mathop{\rm sech}\nolimits} \{ \frac{1}{2}\Theta [\ln (\frac{{1 - 2{q_D}}}{{\eta {e^{ - 2r}} + 1 - \eta }})]\} > {e^{ - {\varepsilon ^2}/4K}},
\end{align}
where $\Theta(x) := \max(x,0)$ is the ramp function. The variables $r$, $K$, $\eta$, and $q_D$ denote the input squeezing parameter, the number of squeezed-light sources, the overall single-photon system efficiency, and the ratio of the dark-count rate to the photodetector efficiency, respectively. For instance, the early GBS experiment by \citet{paesani2019generation} with parameters $r \simeq 0.1$, $K=4$, $\eta=0.088$, and $q_D \simeq 1.3 \times 10^{-4}$ satisfies Eq.~\ref{eq:ineqoh} and can thus be efficiently simulated classically with an approximately 2\% error. In contrast, large-scale platforms such as Jiuzhang 2.0 and Borealis strongly violate this inequality and operate well outside the regime of validity of this classical approximation. Nevertheless, violating this particular condition is necessary but not sufficient to rule out all possible classical simulation strategies or spoofing heuristics within feasible computational resources. Advanced classical counterstrategies are discussed in Sec.~\ref{sec:tensor_network}.

\subsubsection{Circuit size and connectivity} \label{sec:size}

The computational complexity of boson sampling relies on random-matrix theory. Any lossless linear-optical network is described by a unitary matrix $U$, with output probabilities given by the squared permanents of the corresponding submatrices. Two key conditions ensure that these submatrices exhibit Gaussian randomness. First, the mode number $m$ should scale to far exceed the photon number $n$. The original proof requires $m$ to equal $\omega(n^5)$ \cite{aaronson2013the}, whereas a plausible random-matrix conjecture reduces this bound to the bosonic birthday-paradox threshold $m=\omega(n^2)$ \cite{aaronson2013the, arkhipov2012the, spagnolo2013general}. Recent theoretical progress narrows the gap to practical hardware: simulating bipartite GBS is hard at $m=\Theta(n^2)$ under standard conjectures \cite{grier2022complexity}, and recent work extends this hardness to the saturated regime $m=\Theta(n)$ \cite{bouland2026complexity,grier2016new}. Current optical platforms operate in this saturated regime. For example, the largest Fock-state implementation featured 20 photons in 60 modes \cite{wang2019boson}. In the limit of $m=n$, the fastest known exact classical algorithm requires a time of $O(n 1.69^n)$ on average, an improvement over the standard $O(n 2^n)$ scaling \cite{clifford2024faster}.

The second condition concerns circuit connectivity and depth. A planar optical network requires a depth of $O(m)$ to implement an arbitrary $m \times m$ unitary matrix \cite{clements2016optica}. In contrast, shallow and local networks of depth $O(\log m)$ admit efficient classical simulation for both standard boson sampling \cite{oh2022classical,balthazar2026feynman,novak2026laplace} and GBS \cite{qi2022efficient,yang2024speeding}. Such shallow architectures remain computationally hard for exact sampling even at constant depth \cite{brod2015complexity}, or for approximate sampling when the design permits geometric nonlocality \cite{aaronson2013the,go2024exploring,go2026computational}. Limited physical connectivity therefore introduces a concrete classical loophole. The Borealis processor employs three fiber loops connected in series. This configuration prevents the realization of arbitrary unitary matrices, rendering the device more vulnerable to approximate classical simulation than the fully connected Jiuzhang architecture \cite{oh2024classical}. Standard boson sampling in this restricted-loop architecture is likewise markedly easier to simulate classically \cite{novak2025boundaries}.

\subsection{Approximate simulations} \label{sec:app}

As quantum hardware scales beyond the reach of exact classical simulation, approximate classical algorithms provide the primary benchmark for defining the boundary of QCA. Rather than attempting the exact evaluation of \#P-hard sampling probabilities or tailoring heuristic outputs to pass specific verification tests, physics-driven approximate simulations directly model the noisy quantum dynamics of the device. This subsection reviews three major simulation frameworks distinguished by their underlying mathematical representations, truncation strategies, and regimes of applicability. First, in multiphoton interference truncation methods, higher-order quantum interference terms are neglected owing to partial photon distinguishability and system loss. Second, phase-space approximations employ extended quasiprobability distributions to capture residual nonclassicality before the state is projected back onto the physical subspace. Third, tensor-network algorithms exploit the limited entanglement entropy induced by photon loss and restricted circuit connectivity to approximate the output state using a truncated bond dimension. By exposing the specific vulnerabilities of noisy devices, these simulation frameworks establish rigorous benchmarks that guide future quantum hardware. Reaching an unambiguous regime of genuine QCA requires comprehensive architectural advancements: enhancing overall system efficiency, scaling the photon and mode numbers \cite{liu2026gaussian}, refining system calibration \cite{dellios2025validationpla, dellios2025validationqst}, and deploying robust error-mitigation techniques \cite{su2021error, yang2023post, singh2026coherently, swain2025noise}.

\begin{figure*}[!htb]
	\includegraphics[width=1.9\columnwidth]{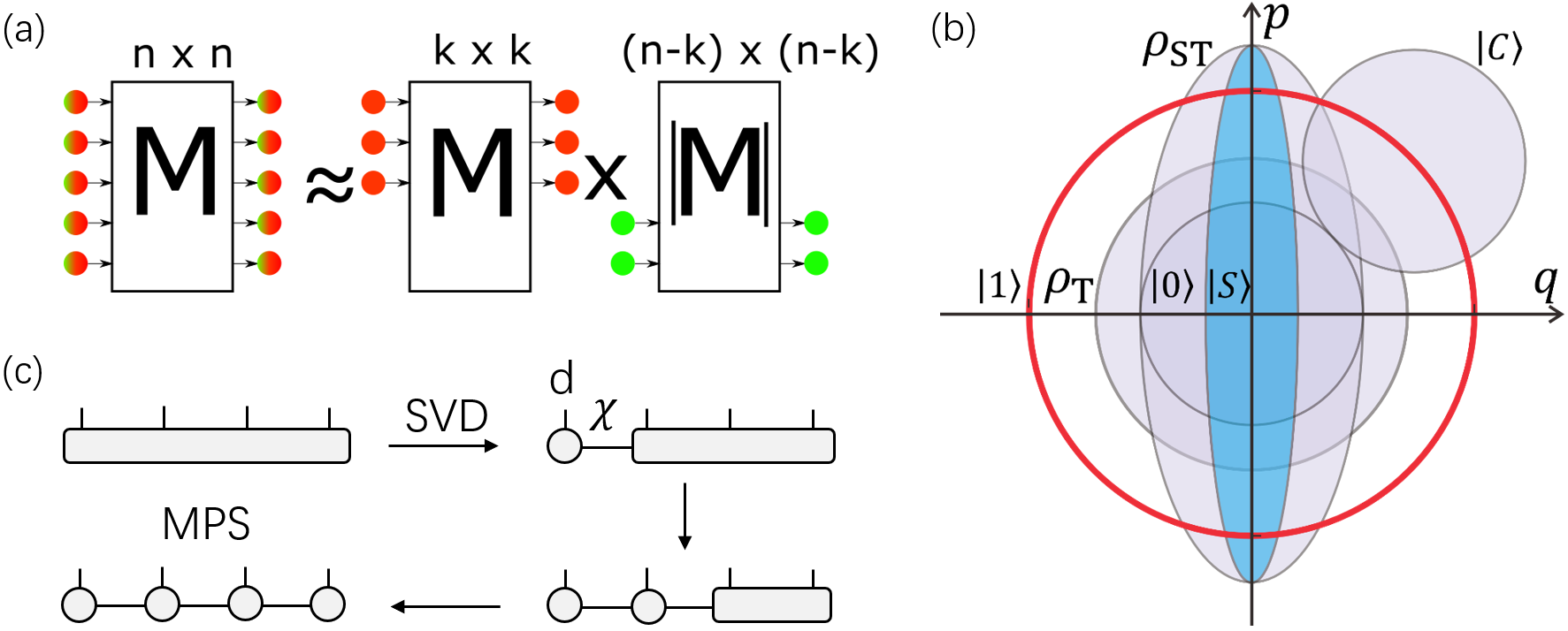}
	\caption{Classical simulations of boson sampling. (a) Multiphoton interference truncation. The interference of $n$ photons (left circuit) with partial distinguishability can be approximated as an interference of up to $k$ fully indistinguishable photons (middle circuit), and the classical mixing of $n-k$ fully distinguishable photons (right circuit). Adapted from \citealt{renema2018efficient}. (b) Phase-space approximation. Various states of light are shown in phase space: vacuum state $\left| 0 \right\rangle $, single-photon state $\left| 1 \right\rangle $, coherent state $\left| C \right\rangle $, thermal state $\rho_\mathrm{T} $, squeezed-vacuum state $\left| S \right\rangle $, and squashed state $\rho_\mathrm{ST} $. (c) Tensor network. A matrix product state (MPS) representation can be obtained by performing a series of singular value decompositions (SVDs) on an arbitrary quantum state (rectangle). The vertical straight lines represent the dimensions of each Hilbert subspace (circles) and the horizontal lines represent the SVD bond between adjacent subspaces.} \label{fig:simulation}
\end{figure*}

\subsubsection{Multiphoton interference truncation} \label{sec:truncation}

The theoretical framework of boson sampling relies on the perfect indistinguishability of input photons. In realistic experiments, however, minor spatiotemporal or spectral mismatches inevitably render the photons partially distinguishable \cite{rohde2015boson, shchesnovich2015partial}. This partial distinguishability is mathematically quantified by an overlap matrix $S$, where the element $S_{ij}$ represents the inner product between the wave functions of photons $i$ and $j$. Accounting for this partial distinguishability, the output probability of a specific collision-free event [Eq.~\ref{eq:pr_event}] can be restated as \cite{tichy2015sampling}
\begin{align} \label{eq:pr_dp}
	P=\sum_{\sigma\in \Sigma}\left(\prod_{j=1}^{n}S_{j\sigma_{j}}\right)\text{Per}(N*N_{\sigma,1}^*),
\end{align}
where the symbol $*$ denotes elementwise multiplication, $N^*$ denotes the elementwise complex conjugate of $N$, and $\Sigma$ represents the symmetric group of all permutations $\sigma$. The notation $N_{\sigma,1}$ indicates that the  columns of $N$ remain unpermuted, while its rows are permuted according to $\sigma$. The physical implications of Eq.~\ref{eq:pr_dp} are best understood through its limiting cases. For fully indistinguishable photons, $S$ becomes an all-1s matrix, and Eq.~\ref{eq:pr_dp} reduces to the squared modulus of the collision-free amplitude in Eq.~\ref{eq:pr_event}. Conversely, for fully distinguishable photons, $S$ reduces to the identity matrix, and the output probability collapses to $P_\text{d} = \text{Per}(|N|^2)$. Although the expression still involves a permanent, $|N|^2$ contains only non-negative entries. Its permanent can be approximated in fully polynomial randomized time using the scheme of \citet{jerrum2004polynomial}, which achieves any desired multiplicative accuracy with high probability. Intuitively, in the distinguishable regime, genuine multiphoton interference disappears entirely, reducing the system to a classically simulable random walk of independent particles.

In near-term devices, photons reside between these two extremes. Assuming a uniform partial distinguishability model $S_{ij}(x) = x + (1-x)\delta_{ij}$ (where $x$ is the mutual indistinguishability), the computational cost of evaluating Eq.~\ref{eq:pr_dp} can be reduced by truncating the series expansion. Because higher-order quantum interference is exponentially suppressed by partial distinguishability, the exact interference of $n$ photons can be efficiently approximated by considering interference events involving at most $k$ photons, as illustrated in Fig.~\ref{fig:simulation}(a). Grouping terms by the number of invariant elements in each permutation, Eq.~\ref{eq:pr_dp} can be expanded as a truncated series \cite{renema2018efficient},
\begin{align}
	P_k=\sum_{j=0}^{k}\sum_{\sigma^j}x^j\text{Per}(N*N_{\sigma,1}^*),
\end{align}
where $\sigma^j$ denotes the subset of permutations with exactly $n-j$ fixed elements. The zeroth-order term ($j = 0$) corresponds to fully distinguishable particles, the $j = 2$ term captures pairwise second-order interference, etc. \citet{renema2018efficient} estimated that if the mutual photon indistinguishability falls below 95\% for $n=50$, this low-order truncation method yields an efficient classical simulation algorithm capable of estimating $P$ to within a 10\% relative error. Numerical findings further indicate that this relative error saturates as the photon number $n$ grows, meaning that beyond a certain threshold, adding more partially distinguishable photons no longer exponentially scales the actual computational hardness of the experiment. Similar truncation analyses have also been extended to GBS architectures \cite{renema2020simulability}.

Furthermore, this truncation framework was later expanded to simultaneously incorporate the effects of photon loss. \citet{renema2019classical} estimated that, for perfectly indistinguishable photons, a stringent single-photon system efficiency of approximately 88\% is required to maintain QCA for a 50-photon experiment (assuming a simulation error of 10\%). While early truncation algorithms suffered from a prohibitive prefactor scaling as $O(n^{2k})$, subsequent advancements using state-expansion techniques removed this overhead \cite{moylett2020classically}. Armed with these highly optimized truncation algorithms, updated estimates suggest that achieving QCA would require scaling the system to between 50 and 90 photons while maintaining a single-photon efficiency of approximately 75\%. \citet{van2025efficient} extended the truncation-based classical simulation to the more realistic case of heterogeneous partial distinguishability, while \citet{go2025quantum} demonstrated that noisy boson sampling retains classical intractability even when a logarithmic fraction of photons are mutually distinguishable.

\subsubsection{Phase-space approximations}\label{sec:cs_app}

An intuitive physical approach to classical simulation involves the approximation of ideal quantum inputs using states with positive semidefinite phase-space representations. A prominent example is the weak coherent state. Generating coherent states requires less overhead than producing arrays of genuine quantum light sources. However, the classical nature of coherent states prevents the generation of multiphoton entanglement through passive linear optics. This simulability becomes evident for an input comprising multiple separable coherent states, $\ket{\psi}_\mathrm{in} = \bigotimes_{i=1}^n \ket{\alpha_i}$. Evolution through a linear-optical network $U$ yields another tensor product of separable coherent states, $\ket{\psi}_\mathrm{out} = \bigotimes_{i=1}^m \ket{\beta_i}$, where the amplitude vectors satisfy the classical matrix multiplication $\vec{\beta} = U \cdot \vec{\alpha}$. Because the output state remains unentangled and its amplitudes are tractable on classical computers, simulating the overall process reduces to sampling the local Poissonian photon-number distribution of each output mode. Theoretical exceptions exist under ideal lossless conditions combined with postselection. In such cases substituting one of the single photons with a weak coherent state effectively preserves computational complexity, assuming the protocol conditions on the exact $n$-photon subspace. In practical lossy devices, this substitution introduces errors because lost photons create ambiguity in the postselected state, undermining any complexity guarantees.

More complex classical states model the decoherence and thermalization induced by photon loss \cite{rahimi2015what, chakhmakhchyan2017quantum}. Standard thermal states introduce symmetric noise and fail to replicate the outputs of boson-sampling experiments. Refined classical proxies have emerged to mimic the squeezed-vacuum states utilized in GBS \cite{madsen2022quantum, cardin2024photon}, as illustrated in Fig.~\ref{fig:simulation}(b). A prominent example is the squashed state \cite{jahangiri2020point}, which is defined as a classical statistical mixture of coherent states. Squashed states preserve vacuum-level fluctuations in one quadrature but exhibit amplified classical excess noise in the orthogonal quadrature. Calibrating the mean photon number allows these states to achieve high fidelity with noisy experimental outputs \cite{qi2020regimes}. Applying this framework, \citet{martinez2023classical} demonstrated that squashed states provide an accurate classical explanation for the marginal distributions observed in the Jiuzhang 1.0 experiment. \citet{dellios2025validationpla} extended this approach by implementing a complete squashed-state sampler based on the diagonal Glauber-Sudarshan $P$ representation. This classical sampler generated spoofed binary patterns and grouped-count distributions for the 144-mode Jiuzhang 2.0 device equipped with threshold detectors. In certain regimes, such as at high pump powers, this squashed-state model produced samples that were statistically closer to the ideal theoretical GBS distribution than the actual experimental outputs, although it still deviated from the best-fit thermalized model that most accurately described the hardware.

Phase-space methods based on the positive-$P$ representation capture the residual quantum interference that eludes classical proxies. \citet{opanchuk2018simulating} introduced complex phase-space techniques for standard boson sampling. Subsequent works extended these tools to GBS and macroscopic quantum correlations in linear networks \cite{dellios2022simulating, drummond2022simulating}. Instead of assuming a classical mixture, this approach expands the quantum state into the positive-$P$ form \cite{drummond1980generalised}
\begin{align}
	\hat{\rho} = \iint P(\alpha,\beta) \frac{|\alpha\rangle\langle\beta^*|}{\langle \beta^*|\alpha \rangle} \, d^{2m}\alpha \, d^{2m}\beta,
\end{align}
where $P(\alpha,\beta)$ represents a probability distribution over an extended $4m$-dimensional non-Hermitian phase space defined by independent complex variables $\alpha$ and $\beta^*$. This representation incorporates experimental transmission losses and thermal decoherence. Generating samples for squeezed states relies on the relations \cite{drummond2022simulating}
\begin{align}
	&\alpha_j = \delta_{+,j} w_j + i \delta_{-,j} w_{j+m}, \\
	&\beta_j = \delta_{+,j} w_j - i \delta_{-,j} w_{j+m},
\end{align}
where $\delta_{\pm,j}$ denote mode-dependent Gaussian coefficients derived from the thermalized mean photon number and coherence and $w_j$ represent standard normal random variables. From these complex phase-space trajectories, statistical averaging yields physical observables tailored for threshold or PNR detectors.

Building on these foundations, \citet{dellios2025validationpla} and \citet{dellios2025validationqst} applied the positive-$P$ method to simulate and validate the Jiuzhang 2.0 and Borealis experiments. Both studies revealed substantial deviations from the lossy pure-squeezed-input target. A thermalized model described the experimental data with higher fidelity, suggesting that these demonstrations may achieve quantum advantage for a decoherent distribution. \citet{goodman2026gaussian} advanced the positive-$P$ framework into a scalable algorithm capable of generating full photon-count samples. This algorithm simulated the Jiuzhang 3.0 experiment in under half an hour on 50 standard CPU cores. Across verifiable benchmarks such as marginal and grouped-count distributions, the generated positive-$P$ samples aligned closer to the ideal ground truth than the experimental data. On these metrics, this approach matched or outperformed squashed-state and tensor-network methods.

\subsubsection{Tensor networks} \label{sec:tensor_network}

Tensor networks were originally developed to study quantum many-body physics \cite{ran2020tensor}, offering a rigorous mathematical framework and a graphical language to efficiently describe high-dimensional quantum states. At the core of tensor networks lies the concept of tensor contraction, which involves summing over the shared indices of connected tensors. By systematically reducing the computational overhead of these contractions, tensor networks provide a powerful alternative to brute-force state-vector computation. Consequently, they have recently found widespread application in simulating the outputs of NISQ processors \cite{xu2025herculean, berezutskii2025tensor}. For boson sampling in particular, a 1D tensor-network architecture known as matrix product states (MPSs) has attracted attention \cite{garcia2019simulating, huang2019simulating}.

The construction of an MPS fundamentally relies on the Schmidt decomposition, the quantum-mechanical analogue of the singular value decomposition (SVD) in linear algebra. For a pure quantum state $|\psi\rangle$ partitioned into subsystems A and B, the Schmidt decomposition is expressed as
\begin{align}
	|\psi\rangle = \sum_{\alpha=1}^{\chi_\text{A}} \lambda_{\alpha} |\psi_{\alpha}^{[\text{A}]}\rangle |\psi_{\alpha}^{[\text{B}]}\rangle,
\end{align}
where the Schmidt coefficients $\lambda_\alpha$ represent the probability amplitudes of the corresponding Schmidt vectors. Just as discarding small singular values enables efficient data compression classically, truncating small Schmidt coefficients allows for the efficient approximation of slightly entangled quantum states. The MPS representation of an arbitrary quantum many-body state is generated by applying these decompositions iteratively across the system, as illustrated in Fig.~\ref{fig:simulation}(c). Mathematically, the state can be written as \cite{vidal2003efficient}
\begin{align}
	|\psi\rangle=&\sum_{i_1,...,i_m=1}^{d}c_{i_1,...,i_m}\left|i_1,...,i_m\right\rangle,
\end{align}
with local Hilbert-space dimension $d$ and local tensors,
\begin{align}
	c_{i_1,...,i_m}=\sum_{\alpha_1,...,\alpha_{m-1}=1}^{\chi}\Gamma_{\alpha_1}^{[1]i_1}\lambda_{\alpha_1}^{[1]} \Gamma_{\alpha_1\alpha_2}^{[2]i_2}\lambda_{\alpha_2}^{[2]} \cdots \Gamma_{\alpha_{m-1}}^{[m]i_m}. \nonumber
\end{align}
Here $\chi$ is the bond dimension, which signifies the maximum Schmidt rank $\chi_\text{A}$ over all bipartitions of the chain. \citet{vidal2003efficient} demonstrated that updating the tensors $\Gamma$ and $\lambda$ following single- or two-qubit unitary operations requires a time complexity of $O(\chi^2)$ or $O(\chi^3)$, respectively. When one utilizes an MPS to simulate a pure-state quantum computation involving $n$ qubits and $\text{poly}(n)$ elementary gates, the required time and memory scale as $\text{poly}(n) \exp(E_\chi)$, where $E_\chi=\log_2\chi$ is an entanglement measure. Consequently, if $E_\chi$ grows at most logarithmically in $n$, the classical simulation can be executed with $\text{poly}(n)$ resources.

For a general linear photonic system with $m$ modes, an exponentially large bond dimension is typically required to characterize the highly entangled output state accurately. However, the decay of MPS singular values in boson sampling is superpolynomial, implying that a dimensional truncation scaling only as $\text{poly}(1/\varepsilon)$ is sufficient to bound the simulation error to $\varepsilon$ \cite{oh2021classical}. Furthermore, the computational complexity of the MPS can be reduced by resolving different photon-number sectors separately \cite{huang2019simulating}. Thus, MPS serves as an efficient simulation tool for boson-sampling instances characterized by either low entanglement entropy or substantial optical losses \cite{garcia2019simulating}.

Building on this, tensor networks have been adapted to simulate specific GBS experiments \cite{vincent2022jet, cilluffo2023simulating, liu2023simulating, vinther2025variational}. In particular, \citet{oh2024classical} demonstrated that a classical tensor-network algorithm can simulate the GBS experiments (Jiuzhang 1.0--3.0 and Borealis) using hundreds of GPUs in about 1 h. At the heart of this algorithm lies the decomposition of the covariance matrix $V$ of the lossy Gaussian output state into two distinct components: $V = V_\text{p} + W$. Here $V_\text{p}$ corresponds to an ideal, pure squeezed component and $W$ represents the Gaussian random displacement noise (i.e., classical additive thermal noise) induced by vacuum admixture from photon loss. Following this state decomposition, the total output probability distribution can be expressed as
\begin{align}
	p(s)=\int_{}^{}d^{2m}\beta p_W(\beta)p(s|\beta),
\end{align}
where $p_W(\beta)$ is the classical Gaussian probability distribution associated with the noise matrix $W$, $\beta$ denotes the corresponding random displacement vector, and $p(s|\beta)$ is the conditional probability obtained by applying local displacement operators $\hat{D}(\beta_k)$ to the MPS tensors. The final sampling is then executed by recursively applying the chain rule to decompose the joint probability $p(s|\beta)$. Because severe optical loss dilutes the effective squeezing in $V_\text{p}$, the quantum core of the state admits an efficient MPS representation with a modest bond dimension.

To quantify this physical intuition and explain why the MPS representation remains efficient despite large detected photon numbers, consider a single-mode squeezed-vacuum state subjected to a lossy channel with transmission efficiency $\eta$ \cite{oh2024classical}. The loss process mixes the input state with the vacuum, imposing a fundamental lower bound on the quadrature variance of the squeezed component: $\Delta^2 q \geq 1 - \eta$ (normalized to the vacuum variance). As a result, the effective squeezing parameter $s$ of the pure component $V_\text{p}$ saturates asymptotically at $s = -(1/2)\ln(1-\eta)$. The corresponding maximum number of effective pure photons is therefore bounded by
\begin{equation}
	\langle n \rangle_\text{pure} = \sinh^2(s) = \frac{\eta^2}{4(1-\eta)}.
\end{equation}
For example, the bound yields 0.0513 pure photons per mode for the largest Borealis experiment (M288), which detected an average of 147.65 photons with an overall transmission efficiency of $\eta = 0.362$. Across the entire 288-mode system, the total is thus limited to just 14.774 pure photons, which is consistent with the 10.687 effective photons estimated using semidefinite programming.

The application of this tensor-network method exposes a practical limitation in high-loss GBS experiments: photon loss thermalizes much of the output and thereby removes most of the hafnian-hard structure. The pure quantum component isolated by the tensor network stays small enough for efficient classical simulation. Evading this tensor-network attack therefore requires experiments that minimize system loss or scale the number of modes and photons to a regime in which the truncated pure component $V_\text{p}$ alone renders MPS approximations intractable.

\section{Near-term applications} \label{sec:near-term}

The computational hardness of boson sampling is not in itself a useful resource. While output probabilities are intractable to evaluate exactly classically, reconstructing the full distribution or accurately estimating the probability of a rare event still requires exponentially many samples, and the additive-error estimates that samples do provide can be matched classically \cite{gurvits2005complexity, aaronson2012generalizing}. The challenge for near-term applications is therefore to identify tasks that retain useful structure without requiring full distribution learning. Early attempts pursued coarse graining of the output space to bypass the bottleneck \cite{nikolopoulos2016decision}. Recent results showed that mode binning into a fixed number of bins renders the binned distribution efficiently classically computable \cite{seron2024efficient, bressanini2025binned}. The operationally relevant regime thus lies between these extremes, where computationally useful features are extracted from moderate ensembles of raw samples. From this perspective, near-term applications fall into two main categories. One includes analogue simulation of physical processes that are isomorphic to the sampling task, and heuristic applications to optimization and learning that do not come with strict complexity guarantees. The other application includes cryptographic primitives based on intrinsic quantum randomness, coarse-grained maps that are easy to evaluate yet difficult to invert, or high-dimensional multiphoton encoding. While other applications exist, such as multimode phase-measurement tasks \cite{guanzon2021multimode, valido2021gaussian}, they fall outside the primary scope of this review.

\subsection{Quantum simulation and algorithms}

Analogue simulation and hybrid heuristics are the two main algorithmic applications of boson sampling. In the former, the physical model of interest, such as molecular vibronic transitions \cite{huh2015boson}, dynamical localization \cite{kulkarni2025photonic}, quantum field dynamics \cite{d2026configurable}, or quantum-chaotic evolution \cite{zhan2026boson, bastidas2025equilibration, yu2024neumann}, is mapped onto the evolution implemented by the photonic hardware, enabling relevant observables to be recovered from the sampling statistics. In the latter practical computational tasks like machine learning, graph optimization, and Monte Carlo integration \cite{anguita2025experimentaldemo, andersen2025using, andersen2025estimating} are encoded into the device such that its samples serve as a subroutine within a classical algorithm. Such quantum heuristics target empirical speedups, often without end-to-end complexity guarantees \cite{babbush2021focus, hoefler2023disentangling}. Furthermore, these hardware-centric approaches have prompted the development of quantum-inspired algorithms, which offer stronger classical baselines and valuable insights into the prospects of NISQ applications \cite{bromley2020applications}.

\subsubsection{Molecular vibronic spectra} \label{sec:near-qc}

Ab initio calculations of molecular vibronic spectra are challenging owing to the exponential growth of the vibrational Hilbert space and the presence of mode mixing between electronic states. \citet{huh2015boson} proposed generating vibronic spectra using a GBS-like setup, noting that vibronic transformations map onto Gaussian unitary operations within the harmonic approximation. This correspondence has since prompted both proof-of-principle experimental demonstrations and the development of quantum-inspired classical algorithms.

\paragraph{Quantum simulation.}

Molecular vibronic spectra can be expressed as GBS output probabilities under the harmonic approximation for nuclear motion and the Condon approximation for electronic transitions. Within this framework the transformation of vibrational modes during an electronic transition is governed by the Doktorov transformation, which comprises mode displacement, squeezing, and Duschinsky rotation. The spectral profile can then be reconstructed by binning the Franck-Condon factors, which correspond to the transition probabilities between specific vibrational configurations.

Exploiting this mathematical isomorphism, \citet{huh2015boson} proposed to sample vibronic spectra by performing photon-number measurements on appropriate Gaussian states and compile histograms of the outcomes according to their associated vibronic energies. This approach has been analyzed and experimentally implemented across several physical platforms, including linear optics \cite{clements2018approximating, paesani2019generation, arrazola2021quantum, zhu2024large}, trapped ions \cite{shen2018quantum}, and microwave circuits \cite{wang2020efficient}. Subsequent works have extended this simulation framework to finite-temperature vibronic spectra \cite{huh2017vibronic}, effects beyond the Condon approximation \cite{jnane2021analog, wang2022hybrid}, and broader applications such as single-molecule electron transport \cite{jahangiri2021quantum}.

\paragraph{Quantum-inspired algorithms.}

Simulating a vibronic spectrum is equivalent to estimating the marginal probability distribution of the total vibronic energy, which is a weighted sum over all possible multimode photon-number configurations. \citet{aaronson2020chinese} argued that such coarse-grained distributions often admit efficient classical approximation. \citet{oh2024quantumnp} recently formalized an additive-error complexity framework for this problem. They showed that molecular-vibronic-like spectra constructed from Fock-state boson sampling permit efficient simulation by approximating the relevant Fourier components using a generalized Gurvits algorithm. Furthermore, actual molecular vibronic spectra at zero temperature, which originate from the vibrational ground state, can be computed exactly via the positive-P representation, as their required Fourier components involve only Gaussian states and operations. \citet{lim2026classical} subsequently extended these classical methods to arbitrary product input states, including initial conditions corresponding to transitions from specific excited vibronic states.

While these classical algorithms provide efficient approximations for spectra originating from ground, thermal, and specific excited states within the harmonic approximation, physical extensions incorporating anharmonicity introduce non-Gaussian dynamics that complicate classical simulation. Addressing such demanding regimes with quantum devices requires effective photon-photon interactions---realized either through deterministic nonlinear gates or probabilistic postselection---which are more challenging to scale up than standard linear-optical operations \cite{sparrow2018simulating, nielsen2025programmable}. An open challenge is to determine the interaction strengths and hardware resources needed for quantum simulators to outperform classical algorithms in molecular spectroscopy.

\subsubsection{Machine learning}

Advances in specialized hardware, particularly GPUs, have driven substantial progress in classical machine learning \cite{lecun2015deep}, sparking growing interest in quantum machine learning \cite{biamonte2017quantum}. However, meaningful comparisons between quantum and classical approaches are often impeded by the assumptions underlying quantum algorithms \cite{aaronson2015read}, and modern classical dequantization techniques have challenged the claimed exponential advantages of quantum methods in specific cases \cite{tang2022dequantizing}. Despite these classical advances, provable quantum learning advantages persist for characterizing native physical processes. In particular, quantum entanglement yields an exponential reduction in sample complexity when learning bosonic random displacement channels, outperforming entanglement-free strategies by orders of magnitude \cite{oh2024entanglement, liu2025quantum}.

\paragraph{Quantum-classical hybrid algorithms.}

Quantum algorithms promise theoretical speedups for data-intensive tasks such as solving linear systems \cite{harrow2009quantum} or clustering \cite{lloyd2013quantumalgorithms}. While early optical experiments demonstrated these concepts at small scales \cite{cai2013experimental, barz2014two, cai2015entanglement}, scaling these implementations to practical regimes requires fault-tolerant hardware and quantum random access memory, both of which remain unavailable. Consequently, for near-term applications, the field has shifted focus toward quantum-classical hybrid architectures \cite{bharti2022noisy}. In this paradigm, classical optimizers manage the training loop while quantum hardware evaluates complex functions, such as computation of feature-map inner products in quantum kernel methods \cite{liu2021rigorous, huang2021power} or measurements of parametrized circuit outputs in variational quantum algorithms \cite{cerezo2021variational, tilly2022variational}. Both methods have been implemented in small-scale photonic experiments \cite{peruzzo2014variational, bartkiewicz2020experimental, anai2024continuous, maring2024versatile, yin2025experimental}. At intermediate scales boson-sampling networks offer a physical substrate for these hybrid learning strategies.

Building upon initial theoretical proposals to encode inputs as circuit parameters \cite{schuld2019quantum,schuld2020measuring}, \citet{sharifian2026hybrid} developed a framework in which a classical neural network compresses raw data into tunable phase-shifter settings. This approach generates optimized quantum kernels that enhance classical support-vector-machine classification. To expand the expressivity of these quantum feature spaces, adaptive models in linear optics exploit measurement-conditioned operations or postselection to shape the underlying kernels \cite{chabaud2021quantum, chabaud2024phase, hoch2025quantum, rodari2026beyond}. Alternatively, recent studies have reinterpreted random optical interferometers as fixed quantum reservoirs. For example, \citet{sakurai2025quantum} employed standard boson sampling to project image data onto photon-count feature spaces, and \citet{cimini2026large} used GBS to explore classification tasks without explicit analytical kernels. A large-scale implementation by \citet{gong2026enhancing} realized an extreme learning machine on the Jiuzhang 4.0 processor, achieving up to ${\sim}96\%$ accuracy on image recognition tasks and outperforming both classical linear-kernel methods and prior photonic experiments.

In contrast to fixed-circuit approaches, variational quantum algorithms employ parametrized boson-sampling networks in which the optical interferometer is optimized. These algorithms function as quantum circuit Born machines for generative modeling or variational quantum eigensolvers for optimization and quantum chemistry. Standard training paradigms evaluate gradients and update parameters on classical computers using analytic formulas \cite{banchi2020training, shi2023quantum, kolarovszki2026generative} or approximate methods \cite{gottlieb2026efficient}. Recent strategies perform gradient evaluation and model training on photonic processors to reduce classical computational overhead and incorporate real-world hardware noise. Hardware-native gradient computation via the photonic parameter-shift rule \cite{pappalardo2025photonic} and error-mitigation techniques \cite{salavrakos2025error} make on-chip training viable under practical photon loss. Small-scale programmable photonic circuits have implemented GBS-based learning models, albeit with offline classical training \cite{zhu2025gbs}. Beyond generative modeling, parametrized boson samplers offer versatile platforms for broader variational tasks, with proposed applications in binary optimization \cite{cazalis2024gaussian} and electronic structure calculations \cite{shang2025boson}. Scaling these techniques to regimes that provide definitive quantum speedups remains an open challenge.

\paragraph{Quantum-inspired algorithms.}

Quantum-inspired classical algorithms in machine learning attracted attention following the dequantization of quantum recommendation systems \cite{tang2019quantum}. She demonstrated that classical sampling techniques can solve certain low-rank linear algebra problems exponentially faster than prior classical baselines, prompting a series of dequantization results \cite{huynh2023quantum}. For data-driven quantum machine learning, achieving exponential speedup is widely believed to require high-rank classical datasets or native quantum data. These quantum-inspired techniques enhance classical computational frameworks and delineate the rigorous boundaries of genuine quantum advantage \cite{schuld2022quantum, cerezo2022challenges}.

While these theoretical advances focus on gate-based protocols, the mathematical frameworks of linear optics have likewise inspired novel classical algorithms. Within generative modeling, the probability distributions governing GBS outputs led to the formulation of hafnian point processes, which include permanental point processes as special cases \cite{jahangiri2020point}. Unlike standard determinantal point processes that favor dispersed samples mirroring fermionic statistics, permanental and hafnian point processes produce clustered points driven by bosonic bunching. This clustering behavior provides effective initial seeds for classical unsupervised clustering algorithms. For positive-semidefinite kernel matrices corresponding to thermal-state inputs \cite{rahimi2015what}, the classical algorithm for the permanental point process operates with a polynomial-time complexity of $O(m^2)$, where $m$ represents the dimension of the kernel matrix \cite{jahangiri2020point}.

Further delineating the classical-quantum boundary for adaptive linear optics \cite{chabaud2021quantum}, \citet{oh2026classical} developed polynomial-time classical algorithms for the quantum mean-value problem, a core subroutine underpinning variational quantum algorithms and kernel-based machine-learning applications. Their mathematical framework remains tractable even given abundant non-Gaussian resources in the input states, provided that the number of adaptive measurements remains small. This tractability contrasts with the standard sampling task, where non-Gaussian components alone induce computational hardness. This distinction clarifies the precise conditions required to achieve practical quantum advantage in linear-optical systems.

\subsubsection{Graph optimization}

GBS has emerged as a heuristic tool for graph-theoretic optimization owing to its connection to the hafnian, which counts perfect matchings in an associated graph. A prominent application is the densest $k$-subgraph problem, an NP-hard task that seeks, among all $k$-vertex subgraphs, the one with maximum edge density \cite{feige2001dense}. \citet{arrazola2018using} suggested that GBS biases sampling toward dense subgraphs, thereby enhancing classical heuristic algorithms. This idea led to both experimental demonstrations and the development of quantum-inspired classical algorithms.

\paragraph{Quantum heuristic algorithms.}

The so-called Max-Haf problem involves identifying a submatrix $A_S$ of fixed size $k$ from a symmetric matrix $A\in \mathbb{C}^{n\times n}$ to maximize the absolute value of the hafnian of $A_S$. This problem is NP hard in the worst case, as the maximum clique problem reduces to it when $A$ is interpreted as the adjacency matrix of an undirected graph \cite{arrazola2018quantum}. To obtain heuristic solutions via GBS, one can embed the adjacency matrix into the sampling matrix as $\mathcal{A}=c(A\oplus A^*)$, where $c$ is a scaling factor \cite{bradler2018gaussian}. Because the GBS output probability distribution is governed by hafnians, the underlying physical process inherently biases sampling toward submatrices with larger hafnians. For a (0,1) adjacency matrix, the hafnian counts the number of perfect matchings, a metric that correlates with edge density \cite{arrazola2018using, aaghabali2015upper}. The strategy has been extended to related practical tasks such as the identification of maximum weighted cliques for molecular docking \cite{banchi2020molecular} and the acceleration of graph clustering through the extraction of high-density subgraphs \cite{bonaldi2024boost}. These applications illustrate the versatility of GBS-based encodings for graph problems.

These proposals have been tested on systems of increasing scale. \citet{zhong2019experimental} demonstrated that a GBS-assisted random search outperforms baseline methods (simulated thermal sampling and uniform sampling) for small Max-Haf instances with $k\leqslant 6$. \citet{sempere2022experimentally} then employed a 20-mode time-bin architecture to study the densest $k$-subgraph instances with $n=10$ and $k=3$ or $4$. Recent demonstrations have highlighted further scaling. \citet{yu2023universal} reported a twofold increase in success rate for finding maximum-weight cliques in a 32-node graph, and \citet{deng2023solving} observed heuristic improvements for Max-Haf instances with $k\leqslant 28$ on a 144-mode GBS platform.

\paragraph{Quantum-inspired algorithms.}

In standard graph-based GBS applications, the adjacency matrices used for encoding are non-negative. This restriction reflects the structure of classical unsigned graphs and suppresses destructive interference in the hafnian. Computational problems involving only non-negative entries are generally easier to approximate than those involving negative or complex entries \cite{jerrum2004polynomial}. Leveraging this non-negative feature, \citet{oh2024quantumprxq} proposed a classical algorithm that embeds the adjacency matrix in a two-photon, boson-sampling-inspired framework. This method achieves performance competitive with GBS on tasks such as finding the densest $k$ subgraph and the maximum weighted clique. In affirmation \citet{solomons2023effect} showed that the GBS enhancement is so robust to photon loss and spectral impurity that it persists in regimes where the underlying GBS becomes efficiently classically simulable.

Advances in Markov chain Monte Carlo (MCMC) algorithms reinforce the efficacy of classical simulation for these problems. \citet{zhang2025efficient} demonstrated that MCMC algorithms based on Glauber dynamics outperform baseline methods by up to an order of magnitude for the Max-Haf and densest $k$ subgraph problems on unweighted graphs. \citet{anand2026simulating} extended these capabilities to weighted graphs by employing the Jerrum-Sinclair Markov chain to sample from an auxiliary construction: the Cartesian product of the target graph $G$ and the complete graph $K_2$. Nevertheless, these classical algorithms depend on non-negative encodings. They do not extend to nonstandard schemes such as signed adjacency matrices or engineered peaked sampling distributions \cite{aaronson2024verifiable}, thus preserving a theoretical pathway for potential quantum advantage.

\subsection{Quantum cryptography}

Modern cryptography relies predominantly on computational security, in which security is reduced to the presumed hardness of specific mathematical problems. In contrast, standard quantum cryptographic primitives such as quantum key distribution (QKD) can provide information-theoretic security grounded in physical principles rather than unproven complexity assumptions \cite{bennett1984quantum}. Sampling-based proposals occupy a different position in this landscape. Rather than inheriting the unconditional guarantees of QKD, they typically exploit the apparent classical intractability of nonclassical output distributions to realize tasks such as randomness generation, one-way mappings, and encryptionlike primitives.

\subsubsection{Random-number generation}

For cryptographic use, the relevant requirement is not that the raw output be exactly independent and uniform bit by bit, but instead that it contain sufficient entropy against an adversary holding possible side information such that a randomness extractor can distill an output string that is close to uniform. Classical methods ranging from macroscopic coin tossing to hardware noise sources can provide practical entropy, but their security generally relies on device modeling and trust assumptions \cite{diaconi2007dynamical, bartovs2025fair}. Pseudorandom-number generators, while efficient, are entirely deterministic once their internal state or seed is known and therefore do not by themselves provide fresh physical entropy \cite{herrero2017quantum}.

Quantum random-number generation (QRNG) instead derives entropy from irreducibly probabilistic quantum measurement outcomes, for example, by splitting weak optical fields on a beam splitter and detecting single photons \cite{jennewein2000fast}. In trusted-device settings, the unpredictability originates from the Born rule rather than from ignorance alone. Boson sampling can extend this idea since each experimental shot yields an outcome from a large output space generated by multiphoton interference. Such systems in principle provide substantial raw entropy per shot, but this does not automatically translate into cryptographically usable random numbers. The native boson-sampling distribution is highly nonuniform, and the net output rate is constrained by losses, detector imperfections, collision events, and extraction overhead. Accordingly, postprocessing is essential. For example, \citet{shi2024unbiased} applied a von Neumann--type correction to extract unbiased bits from click patterns and reported outputs that passed standard statistical test suites such as National Institute of Standards and Technology Special Publication 800-22. They are useful statistical benchmarks, but they should not be confused with a security proof.

A stronger goal is certified randomness, where one proves that the generated bits are unpredictable even in the presence of imperfect or partially untrusted devices \cite{acin2016certified, herrero2017quantum}. The strongest known certification framework is device-independent QRNG, which infers randomness from loophole-free Bell-inequality violations and therefore minimizes assumptions about the internal functioning of the device \cite{bierhorst2018experimentally, liu2018device}. This approach offers strong guarantees, but at the price of stringent experimental requirements and lower generation rates \cite{liu2021device, li2021experimental}. An alternative line of work replaces these strong physical guarantees with weaker but potentially more scalable complexity-theoretic ones. In particular, \citet{aaronson2023certified} proposed a protocol based on random-circuit sampling and cross-entropy-style verification \cite{aaronson2017complexity}, in which unpredictability is argued under the assumption that efficient classical simulation remains infeasible. Recent experiments have demonstrated this computationally certified randomness on a 56-qubit trapped-ion processor \cite{liu2025certified}, stimulating broader discussions on the cryptographic applications of sampling-based computational hardness \cite{amer2025applications}. However, these protocols' scalability is limited by the cost of verification, which can itself become classically prohibitive. Extending these computationally certified randomness protocols to boson-sampling architectures remains an open problem.

\subsubsection{One-way functions}

A cryptographic hash function is a one-way mathematical construct that maps an arbitrary-length input bit string to a pseudorandom, fixed-length output. It is efficient to evaluate but infeasible to invert or to find collisions for, a computational asymmetry that forms the foundation of cryptographic applications such as blockchain consensus. While advanced classical hash functions are considered secure against known quantum attacks \cite{bernstein2017post}, quantum hash functions are proposed to offer supplementary security and allow for integration into quantum networks. The quantum variants can be constructed using interacting systems such as two-particle quantum walks \cite{li2013discrete}. Boson sampling has also been proposed to derive a one-way map from coarse-grained boson-sampling data \cite{nikolopoulos2019cryptographic}, building on earlier work that formulated decision and function problems from boson-sampling outputs \cite{nikolopoulos2016decision}. 

The proposal assumes that the number of state bins scales polynomially with the system size while preserving the underlying multiphoton interference. State binning partitions the superpolynomial output configuration space into a polynomial number of bins without introducing an obviously exploitable structure. No efficient classical algorithm is yet known for this process, in contrast to mode binning into a constant number of bins, which admits efficient classical computation. Under this assumption forward computation via physical photonic sampling remains efficient, whereas mathematical inversion is argued to be intractable. Accordingly, the security rationale of boson-sampling-based one-way functions remains largely conjectural. This conceptual framework has been extended to the dense regime of boson sampling \cite{shi2022quantum}. The proof-of-principle photonic implementation reported by \citet{wang2023experimental} is significant, as it shows that the workflow can be realized on existing hardware, but it does not yet establish cryptographic practicality. A similar framework was proposed for quantum proof-of-work protocols, where miners commit raw samples before random-beacon binning strategies enable classical validation and reward distribution \cite{singh2025proof}.

\subsubsection{Quantum encryption}

To ensure information-theoretic security in classical cryptography, the one-time pad protocol requires a random, single-use encryption key that is at least as long as the plaintext \cite{shannon1949communication}. In contrast, quantum data locking (QDL) bypasses this classical key-length requirement by encoding information into nonorthogonal quantum states, allowing a comparatively short classical key to select the correct measurement basis or decoding unitary \cite{divincenzo2004locking}. Without the key, an eavesdropper's accessible information is bounded by quantum uncertainty, resulting in randomized measurement outcomes. Physical implementations for transmitting encrypted information via QDL are called quantum enigma machines \cite{lloyd2013quantumenigma, guha2014quantum}, which have been demonstrated in proof-of-principle experiments using single-photon states \cite{liu2016experimental, lum2016quantum}.

Strong QDL protocols require coherent control over a large Hilbert-space dimension \cite{pirandola2020advances}. To achieve higher information density, \citet{huang2021photonic} proposed an architecture employing multiphoton, multimode interference. In this regime the relevant Hilbert-space dimension scales faster than that of qubit systems. Similar high-dimensional techniques have been explored in arbitrated quantum signature schemes \cite{feng2020arbitrated}. These protocols leverage the same hardware and physics as boson sampling, yet their security rests on information-theoretic bounds arising from the large Hilbert space and unitary scrambling rather than the hardness of computing permanents. This distinction may offer cryptographic utility even on devices that are insufficient for demonstrating QCA. Nevertheless, the fragility of multiphoton states restricts the rate and distance of secure communication, though fault-tolerance techniques may eventually offer a pathway to mitigate this vulnerability \cite{huang2021fault}.

\section{Toward fault-tolerant quantum computing} \label{sec:toward}

Boson sampling is a nonuniversal but feasible computing model for demonstrating QCA. In contrast, large-scale universal quantum computation requires fault-tolerant protocols \cite{shor1995scheme,shor1996fault,gottesman1998theory}, which achieve arbitrary error suppression provided that physical error rates fall below thresholds without incurring prohibitive resource overhead \cite{aharonov1997fault,knill1998resilient,aliferis2006quantum}. Given the stringent demands of FTQC, quantum error mitigation offers an intermediate strategy \cite{cai2023quantum} to suppress noise. For example, boson-sampling fidelity can be improved by techniques such as postselection and unitary averaging \cite{su2021error,yang2023post,singh2026coherently,swain2025noise}. However, their sample overhead grows exponentially with circuit size, precluding scalability in the asymptotic limit \cite{takagi2022fundamental,quek2024exponentially}. The transition from sampling tasks to universal quantum computation necessitates efficient QEC codes.

Surface codes \cite{bravyi1998quantum,dennis2002topological,kitaev2003fault} remain prominent owing to their high fault-tolerance thresholds, geometric simplicity, and compatibility with 2D nearest-neighbor interactions \cite{fowler2012surface}. Superconducting platforms have demonstrated logical memories with exponential error suppression as code distance increases to 7 \cite{google2025quantum,he2025experimental}. For optical FTQC, measurement-based quantum computation on 3D cluster states \cite{raussendorf2006fault,raussendorf2007topological,herrera2010photonic} provides a foundational framework, and eight-photon experiments have demonstrated topological error-correction primitives \cite{yao2012experimental}. Fusion-based quantum computation \cite{bartolucci2023fusion} extends this measurement-based approach by achieving fault tolerance through networks of fusion measurements on constant-size resource states. Quantum low-density parity-check (qLDPC) codes can achieve high encoding rates at the cost of introducing nonlocal connectivity \cite{breuckmann2021quantum,bravyi2024high}. Recent proposals map photonic architectures to qLDPC codes via quantum emitters and optical routing \cite{chen2026fusion}, although photon loss remains a key challenge. Furthermore, the continuous-variable nature of optical fields allows for the implementation of bosonic codes, which encode logical information in the large Hilbert space of one or more harmonic oscillators. Approximate GKP states can be heralded on a signal mode by PNR measurements on auxiliary modes of a GBS-like circuit \cite{tzitrin2020progress, bourassa2021blueprint}. The remainder of this section reviews recent progress across discrete-variable (DV) codes, bosonic codes, and hybrid approaches in optical systems. For general discussions see the comprehensive reviews by \citet{terhal2015quantum,terhal2020towards,gottesman2022opportunities,girvin2023introduction}.

\subsection{Discrete-variable systems}
\label{DV}

Photons interact weakly with their environment and can be individually manipulated, making them promising candidates for qubits. The Knill-Laflamme-Milburn scheme \cite{knill2001scheme} established that universal quantum computation is possible using only linear optics, single-photon sources, and PNR detectors, though with prohibitive resource overhead in practice. The measurement-based model \cite{raussendorf2001one} and its optical adaptations \cite{nielsen2004optical,browne2005resource} laid a more practical foundation for optical quantum computing. This approach employs offline techniques such as heralding and multiplexing to prepare cluster states \cite{forbes2025heralded, cao2024photonic, chen2024heralded}. Few-photon graph and cluster states have been demonstrated across various optical platforms \cite{walther2005experimental, lu2007experimental, istrati2020sequential, li2020multiphoton, adcock2019programmable, vigliar2021error, bao2023very}. However, the standard fusion operation in linear optics succeeds with only 50\% probability \cite{browne2005resource}, constrained by the fundamental bound on Bell-state discrimination \cite{calsamiglia2001maximum}. This bound can be circumvented with additional resources: hyperentangled photons \cite{kwiat1998embedded, walborn2003hyperentanglement}, ancillary Bell pairs \cite{grice2011arbitrarily}, redundant encoding \cite{lee2015nearly}, or unentangled single-photon ancillae \cite{ewert20143, bayerbach2023bell, guo2026boosted}.

Photon loss is the primary limiting factor for optical FTQC. With full dynamic adaptivity and no other noise sources, the photon-loss tolerance asymptotically approaches 50\% \cite{varnava2006loss, stace2009thresholds}. Loss-tolerant treelike cluster states allow for efficient linear-optical quantum computing provided that the product of source and detector efficiencies exceeds 2/3 \cite{varnava2008good}. Snowflake clusters combine tree and star geometries to reduce the entangling success-rate threshold \cite{li2010fault,fujii2010fault,matsuzaki2010probabilistic}, yet they require high-efficiency optical switches and substantial resource overhead \cite{li2015resource}. Ballistic percolation architectures circumvent dynamic adaptivity requirements by relying on the formation of a spanning cluster \cite{kieling2007percolation}. For architectures based on three-photon Greenberger-Horne-Zeilinger (GHZ) resource states, the critical fusion-success threshold ranges from 59.0\% to 74.6\%, depending on the chosen lattice geometry \cite{gimeno2015three, pant2019percolation}. The fusion-based quantum computing (FBQC) architecture reduces resource overhead by localizing computation and syndrome extraction. By employing six-ring fusion networks, a $(2,2)$ Shor encoding, and boosted fusions with a 25\% failure probability, this architecture achieves a 2.7\% per-photon loss threshold \cite{bartolucci2023fusion}. The performance can be further improved through hardware and compilation methods \cite{bombin2021interleaving, litinski2022active} and via new fusion networks and fusion-bias techniques \cite{bombin2023increasing, bombin2023fault, sahay2023tailoring, litinski2025blocklet}. High photon-loss thresholds can also be achieved with static or only locally adaptive optics by employing GHZ measurements \cite{omkar2022all, pankovich2024high} or encoded-fusion networks \cite{bell2023optimizing, song2024encoded}. A detailed comparison of these schemes was given by \citet{bartolucci2025comparison}.

To reduce the resource overhead in probabilistic linear optics, \citet{schon2005sequential} and \citet{lindner2009proposal} proposed the deterministic generation of optical-linear cluster states from a single quantum emitter. These protocols have been implemented using quantum dots \cite{schwartz2016deterministic, cogan2023deterministic, su2024continuous, coste2023high, huet2025deterministic}, cold atoms \cite{thomas2022efficient, yang2022sequential, thomas2024fusion}, and superconducting microwave circuits \cite{besse2020realizing}. High-dimensional photonic cluster states can be prepared through fusion \cite{paesani2023high, wein2025minimizing, thomas2024fusion, meng2025temporal}, time-delayed feedback loops \cite{pichler2017universal, ferreira2024deterministic}, or coupled quantum emitters \cite{economou2010optically, gimeno2019deterministic, russo2019generation, o2025deterministic}. Alternatively, integrating quantum memories with linear-optical circuits allows for the generation of loss-tolerant treelike and 2D cluster states \cite{duan2005efficient, bodiya2006scalable} with polynomial overhead scaling, as shown in a proof-of-principle experiment \cite{zhang2022quantum}. Tailoring FBQC to quantum emitters yields a photon-loss threshold of 8\% while maintaining a low optical depth \cite{chan2025tailoring,chan2026practical}. Furthermore, fusion-based qLDPC implementations with quantum emitters reach a photon-loss threshold of $\sim$3\% while providing a high encoding rate \cite{chen2026fusion}.

The development of DV optical FTQC proceeds along three main technological paradigms. The probabilistic linear-optical route utilizes mature semiconductor nanofabrication techniques and aims to achieve fault tolerance through multiplexing and chip-to-chip networking. This method remains limited by photon loss and incurs substantial hardware overhead to compensate for probabilistic photon generation and fusion failures. In contrast, incorporating deterministic quantum emitters mitigates the need for multiplexing in resource state generation. While this improves loss tolerance and reduces optical depth, it introduces stringent requirements on high-efficiency photon extraction and photon indistinguishability across different emitters. A third paradigm to realize photon-photon gates utilizes strong on-chip single-photon nonlinearities, for example, in high-$Q$ microcavities \cite{heuck2020controlled} and quantum-dot waveguides \cite{nielsen2025programmable}, thereby avoiding both multiplexing and repeated emitter operations. Nonlinear architectures promise high loss tolerance \cite{ostmann2026nonlinear}, although scaling to fault-tolerant levels remains a significant challenge.

\subsection{Continuous-variable systems}
\label{CV}

Optical quantum computing on CV systems encodes information into the continuous quadratures (for example, position $\hat{x}$ and momentum $\hat{p}$) of electromagnetic fields. These systems can implement both circuit-based \cite{lloyd1999quantum} and measurement-based computation \cite{menicucci2006universal}. Like its DV counterpart, the measurement-based paradigm aligns well with optical platforms, where Gaussian cluster states are deterministically generated using squeezed-vacuum states and linear interferometry \cite{zhang2006continuous}. While few-mode clusters have been generated in bulk optics \cite{su2007experimental, yukawa2008experimental, su2012experimental}, scalable architectures have shifted toward time-domain multiplexing and on-chip integration \cite{fukui2022building}. Interfering with continuous trains of squeezed pulses through optical delay lines \cite{menicucci2011temporal} yields 1D cluster states entangling up to $10^6$ temporal modes \cite{yokoyama2013ultra, yoshikawa2016invited}. A subsequent delay line can extend these linear structures into 2D lattices that provide the topology required for universal measurement-based quantum computing \cite{larsen2019deterministic, asavanant2019generation}. Incorporating further delay lines or additional degrees of freedom, such as frequency modes \cite{roh2025generation}, allows for high-dimensional topologies and fault-tolerant architectures \cite{larsen2021fault}.

Within these cluster states, deterministic Gaussian operations are executed via homodyne detection \cite{menicucci2006universal}, a concept validated in recent time-domain architectures \cite{yonezu2023time, larsen2021deterministic}. However, this approach faces two fundamental limitations. First, Gaussian operations on Gaussian states are efficiently simulable on a classical computer \cite{bartlett2002efficient}, so universal quantum computation requires at least one non-Gaussian resource. Second, the finite squeezing inherent in physical states introduces unavoidable noise, which accumulates and limits the allowable computational depth \cite{niset2009no, ohliger2010limitations}. Overcoming these constraints requires a fundamental structural shift: rather than computing directly with raw CVs, discrete logical qubits need to be encoded within the large Hilbert space of bosonic modes \cite{braunstein2005quantum, weedbrook2012gaussian}. This strategy forms the foundation for advanced bosonic codes, as detailed in Secs.~\ref{sec:gkp} and \ref{sec:cat}.

\subsubsection{Gottesman-Kitaev-Preskill codes} \label{sec:gkp}

GKP qubits, stabilized by displacement operators \cite{gottesman2001encoding}, can be written in the position quadrature as
\begin{align}
	&\vert 0 \rangle_\mathrm{GKP} \propto {\sum}_{j=-\infty}^{+\infty}\vert 2j \sqrt{\pi} \rangle,\\
	&\vert 1 \rangle_\mathrm{GKP} \propto {\sum}_{j=-\infty}^{+\infty}\vert (2j+1) \sqrt{\pi} \rangle.
\end{align}
This encoding imposes a periodic lattice structure in phase space, enabling stabilizer measurements that detect continuous displacement errors \cite{grimsmo2021quantum}. Given GKP-encoded Pauli eigenstates, all Clifford operations and error-correction protocols can be implemented using Gaussian operations \cite{baragiola2019all}. Furthermore, the continuous nature of the GKP stabilizers provides analogue syndrome information regarding shift errors \cite{fukui2017analog}. Small shifts can be corrected at the physical level, while larger shifts are flagged to an outer topological code, rendering the encoding robust against photon-loss-induced displacements \cite{albert2018performance}. Detailed comparisons of GKP codes with other bosonic codes were given by \citet{brady2024advances} and \citet{fukui2022building}.

Fault-tolerant architectures based on GKP qubits have been proposed across multiple physical platforms through measurement-based \cite{menicucci2014fault, fukui2018high} and circuit-based schemes \cite{noh2020fault, vuillot2019quantum}. In the optical domain, fault tolerance can be achieved via 3D GKP-cluster states protected by an outer code. Time-domain multiplexing can generate these 3D structures \cite{larsen2021fault}, whereas integrated optical circuits minimize propagation loss by bypassing long delay lines \cite{bourassa2021blueprint, tzitrin2021fault}. The required finite-squeezing threshold can be reduced by concatenating GKP qubits with surface codes and exploiting the analogue syndrome information. In measurement-based optical schemes, postselection has lowered this threshold to 8.1 dB \cite{fukui2023high}, although at the expense of additional resource overhead. Alternative outer codes, such as Steane's seven-qubit code, can achieve a squeezing threshold of 7.8 dB \cite{yamasaki2020polylog} while maintaining polylogarithmic space-time overhead. A recent linear-optical architecture incorporates arbitrary outer codes, including high-rate qLDPC families, in GKP qubits and yields fault-tolerance thresholds of about 10.6--10.9 dB \cite{walshe2025linear}. In circuit-based approaches, the surface-GKP concatenation can achieve a threshold of 9.9 dB \cite{noh2022low}. At 12 dB squeezing, a distance-7 outer surface code yields logical error rates below $10^{-7}$. This configuration requires 291 bosonic modes and 97 auxiliary qubits, compared with \num{1457} bare qubits in a standard surface code at equivalent gate error rates. 

Despite these architectural advantages, GKP states are intrinsically non-Gaussian, which complicates their preparation. Unlike trapped-ion \cite{fluhmann2019encoding,de2022error} and superconducting systems \cite{campagne2020quantum, sivak2023real,brock2025quantum}, which feature deterministic nonlinearities, linear-optical platforms rely on non-Gaussian measurements or input states to generate GKP states. In particular, \citet{konno2024logical} generated approximate GKP states by mixing two cat states at a beam splitter and subsequently applying homodyne detection. Although the approach yielded low generation rates and suboptimal squeezing levels, the performance can be improved by increasing the size of the input cat states \cite{vasconcelos2010all,weigand2018generating} or by replacing them with accessible Gaussian states \cite{takase2023gottesman,takase2024generation}. In the latter approach, squeezed-vacuum states interfere in a linear-optical network and are subjected to PNR detection; registering specific click patterns heralds the unmeasured mode in a GKP state. This protocol uses the same hardware primitives as GBS but with measurements restricted to auxiliary modes. Thus, advancements in GBS-class hardware translate, with appropriate modifications, into improved GKP state preparation \cite{tzitrin2020progress, quesada2019simulating, sabapathy2019production, su2019conversion, fukui2022efficient}. Building on this convergence, \citet{larsen2025integrated} generated GKP qubit states on a photonic chip, and \citet{aghaeerad2025scaling} integrated heralded non-Gaussian state generation into a modular spatiotemporal cluster-state architecture. The fidelity and success probability can be improved by seeding the GBS-style hardware with single photons \cite{crescimanna2024seeding}. To overcome the yield limitations of probabilistic heralding, recent theoretical frameworks outline deterministic GKP preparation schemes. One protocol combines Gaussian operations and PNR measurements to transform Fock states into large-amplitude squeezed cat states that can be synthesized into GKP states \cite{winnel2024deterministic}. An alternative nonlinear approach employs phase-mismatched optical parametric amplifiers to execute quantum nondemolition measurements, enabling deterministic GKP state generation \cite{yanagimoto2023quantum}. Experimental realization of these protocols will be crucial for scalable fault-tolerant optical quantum architectures.

\subsubsection{Cat codes} \label{sec:cat}

Rotation-symmetric bosonic codes embed logical qubits in phase space through finite rotational symmetries, establishing a structural counterpart to the discrete translational symmetry of GKP codes \cite{grimsmo2020quantum}. A simple example is the two-component cat code introduced by \citet{cochrane1999macroscopically}. Its logical $X$-basis states are typically defined as $\left | \alpha \right \rangle \pm \left | -\alpha \right \rangle$. In the large-$\left|\alpha\right|$ limit, the corresponding logical $Z$-basis states approach the coherent states $\left | \pm \alpha \right \rangle$, which become nearly orthogonal. However, for this minimal cat code, single-photon loss maps the code space onto itself rather than an orthogonal error space, causing an uncorrectable phase flip \cite{knill1997theory}. To address this, multicomponent cat codes were developed to ensure that photon loss maps the logical states to orthogonal error manifolds. A primary example is the four-component variant \cite{leghtas2013hardware},
\begin{align}
	&\left | 0 \right \rangle_\text{C} \propto \left | \alpha \right \rangle + \left | -\alpha \right \rangle +\left | i\alpha \right \rangle + \left | -i\alpha \right \rangle, \\
	&\left | 1 \right \rangle_\text{C} \propto \left | \alpha \right \rangle + \left | -\alpha \right \rangle -\left | i\alpha \right \rangle - \left | -i\alpha \right \rangle.
\end{align}
Squeezed cat codes have also been proposed as a solution \cite{schlegel2022quantum, xu2023autonomous, hillmann2023quantum}. Binomial codes \cite{chuang1997bosonic, michael2016new}, which converge toward multicomponent cat codes as the mean photon number increases, provide an alternative approach by encoding superpositions of Fock states with binomially weighted amplitudes. Superconducting microwave cavities have utilized the lowest-order binomial code to demonstrate two-qubit gates \cite{chou2018deterministic} and surpass the break-even lifetime \cite{ni2023beating}.

At the architectural level, code concatenation is the dominant approach for scaling cat codes to FTQC \cite{aliferis2008fault}. The primary advantage of the two-component cat code is its strong noise bias. Increasing the mean photon number $|\alpha|^2$ yields an exponential suppression of bit-flip errors, whereas phase-flip errors undergo a linear increase with $|\alpha|^2$ \cite{mirrahimi2014dynamically, lescanne2020exponential}. Maintaining this bias during logical gate operations ensures robust fault tolerance \cite{guillaud2019repetition, puri2020bias, putterman2025hardware}. In regimes where the phase-flip rate exceeds the bit-flip rate by several orders of magnitude, concatenating the cat qubit with a 1D repetition code provides sufficient protection for universal quantum computation \cite{guillaud2019repetition, le2023high}. This biased-noise architecture reduces resource overhead compared to standard symmetric surface codes \cite{gouzien2023performance}. High-loss environments, however, introduce a fundamental physical trade-off. Since phase-flip errors scale with the photon-loss rate multiplied by $|\alpha|^2$, increasing the photon number to suppress bit flips also increases the phase-flip rate. Restricting the photon number to mitigate this effect leaves residual bit-flip errors, which stem from the nonorthogonality between the coherent states. As these uncorrected errors accumulate over deep circuits, the repetition code needs to be replaced by robust topological outer codes, such as the XZZX \cite{darmawan2021practical} or thin rectangular surface codes \cite{chamberland2022building}, to correct both error types.

Generating large optical cat states presents an experimental challenge \cite{ralph2003quantum}. To synthesize these states, optical platforms often rely on the probabilistic subtraction of photons from weakly squeezed-vacuum states \cite{dakna1997generating, lvovsky2009continuous}. This approach contrasts with protocols in superconducting microwave cavities, which utilize Hamiltonian engineering to drive the deterministic generation of large cat states \cite{vlastakis2013deterministically} and achieve break-even logical-state lifetimes \cite{ofek2016extending}. The subtraction technique has heralded small optical cat states with mean photon numbers up to $\sim$2.75 \cite{ourjoumtsev2006generating, takahashi2008generation, gerrits2010generation}. Various protocols have emerged to increase $|\alpha|^2$, including the injection of Fock states conditioned on homodyne detection \cite{ourjoumtsev2007generation,caron2026generation}, the mixing of two squeezed states \cite{huang2015optical,bashmakova2023effect,takase2021generation}, and the breeding of larger cat states through the interference of smaller ones \cite{lund2004conditional, sychev2017enlargement}. However, photon loss and mode mismatch bound the fidelity of these probabilistic schemes \cite{suzuki2006practical,rohde2007practical}. To mitigate these limits, \citet{luo2026efficient} proposed to employ squeezed few-photon superpositions to generate two-component cat states, projecting success rates above 50\% and fidelities above 0.99 for $|\alpha|^2 = 5$. Deterministic schemes for generating optical cat states have also been proposed. This parallels recent progress in GKP state preparation; see Sec.~\ref{sec:gkp}.

\subsection{Hybrid-variable systems}
\label{hybrid}

In optical DV systems, single-qubit gates are straightforward, but two-qubit gates are probabilistic and resource intensive because photons do not naturally interact \cite{kok2007linear}. Conversely, CV systems permit deterministic Gaussian operations and Bell measurements, yet universal quantum computation requires non-Gaussian resources \cite{takeda2019toward, fukui2022building}. By combining the deterministic measurement capabilities of CV macroscopic states with the inherent non-Gaussianity of DV single photons, hybrid systems can raise fault-tolerance thresholds and reduce computational overhead in quantum computing architectures \cite{andersen2015hybrid,lee2026photonic}.

At the core of this paradigm is the hybrid logical qubit encoded in a joint system of DV states (for example, single-photon polarization $\lvert \pm \rangle$) and CV states [for example, coherent states $\lvert \pm\alpha \rangle$ \cite{lee2013near} or cat states \cite{lee2024fault}]. The fundamental experimental challenge lies in generating the hybrid entanglement required to interface these distinct degrees of freedom. In all-optical platforms, the probabilistic generation of hybrid entanglement between CV and DV single-rail qubits \cite{jeong2014generation, morin2014remote} has provided the requisite resource for hybrid quantum teleportation \cite{ulanov2017quantum, le2018remote} and entanglement swapping \cite{guccione2020connecting}. Recently, heralded detection schemes have replaced postselection to allow direct manipulation of the transmitted states \cite{darras2023quantum}, while dual-rail DV encodings in polarization \cite{kwon2015generation, sychev2018entanglement} or time bins \cite{gouzien2020scheme} have been adopted to improve loss tolerance and allow robust logical operations.

To bypass the probabilistic nature of linear optics, weak cross-Kerr interactions were proposed for the deterministic generation of hybrid entanglement \cite{gerry1999generation, jeong2005using, munro2005weak} and the execution of efficient optical two-qubit gates \cite{van2008hybrid, spiller2006quantum}. However, the achievable gate fidelity in pure Kerr media is constrained by spectral effects \cite{shapiro2006single, shapiro2007continuous, gea2010impossibility}. These limitations can be mitigated using nonlinear wave mixing \cite{leung2009spectral, xia2016cavity, viswanathan2018analytical, sagona2020conditional}, cascaded Kerr media \cite{brod2016passive, brod2016two, kuriakose2022few}, or quantum memories \cite{beck2016large, tiarks2016optical}. An alternative deterministic approach relies on cavity-QED techniques operating in the strong-coupling regime. For example, protocols exploiting coherent pulses reflected from a single-sided cavity coupled to a matter qubit \cite{wang2005engineering} have been demonstrated using single atoms \cite{hacker2019deterministic} and superconducting qubits \cite{wang2022flying}.

The availability of these hybrid entangled resources provides efficient routes for topological FTQC. \citet{omkar2020resource} proposed an all-optical scheme for cluster-state generation utilizing the $\lvert \pm \rangle \lvert \pm\alpha \rangle$ encoding. By exploiting the near-deterministic success probability of hybrid Bell-state measurements, this architecture relaxes hardware requirements. It achieves a photon-loss threshold of $\sim$0.33\% with a physical resource overhead of ${\sim}10^6$ for a target logical error rate of ${\sim}10^{-6}$ \cite{omkar2020resource, omkar2021highly}. Furthermore, substituting the coherent-state components with cat states can reduce this resource overhead by more than an order of magnitude \cite{lee2024fault}. As generation efficiencies and error-correction protocols mature, these hybrid-variable architectures offer a scalable framework for universal optical quantum computers.

\section{Conclusion and outlook} \label{sec:outlook}

Over the past decade, boson sampling has evolved from a complexity-theoretic proposal into a mature experimental platform for probing the boundary between classical and quantum computation. Current large-scale photonic processors control multiphoton interference in regimes relevant to beyond-classical computation, providing a concrete setting to test the extended Church-Turing thesis. However, quantum advantage in boson sampling remains a dynamic frontier, redefined by the continuous competition between optical hardware and classical algorithms.

This competition sharpens the primary theoretical challenges. The first is to close the gap between hardness proofs and the classical algorithms that exploit photon loss, partial distinguishability, and other physical imperfections, thereby delimiting the noise thresholds within which sampling advantage survives. The second is certification: as optical networks scale, certifying the target output distributions device-independently becomes a fundamental obstacle \cite{hangleiter2019sample}. Characterizing high-dimensional quantum statistical properties using advanced techniques such as phase-space validation tests and machine learning will be crucial for distinguishing genuine quantum interference from classical spoofing.

Future hardware development must prioritize the suppression of end-to-end photon loss and the generation of high-fidelity non-Gaussian states. Gaussian boson sampling has scaled to thousands of photon clicks \cite{liu2026gaussian}, though overall system efficiency requires further optimization. In parallel, Fock states introduce distinct physical complexities to the sampling process and offer unique value in generating bosonic error-correction codes. Quantum-dot single-photon sources coupled to microcavities have reached the source-efficiency threshold required for loss-tolerant linear-optical quantum computing \cite{ding2025high}. Integrating these sources into large-scale networks will demand advances in fast optical switching, spatiotemporal multiplexing, and adaptive feedforward control.

Beyond sampling complexity these hardware capabilities enable heuristic applications and physical simulations. Graph optimization tasks remain a primary focus, though quantum-inspired classical algorithms already reproduce much of the claimed performance \cite{oh2024quantumprxq}, and practical utility must be established against these classical baselines. Quantum machine-learning protocols have expanded this application space through recent demonstrations in both nonadaptive \cite{gong2026enhancing} and adaptive linear optics \cite{hoch2025quantum}. For physical simulations mapping molecular vibronic spectra and quantum field dynamics onto bosonic hardware provides a natural realization. The controlled injection of single photons and optical nonlinearities could allow for the simulation of interacting gauge fields and strongly correlated many-body phenomena.

The scaling of boson-sampling experiments has accelerated the development of high-efficiency quantum light sources, programmable interferometers, and photon-number-resolving detectors. These components constitute the fundamental hardware building blocks required for photonic quantum error correction. Before realizing full fault tolerance, techniques such as unitary averaging for stochastic errors \cite{singh2026coherently} and loss mitigation \cite{salavrakos2025error} provide fidelity improvements that extend the near-term useful regime. Bridging the remaining gap to fault-tolerant, application-scale machines will nonetheless require a transition from error mitigation to active error detection and correction \cite{eisert2025mind}.

\begin{acknowledgments}
This work was supported by the National Key R\&D Program of China (Grant No. 2019YFA0308700), the National Natural Science Foundation of China (No. 12322415 and No. T2422024), the Chinese Academy of Sciences, the Anhui Initiative in Quantum Information Technologies, the Science and Technology Commission of Shanghai Municipality (Grant No. 2019SHZDZX01), the Shenzhen Municipal Funding Co-Construction Program (Project No. SZZX2301007), the Innovation Program for Quantum Science and Technology (Grant No. ZD0202010000), the Xplorer Prize, and the New Cornerstone Science Foundation. P.P.R. acknowledges funding from the Australian Research Council Centre of Excellence for Engineered Quantum Systems (Project No. CE170100009) and the Australian Government.
\end{acknowledgments}

\bibliographystyle{apsrmp4-2}
\bibliography{BS_Review}

\end{document}